\documentclass[conference]{IEEEtran}
\IfFileExists{latexml.sty}{\usepackage{latexml}}{\newif\iflatexml}
\IEEEoverridecommandlockouts %
\usepackage{fix-cm}
\usepackage[utf8]{inputenc}
\usepackage[T1]{fontenc}
\usepackage{cite}
\usepackage{amsmath,amssymb}
\usepackage{graphicx}
\usepackage{xcolor}
\usepackage{array,tabularx,booktabs}
\usepackage{microtype}
\usepackage{xurl}
\usepackage{tikz}
\usepackage{float,tcolorbox}
\usepackage{stfloats}
\usetikzlibrary{positioning,arrows.meta,bending,fit}
\graphicspath{{Figures/}{../Figures/}}
\ifdefined\pdfsuppresswarningpagegroup
\fi
\newcommand{\parallaxfigurefonts}[1]{%
  \pgfmathsetmacro{\parallaxlabelsize}{5*(#1)/(\the\linewidth)}%
  \pgfmathsetmacro{\parallaxheadingsize}{7*(#1)/(\the\linewidth)}%
  \pgfmathsetmacro{\parallaxscale}{(#1)/(\the\linewidth)}%
  \fontfamily{qhv}\selectfont
}
\newcommand{\parallaxlabelfont}{%
  \fontsize{\parallaxlabelsize}{\dimexpr\parallaxlabelsize pt*6/5\relax}\selectfont
}
\newcommand{\parallaxheadingfont}{%
  \fontsize{\parallaxheadingsize}{\dimexpr\parallaxheadingsize pt*6/5\relax}\bfseries\selectfont
}

\definecolor{parallaxink}{HTML}{33373D}   %
\colorlet{parallaxhead-blue}{blue!47!black!90}
\colorlet{parallaxhead-teal}{teal!48!black!90}
\colorlet{parallaxhead-orange}{orange!44!black!91}   %
\colorlet{parallaxhead-violet}{violet!89}
\definecolor{parallaxivory}{rgb}{0.985,0.978,0.958}   %
\colorlet{parallaxedge-blue}{blue!55}
\colorlet{parallaxedge-teal}{teal!60}
\colorlet{parallaxedge-orange}{orange!65}
\tikzset{
  parallax chip/.style={draw=black!45, fill=gray!14, text=black!55, rounded corners=2pt, inner sep=0pt,
    font=\parallaxlabelfont, minimum height={10pt*\parallaxscale}, minimum width={22.3pt*\parallaxscale},
    text height={3.6pt*\parallaxscale}, text depth=0pt},   %
  parallax chip on/.style={parallax chip, draw=parallaxedge-#1, fill=#1!14, text=parallaxhead-#1,
    font=\parallaxlabelfont\bfseries},
  parallax heading/.style={font=\parallaxheadingfont, anchor=west, inner sep=0pt,
    text height={5pt*\parallaxscale}, text depth=0pt},
  parallax item/.style={font=\parallaxlabelfont\bfseries, anchor=west, inner sep=0pt,
    text height={3.6pt*\parallaxscale}, text depth=0pt},
  parallax text/.style={font=\parallaxlabelfont, anchor=west, inner sep=0pt,
    text height={3.6pt*\parallaxscale}, text depth=0pt}}
\newcommand{\parallaxsymbol}[1]{\sbox0{\resizebox*{!}{\parallaxscale\dimexpr3.6pt\relax}{$#1$}}%
  \makebox[\parallaxscale\dimexpr6.6pt\relax][l]{\raisebox{\dp0}{\usebox0}}}
\newcommand{\parallaxtitle}[1]{%
  \node[parallax heading, text=parallaxink]
    at ([shift={({9.5pt*\parallaxscale},{-11pt*\parallaxscale})}]panel.north west) {#1};}
\newcommand{\parallaxchain}[3]{%
  \node[#3, anchor=east] (pxact) at ([shift={({-9.5pt*\parallaxscale},{-12.2pt*\parallaxscale})}]panel.north east) {Action};
  \node[#2, anchor=east] (pxag) at ([xshift={-4.5pt*\parallaxscale}]pxact.west) {Agent};
  \node[#1, anchor=east] (pxsoc) at ([xshift={-4.5pt*\parallaxscale}]pxag.west) {Social};
  \draw[black!35] (pxsoc.east) -- (pxag.west) (pxag.east) -- (pxact.west);}

\usepackage[hidelinks,bookmarksdepth=2]{hyperref}
\hypersetup{pdftitle={Parallax: Simulating Organizational AI Adoption Across Many Worlds}, pdfauthor={Ernest Bitkivskij, Bokang Jia, Neha Sengupta, Satheesh Katipomu, Larry Murray, Ashish Koshy}}
\definecolor{panelfill}{rgb}{0.973,0.976,0.992}
\definecolor{paneledge}{rgb}{0.796,0.816,0.855}
\makeatletter
\newcommand{\fs@parallaxexhibit}{%
  \fs@plain
  \def\@fs@capt##1##2{{\footnotesize\floatc@plain{##1}{##2}}}}
\makeatother
\floatstyle{parallaxexhibit}
\newfloat{exhibit}{tbp}{loe}
\floatstyle{plain}
\floatname{exhibit}{Exhibit}
\newtcolorbox{transcriptbox}{colback=panelfill,colframe=paneledge,boxrule=0.6pt,
  arc=2.5pt,left=7pt,right=7pt,top=5pt,bottom=4pt,fontupper=\fontfamily{qhv}\fontsize{7.5}{9}\selectfont\raggedright,
  before skip=6pt,after skip=6pt}
\newcommand{\exhibitdivider}{\par\vspace{7pt}\nointerlineskip\moveleft3.5pt\vbox{\color{paneledge}\hrule width \dimexpr\linewidth+7pt\relax height 0.5pt}\nointerlineskip\vspace{5pt}}
\definecolor{sourcegray}{HTML}{6F7680}  %
\newcommand{\srcline}[1]{{\par\raggedright\noindent\fontsize{7}{8.5}\selectfont\color{sourcegray}#1\par}\vspace{2pt}}
\newcommand{\exlabel}[2]{\par\noindent\textbf{#1}\par\nobreak\srcline{#2}}
\newcommand{\exhibitdashed}{\par\vspace{4pt}\nointerlineskip\moveleft3.5pt\hbox to \dimexpr\linewidth+7pt\relax{\color{paneledge}\leaders\hbox to 4pt{\hss\vrule width 2pt height 0.5pt\hss}\hfill}\nointerlineskip\vspace{3pt}}

\iflatexml
\title{Parallax: Simulating Organizational AI Adoption Across Many Worlds}
\else
\title{Parallax: Simulating Organizational AI Adoption Across Many Worlds\thanks{\textsuperscript{*}Work done while at Inception42, currently affiliated with Cerebras Systems.}}
\fi
\iflatexml
\author{\IEEEauthorblockN{Ernest Bitkivskij, Bokang Jia, Neha Sengupta (Work done while at Inception42, currently affiliated with Cerebras Systems.), Satheesh Katipomu, Larry Murray, Ashish Koshy}\IEEEauthorblockA{Inception42, UAE}}
\else
\author{\IEEEauthorblockN{\begin{tabular}{ccc}
\makebox[0.3\textwidth]{Ernest Bitkivskij} & \makebox[0.3\textwidth]{Bokang Jia} & \makebox[0.3\textwidth]{Neha Sengupta\textsuperscript{*}} \\
\makebox[0.3\textwidth]{Satheesh Katipomu} & \makebox[0.3\textwidth]{Larry Murray} & \makebox[0.3\textwidth]{Ashish Koshy}
\end{tabular}}
\IEEEauthorblockA{Inception42, UAE}}
\fi

\iflatexml
\renewenvironment{transcriptbox}{\begin{flushleft}}{\end{flushleft}}
\renewcommand{\srcline}[1]{\par\noindent\textcolor{sourcegray}{#1}\par\smallskip}
\renewcommand{\exlabel}[2]{\par\medskip\noindent\textbf{#1}\par\srcline{#2}}
\renewcommand{\exhibitdivider}{\par\medskip\hrule\medskip}
\renewcommand{\exhibitdashed}{\par\medskip}
\fi

\newcommand{\parallaxnotice}{Extended version of a paper accepted at the SCSN-AI workshop, IEEE ICSC 2027. \copyright{} 2027 IEEE. Personal use of this material is permitted. Permission from IEEE must be obtained for all other uses, in any current or future media, including reprinting/republishing this material for advertising or promotional purposes, creating new collective works, for resale or redistribution to servers or lists, or reuse of any copyrighted component of this work in other works.}
\begin{document}

\iflatexml\else
\AddToHookNext{shipout/foreground}{%
  \put(0,0){\hspace*{\dimexpr 1in+\hoffset+\oddsidemargin\relax}%
    \raisebox{\dimexpr-\paperheight+0.34in\relax}[0pt][0pt]{%
      \parbox[b]{\textwidth}{\hrule height 0.4pt\vspace{3pt}%
        \footnotesize\noindent \parallaxnotice\par}}}}
\fi
\maketitle
\iflatexml\par\noindent\parallaxnotice\par\fi
\begin{abstract}
Human organizations, like many social systems, are complex. When leaders introduce an intervention, such as a new incentive, policy or tool, its effect on behaviour is difficult to predict. Large language model (LLM) agent simulations have been proposed as one way to explore such questions, yet it remains unclear how they can help decision makers design, observe and evaluate interventions and quantify the effects that emerge. We present Parallax, a framework for studying interventions through LLM agent simulations of hybrid social settings, in which a rule-based environment determines the consequences of actions while agents, each taking the role of an individual, act and communicate in natural language. Parallax replays each intervention across many worlds with identical starting conditions. Parallel runs give a distribution of outcomes for quantitative comparison, while each world's record of actions and conversations helps reveal qualitative phenomena of interest to intervention designers. Our system also supports intervention discovery: a discovery agent mines the simulation records for any shortcomings and suggests new interventions to address them. We developed Parallax with organizational leaders and subject-matter experts (SMEs) through an exploratory case study of encouraging AI adoption within an organization, in which we compared six configurations. In this case study, human-designed interventions raised average AI use, but manual work persisted among some workers. Intervention discovery related these holdouts to concerns about their own professional reputation and to peer alignment, and in response proposed a team-centred reward. Combined with a human-designed time incentive, the proposed intervention raised the simulated rate of returning to AI after an incident, 72\% against 30\% with no incentive. The qualitative records also surfaced patterns such as conformity pressure and public support alongside private caution. Rather than producing forecasts, Parallax assists SMEs in developing interventions for complex social systems, and in our case study it supported them through an iterative development process.
\end{abstract}
\section{Introduction}
\label{sec:intro}

\begin{figure}[!t]
\iflatexml
\centering
\includegraphics[width=\linewidth]{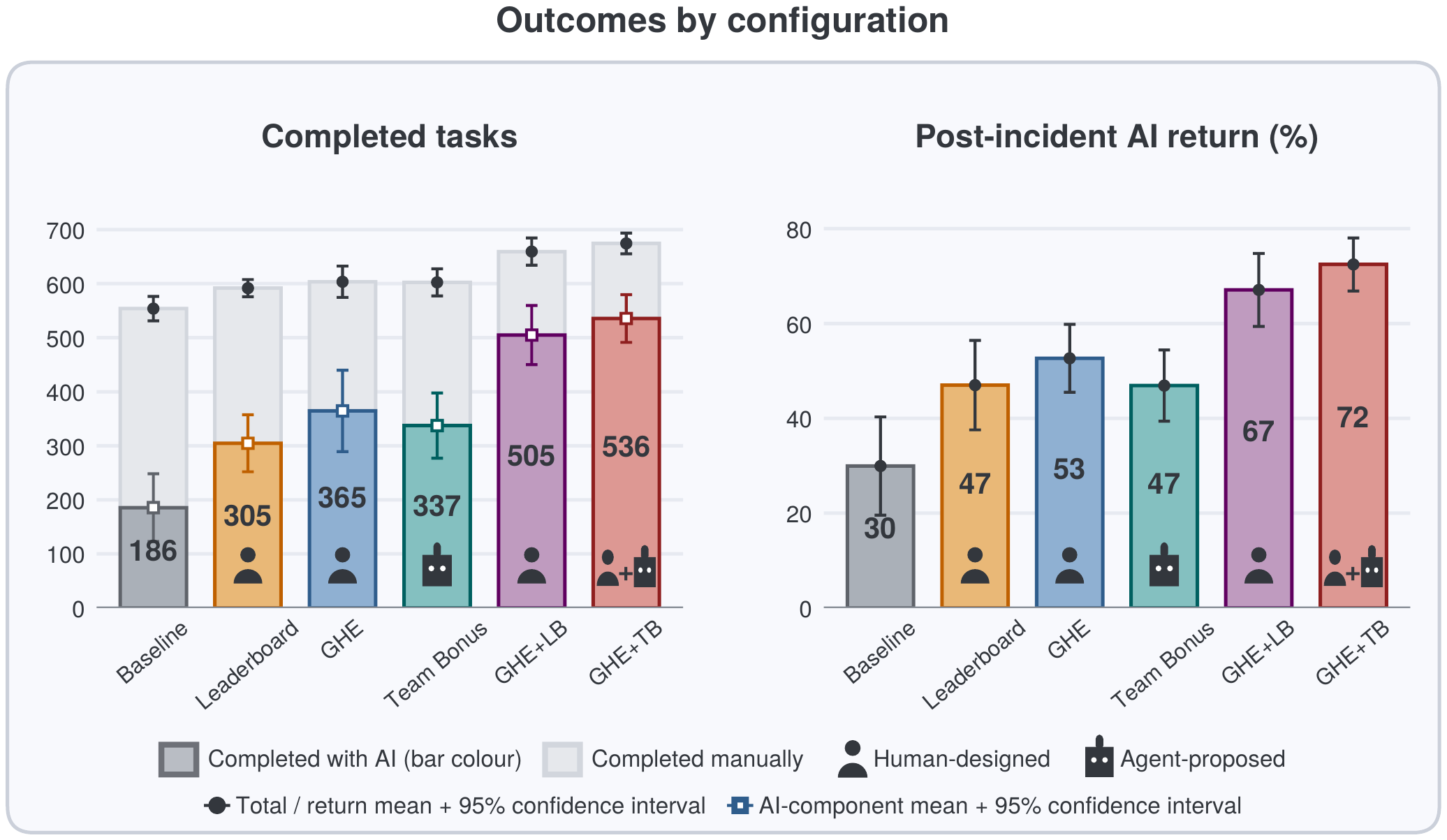}
\else

  \centering
  \includegraphics[width=\linewidth]{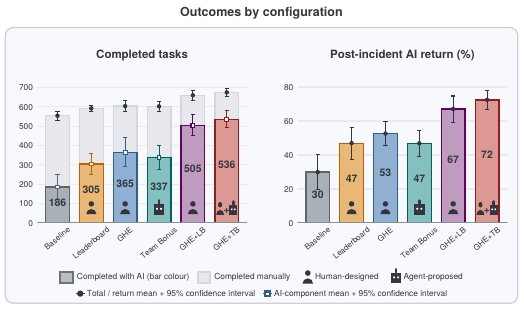}
  \fi
\caption{\textbf{Completed tasks and post-incident AI return.} Means over ten simulated 30-day runs per configuration, with 60 workers per run. Post-incident AI return is how often workers chose AI for their first task on a later day after an AI incident (Section~\ref{sec:measures}). Team Bonus is the discovery agent's proposal. Go Home Early plus Team Bonus had the most completed tasks and the highest return rate.}
  \label{fig:hero-bars}
\end{figure}

\begin{figure*}[!t]
\iflatexml
\centering
\includegraphics[width=\linewidth]{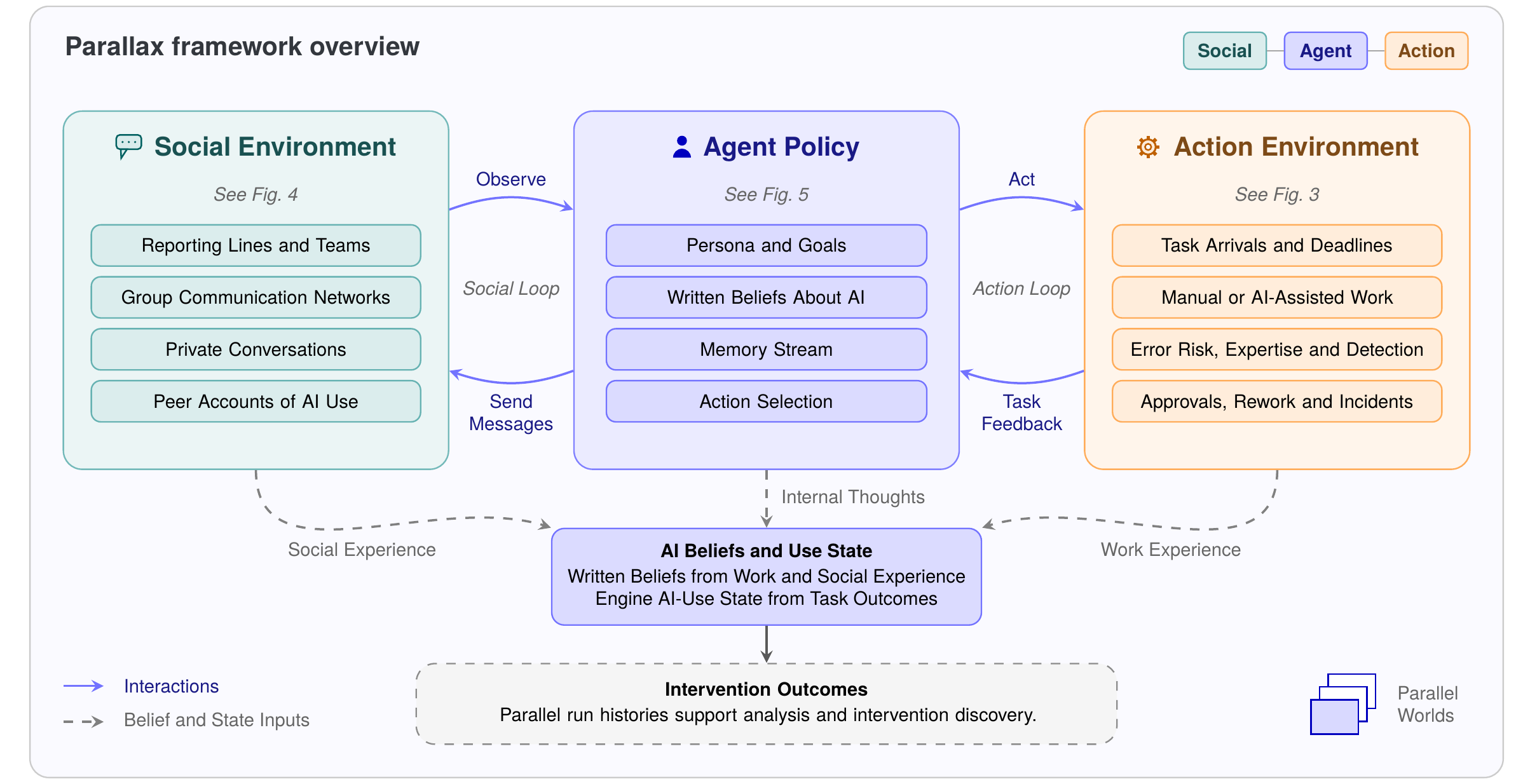}
\else

  \centering
  \resizebox{5.8in}{!}{%
    \begin{minipage}{5.5in}\centering
\resizebox{\linewidth}{!}{%
\parallaxfigurefonts{16.445cm}%
\begin{tikzpicture}[
    >=stealth,
    line width={0.4pt*\parallaxscale},   %
    font=\parallaxlabelfont,
    regS/.style={draw=teal!55, rounded corners=6pt, fill=teal!8},
    regA/.style={draw=blue!50, rounded corners=6pt, fill=blue!8},
    regW/.style={draw=orange!65, rounded corners=6pt, fill=orange!8},
    chipS/.style={draw=teal!60, fill=teal!14, rounded corners=3pt, align=center,
      font=\parallaxlabelfont, inner sep=2.5pt, minimum height=0.46cm, text width=3.5cm, text height={3.6pt*\parallaxscale}, text depth=0pt},
    chipA/.style={draw=blue!55, fill=blue!14, rounded corners=3pt, align=center,
      font=\parallaxlabelfont, inner sep=2.5pt, minimum height=0.46cm, text width=3.4cm, text height={3.6pt*\parallaxscale}, text depth=0pt},
    chipW/.style={draw=orange!65, fill=orange!14, rounded corners=3pt, align=center,
      font=\parallaxlabelfont, inner sep=2.5pt, minimum height=0.46cm, text width=3.5cm, text height={3.6pt*\parallaxscale}, text depth=0pt},
    trust/.style={draw=blue!55, rounded corners=4pt, fill=blue!14, align=center,
      font=\parallaxlabelfont, inner sep=5pt},
    bandnode/.style={draw=black!45, dashed, rounded corners=6pt, fill=gray!8,
      align=center, font=\parallaxlabelfont, inner sep=6pt},
    hdr/.style={font=\parallaxheadingfont},
    subc/.style={font=\parallaxlabelfont\itshape, text=black!60, align=center},
    slbl/.style={font=\parallaxlabelfont, text=black!60, align=center},
    loopname/.style={font=\parallaxlabelfont\itshape, text=black!60},
    siglbl/.style={font=\parallaxlabelfont, text=parallaxhead-blue, align=center},
    sig/.style={->, line width={0.6pt*\parallaxscale}, blue!55},
    minor/.style={->, dashed, black!50, line width={0.6pt*\parallaxscale}},
    pics/stack/.style={code={
      \draw[#1!75!black, fill=white, line width=0.5pt] (-0.07,0.0) rectangle (0.15,0.16);
      \draw[#1!75!black, fill=white, line width=0.5pt] (-0.11,-0.06) rectangle (0.11,0.10);
      \draw[#1!75!black, fill=#1!15, line width=0.5pt] (-0.15,-0.12) rectangle (0.07,0.04);}},
    pics/person/.style={code={
      \fill[#1!75!black] (0,0.07) circle (0.055);
      \fill[#1!75!black] (-0.10,-0.12) arc (180:0:0.10) -- cycle;}},
    pics/chat/.style={code={
      \draw[#1!75!black, fill=#1!15, line width=0.5pt, rounded corners=0.04cm]
        (-0.14,-0.02) rectangle (0.14,0.14);
      \fill[#1!15, draw=#1!75!black, line width=0.5pt]
        (-0.09,-0.02) -- (-0.02,-0.02) -- (-0.085,-0.12) -- cycle;
      \fill[#1!75!black] (-0.07,0.06) circle (0.013);
      \fill[#1!75!black] (0,0.06) circle (0.013);
      \fill[#1!75!black] (0.07,0.06) circle (0.013);}},
    pics/gear/.style={code={
      \draw[#1!75!black, fill=#1!15, line width=0.6pt] (0,0) circle (0.085);
      \foreach \a in {0,45,90,135,180,225,270,315}{
        \draw[#1!75!black, line width=1.1pt] (\a:0.085) -- (\a:0.125);}
      \draw[#1!75!black, fill=white, line width=0.5pt] (0,0) circle (0.035);}}
  ]

  \node[draw=black!20, rounded corners=6pt, fill=blue!2,
        minimum width=16.445cm, minimum height=8.613cm] (panel) at (8.000,4.764) {};
  \parallaxtitle{Parallax framework overview}
  \parallaxchain{parallax chip on=teal}{parallax chip on=blue}{parallax chip on=orange}

  \begin{scope}[shift={(0,0.4cm)}]

  \node[loopname] at (5.15,5.5)  {Social Loop};
  \node[loopname] at (10.85,5.5) {Action Loop};

  \node[regS, minimum width=4.3cm, minimum height=4.0cm] (socialbox) at (2.3,5.5)  {};
  \node[regA, minimum width=4.3cm, minimum height=4.0cm] (agentbox)  at (8.0,5.5)  {};
  \node[regW, minimum width=4.3cm, minimum height=4.0cm] (actionbox) at (13.7,5.5) {};

  \node[hdr, text=parallaxhead-teal, anchor=base] at (2.3,7.0) {\tikz[baseline=-0.95mm]{
        \draw[teal!75!black, fill=teal!15, line width=0.5pt, rounded corners=0.04cm] (-0.14,-0.02) rectangle (0.14,0.14);
        \fill[teal!15, draw=teal!75!black, line width=0.5pt] (-0.09,-0.02) -- (-0.02,-0.02) -- (-0.085,-0.12) -- cycle;
        \fill[teal!75!black] (-0.07,0.06) circle (0.013);
        \fill[teal!75!black] (0,0.06) circle (0.013);
        \fill[teal!75!black] (0.07,0.06) circle (0.013);}\hspace{1.4mm}Social Environment};
  \node[subc] at (2.3,6.55) {See Fig.~\ref{fig:social-env}};
  \node[chipS] at (2.3,6.0)  {Reporting Lines and Teams};
  \node[chipS] at (2.3,5.42) {Group Communication Networks};
  \node[chipS] at (2.3,4.84) {Private Conversations};
  \node[chipS] at (2.3,4.26) {Peer Accounts of AI Use};

  \node[hdr, text=parallaxhead-blue, anchor=base] at (8.0,7.0) {\tikz[baseline=-1.0mm]{
        \fill[blue!75!black] (0,0.07) circle (0.055);
        \fill[blue!75!black] (-0.10,-0.12) arc (180:0:0.10) -- cycle;}\hspace{1.4mm}Agent Policy};
  \node[subc] at (8.0,6.55) {See Fig.~\ref{fig:agent-model}};
  \node[chipA] at (8.0,6.0)  {Persona and Goals};
  \node[chipA] at (8.0,5.42) {Written Beliefs About AI};
  \node[chipA] at (8.0,4.84) {Memory Stream};
  \node[chipA] at (8.0,4.26) {Action Selection};

  \node[hdr, text=parallaxhead-orange, anchor=base] at (13.7,7.0) {\tikz[baseline=-1.0mm]{
        \draw[orange!75!black, fill=orange!15, line width=0.6pt] (0,0) circle (0.085);
        \foreach \a in {0,45,90,135,180,225,270,315}{\draw[orange!75!black, line width=1.1pt] (\a:0.085) -- (\a:0.125);}
        \draw[orange!75!black, fill=white, line width=0.5pt] (0,0) circle (0.035);}\hspace{1.4mm}Action Environment};
  \node[subc] at (13.7,6.55) {See Fig.~\ref{fig:work-env}};
  \node[chipW] at (13.7,6.0)  {Task Arrivals and Deadlines};
  \node[chipW] at (13.7,5.42) {Manual or AI-Assisted Work};
  \node[chipW] at (13.7,4.84) {\mbox{Error Risk, Expertise and Detection}};
  \node[chipW] at (13.7,4.26) {\mbox{Approvals, Rework and Incidents}};

  \draw[sig] ([yshift=0.9cm]socialbox.east) to[bend left=20]
        node[siglbl, above]{Observe} ([yshift=0.9cm]agentbox.west);
  \draw[sig] ([yshift=-0.9cm]agentbox.west) to[bend left=20]
        node[siglbl, below]{Send\\Messages} ([yshift=-0.9cm]socialbox.east);
  \draw[sig] ([yshift=0.9cm]agentbox.east) to[bend left=20]
        node[siglbl, above]{Act} ([yshift=0.9cm]actionbox.west);
  \draw[sig] ([yshift=-0.9cm]actionbox.west) to[bend left=20]
        node[siglbl, below]{Task\\Feedback} ([yshift=-0.9cm]agentbox.east);

  \node[trust] (trust) at (8.0,2.3)
        {\textbf{AI Beliefs and Use State}\\[1pt]
         Written Beliefs from Work and Social Experience\\
         Engine AI-Use State from Task Outcomes};
  \draw[minor] (socialbox.south) to[out=-90,in=160]
        node[slbl, below=1pt, pos=0.5]{Social Experience} (trust.north west);
  \draw[minor] (actionbox.south) to[out=-90,in=20]
        node[slbl, below=1pt, pos=0.5]{Work Experience} (trust.north east);

  \draw[minor] (agentbox.south) --
        node[slbl, right=1pt]{Internal Thoughts} (trust.north);

  \node[bandnode, text width=7.4cm] (band) at (8.0,0.88)
        {\hyphenpenalty=10000\relax\exhyphenpenalty=10000\relax
         \textbf{Intervention Outcomes}\\[1pt]
         Parallel run histories support analysis and intervention discovery.};
  \draw[->, line width={0.6pt*\parallaxscale}, black!65] (trust.south) -- (band.north);

  \draw[sig] (0.15,1.08) -- (0.60,1.08);
  \node[siglbl, anchor=west] at (0.70,1.08) {Interactions};
  \draw[minor] (0.15,0.68) -- (0.60,0.68);
  \node[slbl, anchor=west] at (0.70,0.68) {Belief and State Inputs};
  \node[font=\parallaxlabelfont, text=black!60, anchor=east, align=left]
        (pw) at (15.85,0.88) {Parallel\\Worlds};
  \pic[scale=2.4] at ([xshift=-0.48cm, yshift=-0.05cm]pw.west) {stack=blue};

  \end{scope}

\end{tikzpicture}%
}
    \end{minipage}}
  \fi
\caption{\textbf{Parallax framework overview.} The social environment (Figure~\ref{fig:social-env}) shapes which colleagues' experiences an agent encounters. The agent policy (Figure~\ref{fig:agent-model}) selects an action based on the agent's persona, goals and memory. The action environment (Figure~\ref{fig:work-env}) applies rules for work and review and returns outcomes that agents can share with colleagues. Agents can revise their written beliefs as experience accumulates. Task outcomes update the engine's separate AI-use state. Parallel runs yield intervention outcomes and histories for analysis and intervention discovery (Figure~\ref{fig:discovery-system}).}
  \label{fig:agent-loop}
\end{figure*}

In a dynamic system, individual decisions depend on both the environment and an evolving social graph. In a city, a new medical programme can change what care is available, and conversations among residents can influence who uses it. A marketing campaign shapes initial perceptions of a product, and subsequent discussion across forums, social media and news outlets can influence demand. The same dynamics arise when an organization introduces a new policy, incentive or tool. As people respond to one another, an intervention can produce unexpected effects that surveys conducted before the rollout may miss. Stakeholders need a way to compare how different interventions might play out before implementation.

We developed Parallax to study interventions through in silico experiments in settings where rule-governed actions and social interactions both shape behaviour. Working closely with organizational leaders and subject-matter experts (SMEs), we use workplace AI adoption as a case study. We examine how incentives and social influence shape employees' work choices as they experience successes and setbacks, and learn from colleagues. Figure~\ref{fig:hero-bars} previews completed tasks and return to AI after an incident.

Parallax combines large language model (LLM) agents, each representing one worker, with a rule-based engine that simulates how work is done and reviewed. A worker, for example, may choose AI to save time, receive feedback from a manager and tell colleagues about an error. The time savings, review effort and what colleagues hear about the outcome can all shape later choices. SMEs help define the work rules and communication structure, while the run histories let them check the simulated behaviour against their own experience. Section~\ref{sec:parallax} describes the Parallax framework (Figure~\ref{fig:agent-loop}) and how we applied it to study workplace AI adoption.

We run each configuration multiple times in parallel with the same roster and work rules. This Monte Carlo-style comparison treats each run as one possible trajectory \cite{metropolis1949montecarlo}. Small differences in early events can change what agents observe and how they respond to one another. Social feedback can amplify early differences through informational cascades \cite{bikhchandani1992cascades}. In parallel artificial music markets, access to others' choices increased divergence in popularity across groups \cite{salganik2006market}. Each run offers a different vantage point on the same intervention. Together, the runs let us compare outcomes and give SMEs a richer set of histories in which to uncover rare population-level events that an average can obscure.

In our AI adoption case, we compared a no-intervention Baseline with two human-designed incentives: Leaderboard (LB), a public ranking of AI use at an individual level, and Go Home Early (GHE), time off for completing work early. We tested each incentive alone and in combination (Section~\ref{sec:design}). Each incentive increased average AI use, while manual work persisted among some workers. To understand why the time incentive did not reach every worker, we used an intervention discovery agent to examine earlier Go Home Early runs. It found accounts in which professional reputation and agreement with colleagues mattered more than an early finish. It proposed Team Bonus (TB) to make each worker's AI use count towards team recognition.

The paper contributes a simulation framework and an intervention-discovery process, together with findings on work outcomes, expression and social responses.

\noindent\textbf{Framework} (Figure~\ref{fig:agent-loop})\par
\begin{itemize}
  \item \textbf{Social environment.} Relationships and communication channels shape how information spreads. Modelling these paths lets Parallax capture how individual experiences can inform local norms and wider behaviour (Section~\ref{sec:social-env}).
  \item \textbf{Action environment.} Explicit rules give agents' choices \enlargethispage{\baselineskip}concrete constraints and consequences. Work outcomes provide feedback that shapes later decisions under the same rules across runs (Section~\ref{sec:work-env}).
  \item \textbf{Agent policy.} Personas and goals tie each agent's behaviour to its role. Memory and revisable beliefs let agents respond in light of their own experiences (Section~\ref{sec:agent}).
  \item \textbf{Intervention discovery.} Parallel runs and inspectable histories let SMEs compare outcomes, trace the events that led to each outcome and check its plausibility against familiar situations. A discovery agent searches the same histories and proposes new interventions (Section~\ref{sec:discovery-component}).
\end{itemize}

\noindent\textbf{AI adoption case study}\par
\begin{itemize}
  \item \textbf{Adoption and expression.} Go Home Early had a higher mean AI-assisted share than Baseline (Table~\ref{tab:outcomes}), while recorded expression shifted towards manual work on average over the month (Figure~\ref{fig:expression-trajectory}). Survey reports of digital media use can diverge from usage logs \cite{parry2021discrepancies}. In a survey-based experiment, participants reported less willingness to disclose AI use than use of a non-AI tool \cite{reif2025socialpenalty}. By pairing task logs with worker accounts, Parallax lets SMEs measure simulated uptake independently of what workers say about AI.
  \item \textbf{Persistent private caution.} Public discussion was generally more favourable towards AI than private conversations. In one Leaderboard run, a worker privately described feeling isolated for continuing manual work while colleagues celebrated AI successes. The private exchanges let SMEs inspect concerns that were less visible in public channels (Section~\ref{sec:social-public-private}).
  \item \textbf{Divergent trajectories.} AI-assisted share varied across runs with the same incentive, roster and work rules (Table~\ref{tab:outcomes}). Parallax preserves early work experiences and conversations for inspection. Comparisons across incentives illustrate how similar opening weeks can precede divergent expression trajectories (Figure~\ref{fig:worker-histories}).
  \item \textbf{Discovery informed design.} Concerns about credibility and peer norms in the Go Home Early histories led the discovery agent to propose team recognition. This gave the organization concrete options to consider, validated in a simulation against its own work rules and reporting relationships (Section~\ref{sec:discovery}).
\end{itemize}
\section{Related Work}
\label{sec:related}

\subsection{Intervention Design in Dynamic Social Systems}

Modelling interventions in dynamic social systems requires representing how individual decisions, environmental consequences and information flows interact. Generative Agents uses memory, reflection and planning to sustain social interaction \cite{park2023generative}. Concordia separates an agent's decisions from the game master that resolves their effects \cite{vezhnevets2023concordia}, and AgentSociety uses generative agents in population-level intervention experiments \cite{piao2025agentsociety}. The information available to each agent matters. Performance in simulated social interactions can decline when agents have access only to information their character would know \cite{zhou2024real}.

OfficeTown models delegation and review to generate tasks for evaluating professional assistants \cite{wei2026officetown}. Khajeh et~al.~\cite{khajeh2026wellbeing} compare workforce interventions through constrained wellbeing trajectories and agents' accounts of their experiences. In emergency preparedness, practitioners used familiar scenarios to assess a model before exploring unfamiliar ones \cite{li2026policy}. WhatIf lets practitioners branch and compare scenarios while inspecting individual decisions alongside aggregate outcomes \cite{li2026whatif}.

Research-agent approaches such as the AI Scientist automate stages of experimental research \cite{lu2024aiscientist}. For social interventions, PolicySim uses feedback from simulated users to select platform policies \cite{huang2026policysim}. AgentSociety 2 integrates research agents with a simulation environment and demonstrates how analysing simulated behaviour can inform the design and evaluation of new recommendation policies \cite{piao2026agentsociety2}.

Parallax addresses how to revise an intervention when individual decisions respond to feedback from both the action and social environments. The action environment determines the consequences of individual decisions under explicit rules. The social environment structures how accounts of those consequences circulate. The agent policy draws on memory, beliefs and available information to guide subsequent decisions (Figure~\ref{fig:agent-loop}). Across repeated runs, Parallax pairs emergent population outcomes with histories of individual decisions, consequences and communication. Researchers can draw on these histories to formulate a revised intervention and evaluate it under a common protocol.

\subsection{AI Adoption in Organizations}

Generative AI use varies across occupations and workers \cite{bick2024adoption}. Danish survey evidence identifies employer restrictions and training needs as barriers to uptake \cite{humlum2025unequal}. In a survey-based experiment, participants reported less regret about choosing AI when its use was the prevailing norm \cite{kornowicz2025norms}. In a World Bank field experiment, engagement with evidence about AI increased when it was first shared with senior staff, illustrating how organizational rank can shape the circulation of information about the tool \cite{shaukat2026diffusion}.

Seifdar and Amiri~\cite{seifdar2025adoption} model AI adoption as a strategic choice in an organizational network. Field evidence also shows that incentives for using AI can change what employees submit to the tool. In one firm, employees' AI query counts clustered around a mandated target, and lowering the target primarily reduced repeated or off-task queries \cite{gong2026incentives}. These findings motivate comparing incentives for AI use on distinct measures of uptake and completed work.

\subsection{Productivity and Quality Effects of AI}

In a multi-firm experiment, workers who used an integrated AI tool spent less time on email and working outside regular hours, with no detectable change in work quantity from individual access \cite{dillon2025patterns}. A consulting experiment found that AI improved speed and quality on tasks within its capabilities, while workers using AI were less likely to solve a task outside that range \cite{dellacqua2023jagged}. Developers also describe additional review work in discussions of low-quality AI output \cite{baltes2026slop}.

Parallax therefore tracks execution time, review and incident-free completion separately. Faster execution can free time before the next task arrives, while review can return work to the queue. Workers in customer support improved faster with experience when they used AI \cite{brynjolfsson2023genai}, which motivated our choice to model expertise that grows with AI use. In our simulations, recent AI use affects latent-error probability through an explicit rule (Section~\ref{sec:work-env}).

\subsection{Trust, Reliance and Social Influence}

Guo et~al.~\cite{guo2024reliance} distinguish following AI advice from forming accurate beliefs about when to follow it. In an experiment on AI advice, trust ratings fell after both early and late errors, while a clear decline in behavioural reliance followed early errors \cite{kahr2024recovery}. These findings motivate measuring what workers say, whether they use AI and whether they return to it after an incident.

People anticipate less favourable evaluations when using AI at work and may be reluctant to disclose it \cite{reif2025socialpenalty}. Parallax records public posts and private conversations alongside task events. Comparing those records lets us examine whether favourable expression accompanies use and what experiences agents invoke when describing their choices (Section~\ref{sec:social}).
\section{The Parallax Framework}
\label{sec:parallax}

\begin{figure*}[!t]
\iflatexml
\centering
\includegraphics[width=\linewidth]{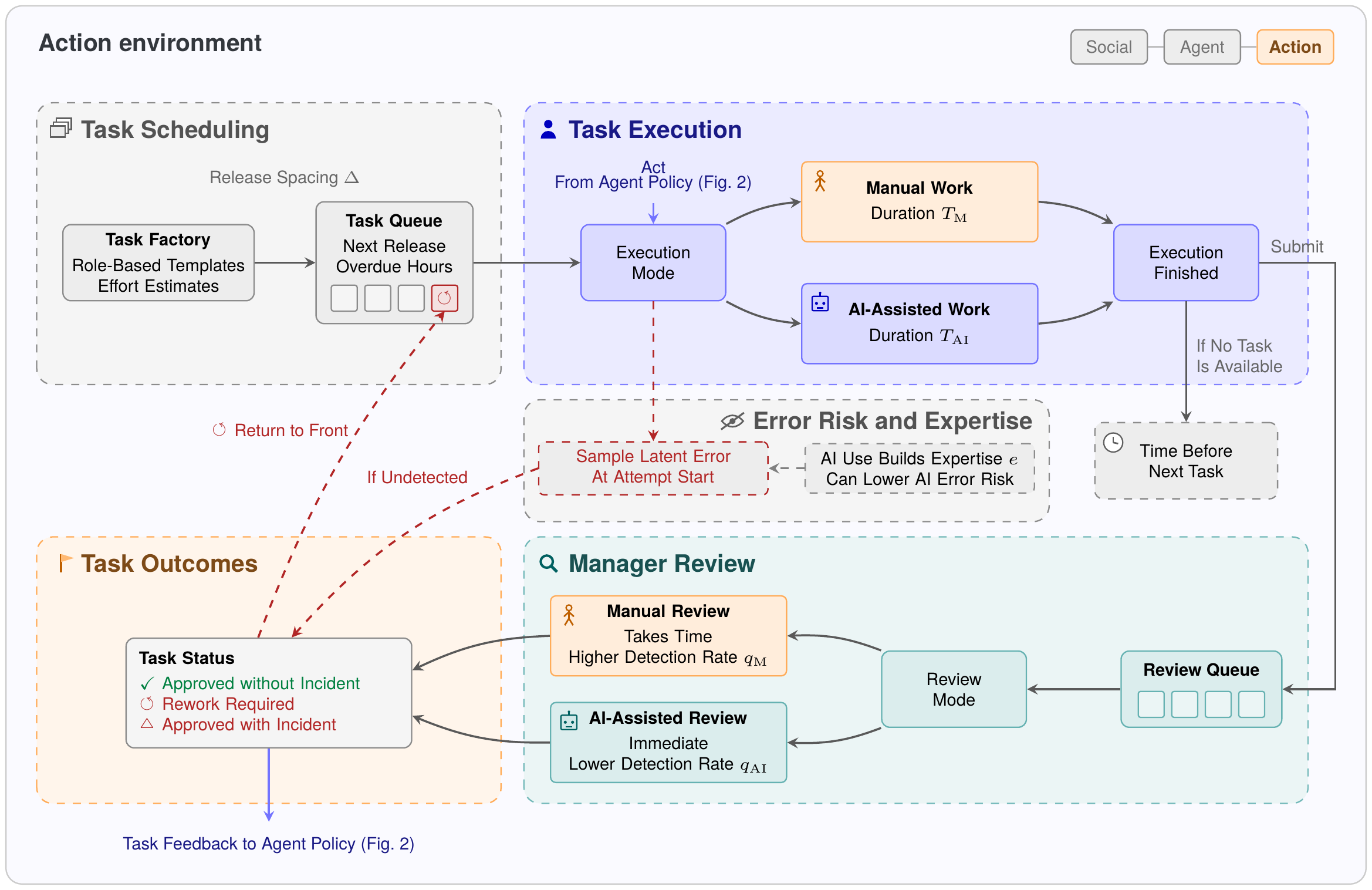}
\else

  \centering
  \resizebox{5.8in}{!}{%
    \begin{minipage}{5.5in}\centering
\resizebox{\linewidth}{!}{%
\parallaxfigurefonts{17.866cm}%
\begin{tikzpicture}[
    >=stealth,
    line width={0.4pt*\parallaxscale},   %
    font=\parallaxlabelfont,
    regGen/.style={draw=black!45, dashed, rounded corners=6pt, fill=gray!8},
    regWork/.style={draw=blue!50, dashed, rounded corners=6pt, fill=blue!8},
    regHide/.style={draw=black!45, dashed, rounded corners=6pt, fill=gray!8},
    regMgr/.style={draw=teal!55, dashed, rounded corners=6pt, fill=teal!8},
    regOut/.style={draw=orange!65, dashed, rounded corners=6pt, fill=orange!8},
    stageGen/.style={draw=black!45, rounded corners=3pt, align=center, fill=gray!14,
      minimum height=1.0cm, inner sep=3pt},
    decW/.style={draw=blue!55, rounded corners=3pt, align=center, fill=blue!14,
      minimum height=1.0cm, minimum width=1.9cm, inner sep=3pt},
    decM/.style={draw=teal!60, rounded corners=3pt, align=center, fill=teal!14,
      minimum height=1.0cm, minimum width=1.9cm, inner sep=3pt},
    stageW/.style={draw=blue!55, rounded corners=3pt, align=center, fill=blue!14,
      minimum height=1.0cm, inner sep=3pt},
    stageM/.style={draw=teal!60, rounded corners=3pt, align=center, fill=teal!14,
      minimum height=1.0cm, inner sep=3pt},
    optMan/.style={draw=orange!65, rounded corners=2pt, align=center, fill=orange!14,
      font=\parallaxlabelfont, inner sep=3pt, text width=2.15cm, minimum width=3.1cm, minimum height=1.05cm},
    optAIb/.style={draw=blue!55, rounded corners=2pt, align=center, fill=blue!14,
      font=\parallaxlabelfont, inner sep=3pt, text width=2.15cm, minimum width=3.1cm, minimum height=1.05cm},
    optAIt/.style={draw=teal!60, rounded corners=2pt, align=center, fill=teal!14,
      font=\parallaxlabelfont, inner sep=3pt, text width=2.15cm, minimum width=3.1cm, minimum height=1.05cm},
    idleB/.style={draw=black!45, dashed, rounded corners=3pt, align=center,
      fill=gray!14, font=\parallaxlabelfont, inner sep=3pt, minimum width=2.4cm, minimum height=1.0cm},
    expB/.style={draw=black!45, dashed, rounded corners=2pt, align=center,
      fill=gray!14, font=\parallaxlabelfont, inner sep=3pt},
    riskB/.style={draw=riskred, text=riskred, dashed, rounded corners=2pt, fill=gray!14,
      align=center, font=\parallaxlabelfont, inner sep=3pt},
    outB/.style={draw=black!45, rounded corners=3pt, align=left, fill=gray!8,
      inner sep=5pt},
    queueCard/.style={draw=black!45, fill=gray!8, rounded corners=0.8pt,
      line width=0.5pt, minimum width=0.34cm, minimum height=0.34cm,
      inner sep=0pt, outer sep=0pt, font=\parallaxlabelfont},
    flow/.style={->, line width={0.6pt*\parallaxscale}, black!65},
    gflow/.style={->, dashed, black!50, line width={0.6pt*\parallaxscale}},
    rflow/.style={->, dashed, riskred, line width={0.6pt*\parallaxscale}},
    aconn/.style={->, line width={0.6pt*\parallaxscale}, blue!55},
    lbl/.style={font=\parallaxlabelfont, align=center},
    slbl/.style={font=\parallaxlabelfont, text=black!60, align=center},
    hdr/.style={parallax heading},
    pics/person/.style={code={
      \fill[#1!75!black] (0,0.07) circle (0.055);
      \fill[#1!75!black] (-0.10,-0.12) arc (180:0:0.10) -- cycle;}},
    pics/stickman/.style={code={
      \draw[#1!75!black, line width=0.5pt] (0,0.105) circle (0.038);
      \draw[#1!75!black, line width=0.6pt] (0,0.067) -- (0,-0.035);
      \draw[#1!75!black, line width=0.6pt] (-0.065,-0.01) -- (0,0.05) -- (0.065,-0.01);
      \draw[#1!75!black, line width=0.6pt] (-0.055,-0.125) -- (0,-0.035) -- (0.055,-0.125);}},
    pics/robot/.style={code={
      \draw[#1!75!black, fill=#1!18, line width=0.5pt, rounded corners=0.5pt]
        (-0.105,-0.085) rectangle (0.105,0.105);
      \fill[#1!75!black] (-0.048,0.012) circle (0.02);
      \fill[#1!75!black] (0.048,0.012) circle (0.02);
      \draw[#1!75!black, line width=0.5pt] (-0.04,-0.048) -- (0.04,-0.048);
      \draw[#1!75!black, line width=0.55pt] (0,0.105) -- (0,0.145);
      \fill[#1!75!black] (0,0.15) circle (0.016);}},
    pics/clock/.style={code={
      \draw[#1!75!black, fill=white, line width=0.5pt] (0,0) circle (0.125);
      \draw[#1!75!black, line width=0.6pt] (0,0) -- (0,0.075);
      \draw[#1!75!black, line width=0.6pt] (0,0) -- (0.065,-0.015);}},
    pics/lens/.style={code={
      \draw[#1!75!black, line width=0.9pt] (-0.02,0.025) circle (0.08);
      \draw[#1!75!black, line width=1.1pt] (0.04,-0.035) -- (0.115,-0.11);}},
    pics/stack/.style={code={
      \draw[#1!75!black, fill=white, line width=0.5pt] (-0.06,0.0) rectangle (0.135,0.145);
      \draw[#1!75!black, fill=white, line width=0.5pt] (-0.10,-0.05) rectangle (0.095,0.095);
      \draw[#1!75!black, fill=#1!15, line width=0.5pt] (-0.14,-0.10) rectangle (0.055,0.045);}},
    pics/eyeoff/.style={code={
      \draw[#1!75!black, line width=0.6pt]
        (-0.14,0) .. controls (-0.055,0.10) and (0.055,0.10) .. (0.14,0)
                  .. controls (0.055,-0.10) and (-0.055,-0.10) .. (-0.14,0) -- cycle;
      \fill[#1!75!black] (0,0) circle (0.04);
      \draw[#1!75!black, line width=0.7pt] (-0.15,-0.11) -- (0.15,0.11);}},
    pics/flag/.style={code={
      \draw[#1!75!black, line width=0.7pt] (0,-0.115) -- (0,0.125);
      \fill[#1!55] (0,0.125) -- (0.17,0.072) -- (0,0.02) -- cycle;}}
  ]
  \definecolor{riskred}{rgb}{0.70,0.15,0.15}
  \definecolor{okgreen}{rgb}{0.00,0.50,0.25}
  \definecolor{humanfill}{rgb}{0.96,0.92,0.83}
  \definecolor{humanline}{rgb}{0.52,0.42,0.27}

  \node[draw=black!20, rounded corners=6pt, fill=blue!2,
        minimum width=17.866cm, minimum height=11.531cm] (panel) at (8.829,5.507) {};
  \parallaxtitle{Action environment}
  \parallaxchain{parallax chip}{parallax chip}{parallax chip on=orange}

  \draw[regGen]  (0.30,6.30) rectangle (6.40,10.00);
  \draw[regWork] (6.70,6.30) rectangle (17.00,10.00);
  \draw[regHide] (6.70,4.50) rectangle (13.60,6.10);
  \draw[regMgr]  (6.70,0.80) rectangle (17.00,4.30);
  \draw[regOut]  (0.30,0.80) rectangle (6.40,4.30);

  \pic at (0.62,9.65) {stack=gray};
  \node[hdr, text=black!68] at (0.88,9.65) {Task Scheduling};
  \pic at (7.02,9.65) {person=blue};
  \node[hdr, text=parallaxhead-blue] at (7.28,9.65) {Task Execution};
  \pic at (9.44,5.82) {eyeoff=gray};
  \node[hdr, text=black!68] at (9.70,5.82) {Error Risk and Expertise};
  \pic at (7.02,3.95) {lens=teal};
  \node[hdr, text=parallaxhead-teal] at (7.28,3.95) {Manager Review};
  \pic at (0.62,3.95) {flag=orange};
  \node[hdr, text=parallaxhead-orange] at (0.88,3.95) {Task Outcomes};

  \node[stageGen, text width=2.3cm] (factory) at (1.90,7.90)
        {\textbf{Task Factory}\\[1.9pt]Role-Based Templates\\Effort Estimates};
  \node[stageGen, text width=1.85cm, minimum height=1.60cm] (backlog) at (5.00,7.90) {};
  \node[font=\parallaxlabelfont, align=center, text width=1.85cm, inner sep=0pt]
        at ([yshift=0.2525cm]backlog.center) {\textbf{Task Queue}\\[1.9pt]Next Release\\Overdue Hours};
  \node[queueCard] at ([xshift=-0.66cm,yshift=-0.466cm]backlog.center) {};
  \node[queueCard] at ([xshift=-0.22cm,yshift=-0.466cm]backlog.center) {};
  \node[queueCard] at ([xshift=0.22cm,yshift=-0.466cm]backlog.center) {};
  \node[queueCard, draw=riskred, fill=riskred!14, text=riskred] (reworkcard)
        at ([xshift=0.66cm,yshift=-0.466cm]backlog.center) {$\circlearrowleft$};
  \node[decW] (worker) at (8.40,7.90) {Execution\\Mode};
  \node[optMan] (manual) at (11.90,8.70) {\textbf{Manual Work}\\[1.9pt]Duration $T_{\mathrm{M}}$};
  \node[optAIb] (bot)    at (11.90,7.10) {\textbf{AI-Assisted Work}\\[1.9pt]Duration $T_{\mathrm{AI}}$};
  \node[stageW, minimum width=1.9cm] (done) at (15.40,7.90) {Execution\\Finished};
  \pic at ([shift={(0.25,-0.27)}]manual.north west) {stickman=orange};
  \pic at ([shift={(0.25,-0.28)}]bot.north west) {robot=blue};

  \draw[flow] (factory) -- (backlog);
  \node[slbl] at (3.56,9.0) {Release Spacing $\Delta$};
  \draw[flow] (backlog) -- (worker);

  \draw[aconn] (8.40,8.68) -- (worker.north);
  \node[font=\parallaxlabelfont, text=parallaxhead-blue, anchor=south, align=center] at (8.40,8.70)
        {Act\\[-2pt]From Agent Policy (Fig.~\ref{fig:agent-loop})};
  \draw[flow] (worker.north east) to[bend left=12] (manual.west);
  \draw[flow] (worker.south east) to[bend right=12] (bot.west);
  \draw[flow] (manual.east) to[bend left=12] (done.north west);
  \draw[flow] (bot.east)    to[bend right=12] (done.south west);

  \node[riskB, text width=2.8cm] (latent) at (8.40,5.20)
        {Sample Latent Error\\At Attempt Start};
  \node[expB, text width=2.8cm] (exp) at (11.90,5.20)
        {AI Use Builds Expertise $e$\\Can Lower AI Error Risk};
  \draw[gflow] (exp.west) -- (latent.east);
  \draw[rflow] (worker.south) -- (latent.north);

  \node[idleB] (idle) at (15.40,5.30) {Time Before\\Next Task};
  \pic at ([shift={(0.25,-0.27)}]idle.north west) {clock=gray};
  \draw[flow] (done.south) -- node[slbl, right, pos=0.45, align=left]{If No Task\\Is Available} (idle.north);

  \node[stageM, text width=1.9cm] (review) at (15.60,2.30) {};
  \node[font=\parallaxlabelfont, inner sep=0pt] at ([yshift=0.247cm]review.center) {\textbf{Review Queue}};
  \node[queueCard, draw=teal!60, fill=teal!8] at ([xshift=-0.66cm,yshift=-0.2cm]review.center) {};
  \node[queueCard, draw=teal!60, fill=teal!8] at ([xshift=-0.22cm,yshift=-0.2cm]review.center) {};
  \node[queueCard, draw=teal!60, fill=teal!8] at ([xshift=0.22cm,yshift=-0.2cm]review.center) {};
  \node[queueCard, draw=teal!60, fill=teal!8] at ([xshift=0.66cm,yshift=-0.2cm]review.center) {};
  \draw[flow] (done.east) -- ++(1.00,0)
        node[slbl, above, pos=0.5]{Submit} |- (review.east);

  \node[decM] (mgr) at (12.35,2.30) {Review\\Mode};
  \node[optMan, text width=2.85cm] (mrev) at (8.60,3.00)
        {\textbf{Manual Review}\\[1.9pt]Takes Time\\Higher Detection Rate $q_{\mathrm{M}}$};
  \node[optAIt, text width=2.85cm] (airev) at (8.60,1.60)
        {\textbf{AI-Assisted Review}\\[1.9pt]Immediate\\Lower Detection Rate $q_{\mathrm{AI}}$};
  \pic at ([shift={(0.25,-0.27)}]mrev.north west) {stickman=orange};
  \pic at ([shift={(0.25,-0.28)}]airev.north west) {robot=teal};
  \node[outB, text width=3.4cm] (out) at (3.35,2.25)
        {\textbf{Task Status}\\[1.9pt]
         {\color{okgreen}\parallaxlabelfont \parallaxsymbol{\checkmark}Approved without Incident}\\
         {\color{riskred}\parallaxlabelfont \parallaxsymbol{\circlearrowleft}Rework Required}\\
         {\color{riskred}\parallaxlabelfont \parallaxsymbol{\triangle}Approved with Incident}};

  \draw[flow] (review.west) -- (mgr.east);
  \draw[flow] (mgr.north west) to[bend right=12] (mrev.east);
  \draw[flow] (mgr.south west) to[bend left=12] (airev.east);
  \draw[flow] (mrev.west)  to[bend right=12] ([yshift=0.30cm]out.east);
  \draw[flow] (airev.west) to[bend left=12]  ([yshift=-0.30cm]out.east);

  \draw[rflow] ([xshift=-0.14cm]out.north) to[bend left=9]
        node[lbl, left, text=riskred, pos=0.62]{\parallaxsymbol{\circlearrowleft}Return to Front} (reworkcard.south);
  \draw[rflow] (latent.west) to[bend right=14]
        node[font=\parallaxlabelfont, text=riskred, above left, pos=0.2] {If Undetected} ([xshift=0.30cm]out.north);

  \draw[aconn] (out.south) -- (3.35,0.56);
  \node[font=\parallaxlabelfont, text=parallaxhead-blue, anchor=north, align=center] at (3.35,0.48)
        {Task Feedback to Agent Policy (Fig.~\ref{fig:agent-loop})};

\end{tikzpicture}%
}
    \end{minipage}}
  \fi
\caption{\textbf{Action environment.} This expands the Action box of Figure~\ref{fig:agent-loop}. The action environment drives the simulation by capturing a narrow version of the work environment under study. Here, tasks arrive in a timed queue (release interval $\Delta$). Workers choose between manual work (duration $T_{\mathrm{M}}$) and AI-assisted work (duration $T_{\mathrm{AI}}$) while managers review submissions alongside their own work. A caught latent error returns the task to the front of the queue for rework, while an uncaught one surfaces as an incident at approval. AI starts with a higher error risk, which falls as AI use builds expertise $e$. Agents never see $e$, so they judge AI reliability from what they observe and hear.}
  \label{fig:work-env}
\end{figure*}

\subsection{Case Study: Organizational AI Adoption}
\label{sec:parallax-universe}

We use Parallax to study AI adoption in an organization. In this setting, rule-governed actions and social interactions both shape behaviour. The case study was co-developed with SMEs to investigate how incentives might encourage employees to try AI-assisted work and return to it after setbacks. Knowledge of how work is assigned, reviewed and discussed in the organization guided the choice of work rules and communication arrangements for the action and social environments, balancing simulation fidelity with feasibility. SMEs took part in designing the work rules, selecting the tested intervention and interpreting results. The organization approved its records for use in this study. These records contain no employee correspondence, and all names shown are pseudonyms. Simulation code, prompts and run records are not publicly available for privacy and confidentiality reasons.

\enlargethispage{\baselineskip}
How employees approach a task can affect how long it takes and whether it needs rework. For instance, a worker might finish a draft early with AI and spend some of the saved time on revisions after the review. The action environment models duration, error risk and managerial review for manual and AI-assisted work (Section~\ref{sec:work-env}).

Information in an organization propagates through shared channels and in private. A worker might ask a colleague privately how they check AI output and later share the approach in a division channel.  The social environment captures these opportunities through an organization-wide channel, nested division channels and private contacts based on reporting and peer ties (Section~\ref{sec:social-env}).

Employees bring different responsibilities, priorities and experiences to the same decision about whether to use AI. Their personalities and history of work and discussions influence their internal beliefs. Here, Parallax's agent policy draws on experiences, goals, accumulated memories and a conditioned persona generated from organizational context and masked work records (Section~\ref{sec:agent}).

Workplace adoption develops over long horizons as employees experience the consequences of their choices and hear about colleagues' accounts, which in turn makes our case study a useful testing ground for Parallax, a framework built around a rule-governed environment and social interactions. The same work rules and organizational structure provide a common setting for comparing incentives across runs and for tracing the events, conversations and beliefs that inform the discovery of new interventions.

\begin{figure*}[!t]
\iflatexml
\centering
\includegraphics[width=\linewidth]{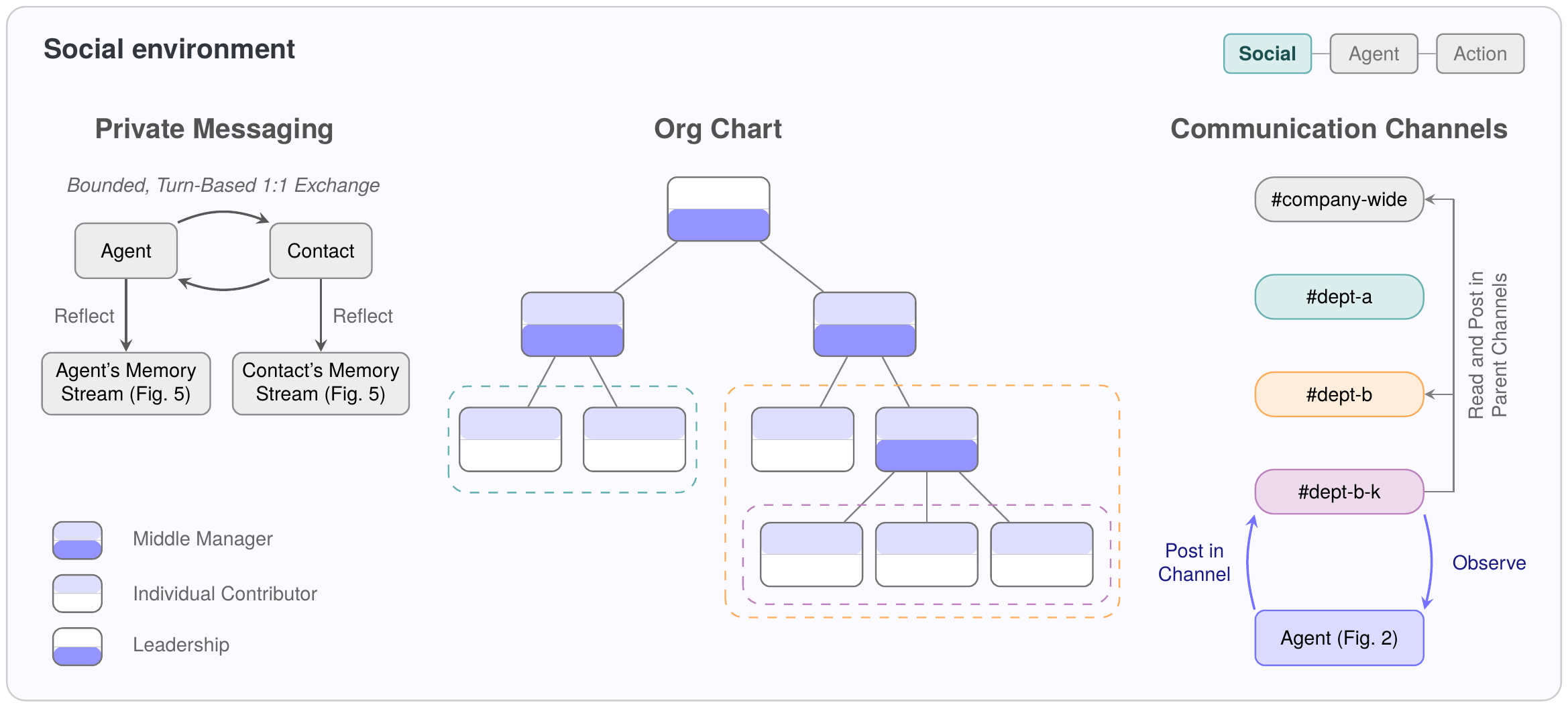}
\else

  \centering
  \resizebox{5.8in}{!}{%
    \begin{minipage}{5.5in}\centering
\resizebox{\linewidth}{!}{%
\parallaxfigurefonts{17.551cm}%
\begin{tikzpicture}[
    >=stealth,
    line width={0.4pt*\parallaxscale},   %
    font=\parallaxlabelfont,
    role/.style={draw=black!55, rounded corners=3pt, minimum width=1.15cm,
      minimum height=0.72cm, inner sep=1.2pt},
    ic/.style={role, path picture={
      \fill[blue!13] (path picture bounding box.north west) rectangle (path picture bounding box.east);
      \fill[white]   (path picture bounding box.west) rectangle (path picture bounding box.south east);
      \draw[black!22, line width=0.2pt] (path picture bounding box.west) -- (path picture bounding box.east);}},
    dual/.style={role, path picture={
      \fill[blue!13] (path picture bounding box.north west) rectangle (path picture bounding box.east);
      \fill[blue!42] (path picture bounding box.west) rectangle (path picture bounding box.south east);
      \draw[black!22, line width=0.2pt] (path picture bounding box.west) -- (path picture bounding box.east);}},
    root/.style={role, path picture={
      \fill[white]   (path picture bounding box.north west) rectangle (path picture bounding box.east);
      \fill[blue!42] (path picture bounding box.west) rectangle (path picture bounding box.south east);
      \draw[black!22, line width=0.2pt] (path picture bounding box.west) -- (path picture bounding box.east);}},
    tedge/.style={black!50},   %
    team/.style={dashed, rounded corners=6pt},
    pill/.style={draw, rounded corners=6pt, align=center, font=\parallaxlabelfont,
      inner sep=3pt, minimum width=1.9cm, minimum height=0.5cm, text height={3.6pt*\parallaxscale}, text depth=0pt},
    pillcw/.style={pill, fill=gray!14, draw=black!45},
    pilla/.style={pill, fill=teal!14, draw=teal!60},
    pillb/.style={pill, fill=orange!14, draw=orange!65},
    pillbb/.style={pill, fill=violet!14, draw=violet!50},
    hdr/.style={parallax heading, anchor=center, text=black!68},
    lbl/.style={font=\parallaxlabelfont, align=center},
    slbl/.style={font=\parallaxlabelfont, text=black!60, align=center},
    box/.style={draw=black!45, rounded corners=3pt, align=center, font=\parallaxlabelfont, inner sep=3pt},
    store/.style={box, fill=gray!14, minimum width=2.5cm, minimum height=0.7cm},
    simple/.style={draw=black!45, rounded corners=3pt, align=center, fill=gray!14,
      minimum height=0.62cm, minimum width=1.15cm, inner sep=2pt, font=\parallaxlabelfont, text height={3.6pt*\parallaxscale}, text depth=0pt},
    aconn/.style={->, line width={0.6pt*\parallaxscale}, blue!55},
    flow/.style={->, line width={0.6pt*\parallaxscale}, black!65}
  ]

  \node[draw=black!20, rounded corners=6pt, fill=blue!2,
        minimum width=17.551cm, minimum height=7.833cm] (panel) at (8.428,6.909) {};
  \parallaxtitle{Social environment}
  \parallaxchain{parallax chip on=teal}{parallax chip}{parallax chip}

  \node[hdr] at (2.0,9.45) {Private Messaging};
  \node[hdr] at (7.69,9.45) {Org Chart};
  \node[hdr] at (14.70,9.45) {Communication Channels};

  \begin{scope}[yshift=-0.13cm]
  \node[slbl, anchor=north] at (2.1,9.15) {\itshape Bounded, Turn-Based 1:1 Exchange};
  \node[simple] (ag) at (1.0,8.2) {Agent};
  \node[simple] (ct) at (3.2,8.2) {Contact};
  \draw[flow] (ag.north east) to[bend left=24] (ct.north west);
  \draw[flow] (ct.south west) to[bend left=24] (ag.south east);
  \node[store, minimum width=1.9cm] (agmem) at (1.0,6.7)
        {\parallaxlabelfont Agent's Memory\\\parallaxlabelfont Stream (Fig.~\ref{fig:agent-model})};
  \node[store, minimum width=1.9cm] (ctmem) at (3.2,6.7)
        {\parallaxlabelfont Contact's Memory\\\parallaxlabelfont Stream (Fig.~\ref{fig:agent-model})};
  \draw[flow] (ag.south) -- node[slbl, left]{Reflect} (agmem.north);
  \draw[flow] (ct.south) -- node[slbl, right]{Reflect} (ctmem.north);
  \end{scope}

  \node[dual, minimum width=0.55cm, minimum height=0.42cm] at (0.45,4.8) {};
  \node[anchor=west, font=\parallaxlabelfont, text=black!60] at (0.95,4.8) {Middle Manager};
  \node[ic, minimum width=0.55cm, minimum height=0.42cm] at (0.45,4.2) {};
  \node[anchor=west, font=\parallaxlabelfont, text=black!60] at (0.95,4.2) {Individual Contributor};
  \node[root, minimum width=0.55cm, minimum height=0.42cm] at (0.45,3.6) {};
  \node[anchor=west, font=\parallaxlabelfont, text=black!60] at (0.95,3.6) {Leadership};

  \begin{scope}[xshift=-0.31cm, yshift=-0.31cm]
  \node[root] (lead) at (8.0,8.85) {};
  \node[dual] (mgrA) at (6.35,7.55) {};
  \node[dual] (mgrB) at (9.65,7.55) {};
  \node[ic]   (r1)   at (5.65,6.25) {};
  \node[ic]   (r2)   at (7.05,6.25) {};
  \node[ic]   (r3)   at (8.95,6.25) {};
  \node[dual] (r4)   at (10.35,6.25) {};
  \node[ic]   (x1)   at (9.05,4.95) {};
  \node[ic]   (x2)   at (10.35,4.95) {};
  \node[ic]   (x3)   at (11.65,4.95) {};
  \draw[tedge] (lead) -- (mgrA);
  \draw[tedge] (lead) -- (mgrB);
  \draw[tedge] (mgrA) -- (r1);
  \draw[tedge] (mgrA) -- (r2);
  \draw[tedge] (mgrB) -- (r4);
  \draw[tedge] (mgrB) -- (r3);
  \draw[tedge] (r4) -- (x1);
  \draw[tedge] (r4) -- (x2);
  \draw[tedge] (r4) -- (x3);

  \draw[team, teal!60]   (4.95,5.65) rectangle (7.75,6.85);
  \draw[team, orange!65] (8.075,4.24) rectangle (12.525,6.86);
  \draw[team, violet!50] (8.275,4.39) rectangle (12.425,5.51);
  \end{scope}

  \begin{scope}[xshift=0.05cm]
  \node[pillcw] (cw)  at (14.65,8.65) {\#company-wide};
  \node[pilla]  (da)  at (14.65,7.55) {\#dept-a};
  \node[pillb]  (db)  at (14.65,6.45) {\#dept-b};
  \node[pillbb] (dbb) at (14.65,5.35) {\#dept-b-k};

  \draw[black!50] (dbb.east) -- (15.94,5.35) -- (15.94,8.65);
  \draw[->, black!50] (15.94,6.45) -- (db.east);
  \draw[->, black!50] (15.94,8.65) -- (cw.east);
  \node[slbl, rotate=90] at (16.32,7.0)
        {Read and Post in\\Parent Channels};

  \node[simple, fill=blue!14, draw=blue!55, minimum width=1.9cm] (agent) at (14.65,3.7) {Agent (Fig.~\ref{fig:agent-loop})};
  \draw[aconn] (agent.north west) to[bend left=15] (dbb.south west);
  \draw[aconn] (dbb.south east) to[bend left=15] (agent.north east);
  \node[font=\parallaxlabelfont, text=parallaxhead-blue, align=center, anchor=east] at (13.55,4.55) {Post in\\Channel};
  \node[font=\parallaxlabelfont, text=parallaxhead-blue, anchor=west] at (15.80,4.55) {Observe};
  \end{scope}

\end{tikzpicture}%
}
    \end{minipage}}
  \fi
\caption{\textbf{Social environment.} This expands the Social box of Figure~\ref{fig:agent-loop}. Coloured groups in the reporting hierarchy (centre) correspond to division channels (right). Agents can read and post in channels along their division hierarchy and in the company-wide channel. Private exchanges (left) follow reporting and peer ties, and each participant can record their own interpretation in memory (Figure~\ref{fig:agent-model}). The model reflects how information circulates in workplaces, where organizational ties and choices about whom to tell shape what colleagues learn from one another.}
  \label{fig:social-env}
\end{figure*}

\enlargethispage{\baselineskip}
\subsection{Action Environment}
\label{sec:work-env}

We designed the action environment with task queues, latent errors, manager reviews and expertise to capture salient elements of the work environment (Figure~\ref{fig:work-env}). Workers choose how to do tasks, and managers choose how to review submissions. The timing and probability constants are organization-dependent; hence, we co-developed them with SMEs to reflect plausible assumptions about work assignment, completion and review. As these values reflect how the organization operates, we do not report them.

\subsubsection{Task release and execution} Workers see task titles and timing cues before choosing the execution mode. Effort estimates from task records set the manual duration $T_{\mathrm{M}}$, rounded to whole hours with a one-hour minimum. Positive constants $\alpha$ and $\beta$ scale AI-assisted duration and release spacing, respectively. The AI-assisted duration $T_{\mathrm{AI}}$ and the interval $\Delta$ from a task's scheduled release to the next are
\[
  T_{\mathrm{AI}} = \lceil \alpha T_{\mathrm{M}} \rceil,
  \qquad
  \Delta = \lceil \beta T_{\mathrm{M}} \rceil.
\]
The release schedule represents the pace managers expect and runs independently of when workers submit. Finishing early can leave an idle buffer to communicate or pass an opportunity to act. Falling behind can leave new tasks waiting. When a worker's queue is exhausted, the engine replenishes it from the task templates.

\subsubsection{Latent errors} When an attempt starts, the engine samples whether it contains a latent error. The error probability is the constant $p_{\mathrm{M}}$ for manual work and $p_{\mathrm{AI}}(e)$ for AI-assisted work, where $e$ is the worker's hidden expertise score. Keeping the draw hidden during execution separates the time savings workers see at submission from the quality feedback they receive at review or approval.

\subsubsection{Review queue} Submitting moves the task to the assigning manager's review queue and frees the worker to start the next released task. The engine approves submissions automatically if the assigning manager is outside the simulated roster. Managers balance reviews with their own assignments, and therefore feedback can lag behind the submission. In this case study, AI-assisted review is immediate once selected, whereas manual review takes time. For submissions with a latent error, the engine samples whether review detects it, with fixed probabilities $q_{\mathrm{M}}$ and $q_{\mathrm{AI}}$ for manual and AI-assisted review, respectively. A caught error returns the task to the front of the worker's queue, where rework takes priority and the worker chooses the execution mode once again. An uncaught error surfaces as an incident at approval. Approvals, rework and incidents enter the worker's memory. The run record preserves these events alongside any account the worker later shares (Section~\ref{sec:agent}).

\subsubsection{Expertise} To model learning through use, the engine computes an expertise score $e\in[0,1]$ from the number of attempts in a fixed lookback window and the share of tasks that used AI. With constants $p_0$ and $p_{\min}$ denoting the base and minimum AI error probabilities, respectively, AI error risk falls with expertise according to
\[
  p_{\mathrm{AI}}(e)=(1-e)p_0+e p_{\min}.
\]
The score stays hidden in order for workers to form their own judgement of AI reliability from work feedback and conversations.

\subsection{Social Environment}
\label{sec:social-env}

After a task comes back for rework, a worker might ask a colleague for advice privately or share the experience in a division channel. The social environment defines the audiences workers can reach (Figure~\ref{fig:social-env}). What colleagues hear can inform their own choices about AI.

\begin{figure*}[!t]
\iflatexml
\centering
\includegraphics[width=\linewidth]{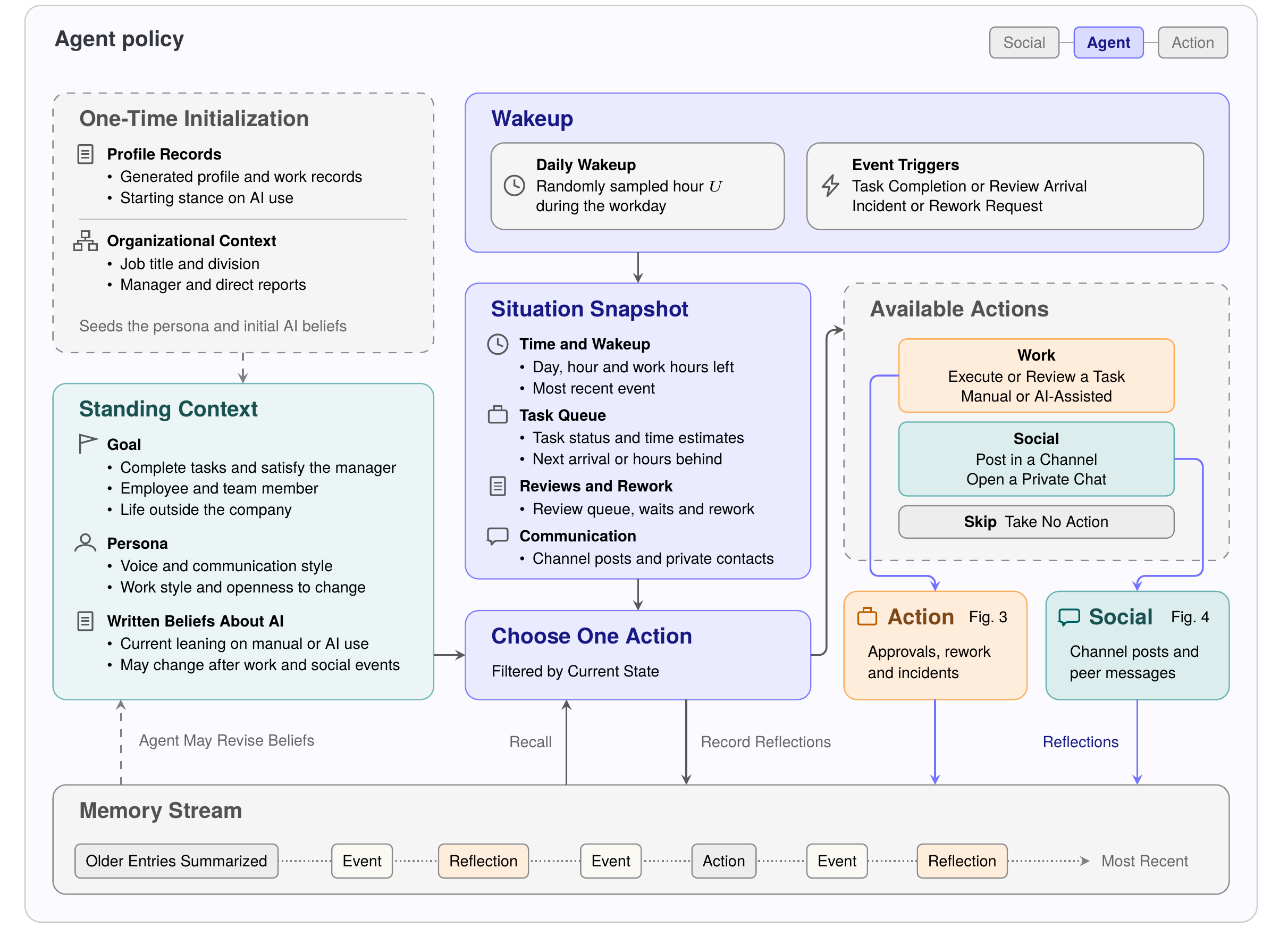}
\else

  \centering
  \resizebox{5.8in}{!}{%
    \begin{minipage}{5.5in}\centering
\resizebox{\linewidth}{!}{%
\parallaxfigurefonts{16.340cm}%
\begin{tikzpicture}[
  >=stealth,
  line width={0.4pt*\parallaxscale},   %
  font=\parallaxlabelfont,
  header/.style={parallax heading},
  item/.style={parallax item},
  detail/.style={parallax text},
  point/.style={detail, execute at begin node={\textbullet\enspace}},
  region/.style={rounded corners=5pt},
  flow/.style={->, line width={0.6pt*\parallaxscale}, black!65, rounded corners=3pt},
  envflow/.style={flow, blue!55},
  memoryflow/.style={flow},
  inputflow/.style={flow, dashed, black!50},
  notelabel/.style={font=\parallaxlabelfont, inner sep=1.5pt},
  chip/.style={draw=black!45, fill=parallaxivory, rounded corners=2pt,
    minimum height=0.45cm, inner xsep=4pt, font=\parallaxlabelfont, text height={3.6pt*\parallaxscale}, text depth=0pt},
  pics/organization/.style={code={
    \draw[line width=0.62pt] (-0.052,0.045) rectangle (0.052,0.132)
      (-0.151,-0.126) rectangle (-0.047,-0.039)
      (0.047,-0.126) rectangle (0.151,-0.039);
    \draw[line width=0.62pt] (0,0.045)--(0,0.006)
      (-0.099,-0.039)--(-0.099,0.006)--(0.099,0.006)--(0.099,-0.039);
  }},
  pics/bolt/.style={code={
    \draw[line width=0.65pt, line join=round]
      (0.035,0.139)--(-0.105,-0.020)--(-0.012,-0.020)
      --(-0.041,-0.143)--(0.110,0.024)--(0.018,0.024)--cycle;
  }},
  pics/clock/.style={code={
    \draw[line width=0.65pt] (0,0) circle (0.13);
    \draw[line width=0.65pt] (0,0.08)--(0,0)--(0.07,-0.03);
  }},
  pics/flag/.style={code={
    \draw[line width=0.65pt] (-0.07,-0.12)--(-0.07,0.13)--(0.14,0.075)--(-0.07,0.018);
  }},
  pics/person/.style={code={
    \draw[line width=0.65pt] (0,0.062) circle (0.061);
    \draw[line width=0.65pt] (-0.135,-0.105) .. controls (-0.13,0.007) and (0.13,0.007) .. (0.135,-0.105);
  }},
  pics/document/.style={code={
    \draw[line width=0.65pt, rounded corners=0.4pt] (-0.095,-0.12) rectangle (0.095,0.12);
    \draw[line width=0.58pt] (-0.055,0.047)--(0.055,0.047) (-0.055,0)--(0.055,0) (-0.055,-0.047)--(0.055,-0.047);
  }},
  pics/task/.style={code={
    \draw[line width=0.65pt, rounded corners=0.6pt] (-0.12,-0.10) rectangle (0.12,0.065);
    \draw[line width=0.65pt] (-0.05,0.065)--(-0.05,0.12)--(0.05,0.12)--(0.05,0.065);
  }},
  pics/message/.style={code={
    \draw[line width=0.65pt, rounded corners=0.7pt]
      (-0.13,-0.065)--(-0.13,0.10)--(0.13,0.10)--(0.13,-0.065)
      --(-0.043,-0.065)--(-0.085,-0.125)--(-0.085,-0.065)--cycle;
  }}
]
  \node[draw=black!20, rounded corners=6pt, fill=blue!2, minimum width=16.340cm, minimum height=12.153cm]
    (panel) at (8.200,6.507) {};
  \parallaxtitle{Agent policy}
  \parallaxchain{parallax chip}{parallax chip on=blue}{parallax chip}

  \draw[region, black!45, dashed, fill=gray!8] (0.40,7.98) rectangle (5.45,11.42);
  \node[header, text=black!68] at (0.74,11.08) {One-Time Initialization};
  \pic[black!65] at (0.83,10.61) {document};
  \node[item] at (1.11,10.61) {Profile Records};
  \node[point] at (1.11,10.31) {Generated profile and work records};
  \node[point] at (1.11,10.03) {Starting stance on AI use};
  \draw[black!23, line width=0.45pt] (0.74,9.745)--(5.10,9.745);
  \pic[black!65] at (0.83,9.46) {organization};
  \node[item] at (1.11,9.46) {Organizational Context};
  \node[point] at (1.11,9.16) {Job title and division};
  \node[point] at (1.11,8.88) {Manager and direct reports};
  \node[detail, text=black!60] at (0.74,8.33) {Seeds the persona and initial AI beliefs};

  \draw[region, teal!55, fill=teal!8] (0.40,3.38) rectangle (5.45,7.57);
  \node[header, text=parallaxhead-teal] at (0.74,7.23) {Standing Context};
  \pic[black!65] at (0.83,6.76) {flag};
  \node[item] at (1.11,6.76) {Goal};
  \node[point] at (1.11,6.46) {Complete tasks and satisfy the manager};
  \node[point] at (1.11,6.18) {Employee and team member};
  \node[point] at (1.11,5.90) {Life outside the company};
  \pic[black!65] at (0.83,5.45) {person};
  \node[item] at (1.11,5.45) {Persona};
  \node[point] at (1.11,5.15) {Voice and communication style};
  \node[point] at (1.11,4.87) {Work style and openness to change};
  \pic[black!65] at (0.83,4.42) {document};
  \node[item] at (1.11,4.42) {Written Beliefs About AI};
  \node[point] at (1.11,4.12) {Current leaning on manual or AI use};
  \node[point] at (1.11,3.84) {May change after work and social events};
  \draw[inputflow] (2.92,7.98)--(2.92,7.57);

  \draw[region, blue!50, fill=blue!8] (5.87,9.31) rectangle (16.0,11.42);
  \node[header, text=parallaxhead-blue] at (6.21,11.08) {Wakeup};
  \draw[region, black!45, fill=gray!8] (6.21,9.61) rectangle (10.10,10.76);
  \pic[black!65] at (6.52,10.195) {clock};
  \node[item] at (6.80,10.465) {Daily Wakeup};
  \node[detail] at (6.80,10.185) {Randomly sampled hour $U$};
  \node[detail] at (6.80,9.925) {during the workday};
  \draw[region, black!45, fill=gray!8] (10.40,9.61) rectangle (15.66,10.76);
  \pic[black!65] at (10.71,10.195) {bolt};
  \node[item] at (10.99,10.465) {Event Triggers};
  \node[detail] at (10.99,10.185) {Task Completion or Review Arrival};
  \node[detail] at (10.99,9.925) {Incident or Rework Request};

  \draw[region, blue!50, fill=blue!8] (5.87,4.98) rectangle (10.45,8.90);
  \node[header, text=parallaxhead-blue] at (6.21,8.56) {Situation Snapshot};
  \pic[black!65] at (6.30,8.09) {clock};
  \node[item] at (6.58,8.09) {Time and Wakeup};
  \node[point] at (6.58,7.79) {Day, hour and work hours left};
  \node[point] at (6.58,7.51) {Most recent event};
  \pic[black!65] at (6.30,7.15) {task};
  \node[item] at (6.58,7.15) {Task Queue};
  \node[point] at (6.58,6.85) {Task status and time estimates};
  \node[point] at (6.58,6.57) {Next arrival or hours behind};
  \pic[black!65] at (6.30,6.21) {document};
  \node[item] at (6.58,6.21) {Reviews and Rework};
  \node[point] at (6.58,5.91) {Review queue, waits and rework};
  \pic[black!65] at (6.30,5.55) {message};
  \node[item] at (6.58,5.55) {Communication};
  \node[point] at (6.58,5.25) {Channel posts and private contacts};

  \draw[region, blue!50, fill=blue!8] (5.87,3.38) rectangle (10.45,4.56);
  \node[header, text=parallaxhead-blue] at (6.21,4.22) {Choose One Action};
  \node[detail] at (6.21,3.76) {Filtered by Current State};
  \draw[flow] (8.16,9.31)--(8.16,8.90);
  \draw[flow] (8.16,4.98)--(8.16,4.56);
  \draw[flow] (5.45,3.97)--(5.87,3.97);

  \draw[region, black!45, dashed, fill=gray!8] (10.89,5.225) rectangle (16.0,8.90);
  \node[header, text=black!68] at (11.23,8.56) {Available Actions};
  \draw[draw=orange!65, fill=orange!14, rounded corners=3pt] (11.62,7.19) rectangle (15.27,8.16);
  \node[item, anchor=center] at (13.445,7.945) {Work};
  \node[detail, anchor=center] at (13.445,7.665) {Execute or Review a Task};
  \node[detail, anchor=center] at (13.445,7.405) {Manual or AI-Assisted};
  \draw[draw=teal!60, fill=teal!14, rounded corners=3pt] (11.62,6.08) rectangle (15.27,7.06);
  \node[item, anchor=center] at (13.445,6.84) {Social};
  \node[detail, anchor=center] at (13.445,6.56) {Post in a Channel};
  \node[detail, anchor=center] at (13.445,6.30) {Open a Private Chat};
  \draw[draw=black!45, fill=gray!14, rounded corners=3pt] (11.62,5.52) rectangle (15.27,5.95);
  \node[detail, anchor=center] at (13.445,5.735) {\textbf{Skip}\enspace Take No Action};
  \draw[flow] (10.45,3.97)--(10.66,3.97)--(10.66,8.28)--(10.89,8.28);

  \draw[region, orange!65, fill=orange!14] (10.89,3.38) rectangle (13.32,4.815);
  \pic[orange!75!black] at (11.20,4.475) {task};
  \node[header, text=parallaxhead-orange] at (11.46,4.475) {Action};
  \node[detail, anchor=east] at (13.07,4.475) {Fig.~\ref{fig:work-env}};
  \node[detail] at (11.20,4.015) {Approvals, rework};
  \node[detail] at (11.20,3.735) {and incidents};
  \draw[region, teal!60, fill=teal!14] (13.57,3.38) rectangle (16.0,4.815);
  \pic[teal!75!black] at (13.88,4.475) {message};
  \node[header, text=parallaxhead-teal] at (14.14,4.475) {Social};
  \node[detail, anchor=east] at (15.75,4.475) {Fig.~\ref{fig:social-env}};
  \node[detail] at (13.88,4.015) {Channel posts and};
  \node[detail] at (13.88,3.735) {peer messages};
  \draw[envflow] (11.62,7.675)--(11.24,7.675)--(11.24,5.02)--(12.10,5.02)--(12.10,4.815);
  \draw[envflow] (15.27,6.57)--(15.65,6.57)--(15.65,5.02)--(14.78,5.02)--(14.78,4.815);
  \draw[envflow] (12.10,3.38)--(12.10,2.25);
  \draw[envflow] (14.78,3.38)--(14.78,2.25);
  \node[notelabel, anchor=east, text=parallaxhead-blue] at (14.60,2.82) {Reflections};

  \draw[region, black!45, fill=gray!8] (0.40,0.80) rectangle (16.0,2.25);
  \node[header, text=black!68] at (0.74,1.91) {Memory Stream};
  \draw[->, black!50, densely dotted, line width=0.65pt] (2.04,1.24)--(14.15,1.24);
  \node[chip, fill=gray!14] at (2.04,1.24) {Older Entries Summarized};
  \node[chip] at (4.50,1.24) {Event};
  \node[chip, fill=orange!14] at (6.11,1.24) {Reflection};
  \node[chip] at (7.80,1.24) {Event};
  \node[chip, fill=gray!14] at (9.30,1.24) {Action};
  \node[chip] at (10.80,1.24) {Event};
  \node[chip, fill=orange!14] at (12.46,1.24) {Reflection};
  \node[font=\parallaxlabelfont, anchor=west, text=black!60, inner sep=0pt] at (14.30,1.24) {Most Recent};
  \draw[memoryflow] (7.21,2.25)--(7.21,3.38);
  \node[notelabel, anchor=east, text=black!60] at (7.08,2.82) {Recall};
  \draw[memoryflow] (8.80,3.38)--(8.80,2.25);
  \node[notelabel, anchor=west, text=black!60] at (8.93,2.82) {Record Reflections};
  \draw[inputflow] (1.30,2.25)--(1.30,3.38);
  \node[notelabel, anchor=west, text=black!60] at (1.48,2.82) {Agent May Revise Beliefs};
\end{tikzpicture}%
}
    \end{minipage}}
  \fi
\caption{\textbf{Agent policy.} This expands the Agent Policy box of Figure~\ref{fig:agent-loop}. Parallax uses profile and organizational records to ground each agent in a recognizable workplace role, with a work style, a communication style and a starting stance on AI use. These characteristics can shape how agents interpret a setback or a colleague's advice. At each decision wakeup, the agent draws on its goal, persona, written beliefs, current situation and recalled memory to choose one available action. Private reflections at wakeups and after private chats give the agent space to think through its beliefs and consider how they might guide its work choices or what it says to colleagues. Work events, actions and reflections enter the agent's memory stream. Recent entries are presented first, and older entries are summarized. Agents can revise their written beliefs over time.}
  \label{fig:agent-model}
\end{figure*}

\subsubsection{Public channels} Channels follow the organization's division hierarchy so workers can discuss work locally or reach a wider audience. They can read and post in available channels for their division and its parent divisions, as well as the company-wide channel. Seeing recent messages gives workers context to respond to colleagues or share experiences of their own.

\subsubsection{Private exchanges} Workers can message their manager, direct reports and colleagues with the same manager. Other contacts sampled from the roster extend conversations beyond those ties. Participants take turns responding, drawing on their own persona, beliefs and memories. Both receive the transcript afterwards and can record separate reflections in memory, which lets them carry different interpretations into their later decisions (Section~\ref{sec:agent}). The run log retains the transcript alongside their reflections. Public posts and private exchanges use different behavioural instructions.

\subsection{Agent Policy}
\label{sec:agent}

\enlargethispage{\baselineskip}
Modelling individuals realistically helps capture the local effects that shape emergent behaviour across the simulation. Each simulated worker starts with a generated persona. Recent memories and summaries of earlier entries provide context for decisions, whereas reflections give workers an opportunity to revise their own written beliefs. Alongside SME guidance, organizational records ground these profiles, and an LLM draws on this context to select each worker's actions stochastically (Figure~\ref{fig:agent-model}). We chose GPT-4.1 for its balance of capability, cost and speed over about 10,000 model calls per run, as the study compares patterns across runs rather than individual behaviour.

\subsubsection{Worker initialization} 
\begin{figure}[!t]
\iflatexml
\centering
\includegraphics[width=480pt]{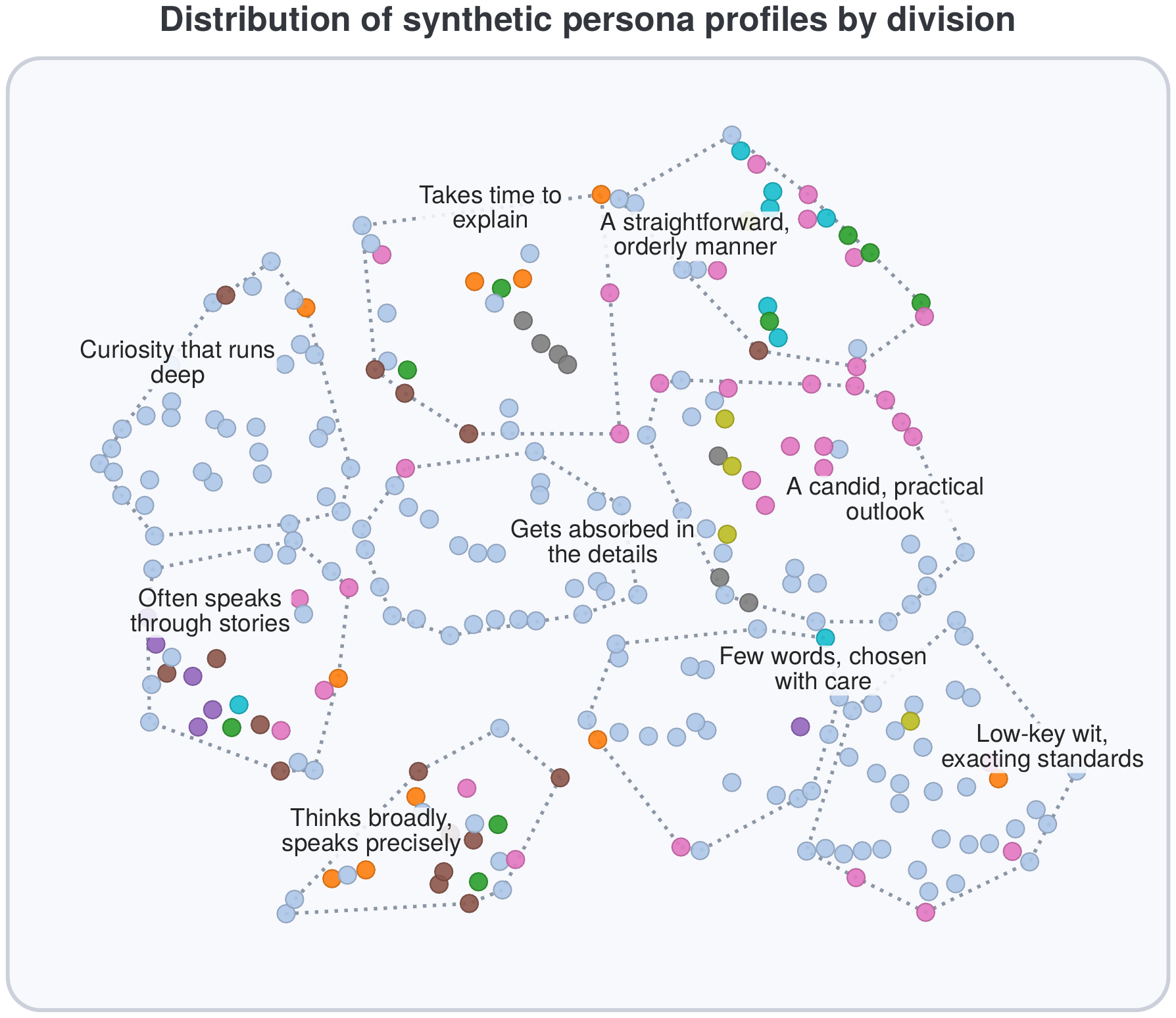}
\else

  \centering
  \includegraphics[width=0.88\linewidth,pagebox=cropbox]{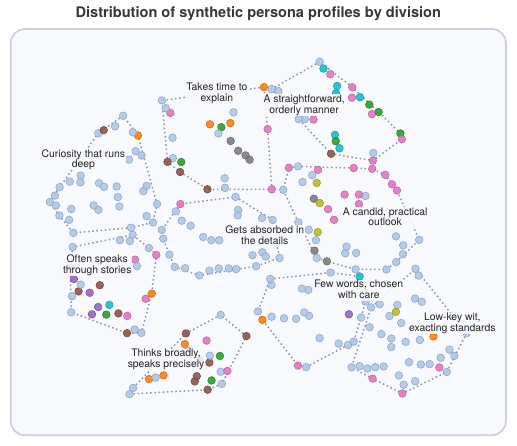}
  \fi
\caption{\textbf{Generated personas vary within and across divisions.} Each point represents a synthetic profile, and each colour denotes a different division. Dotted outlines enclose nine $k$-means groups in the t-SNE projection as a visual guide. Labels summarize recurring personality traits.}
  \label{fig:tsne}
\end{figure}

An LLM generates a synthetic profile from the worker's role, seniority, division, reporting relationships and available work records. This context influences how the simulated worker might communicate, approach assignments and respond to change. Figure~\ref{fig:tsne} illustrates the range of generated personality descriptions. Personality traits and starting attitudes towards AI serve as modelling assumptions about how workers might vary within and across divisions. The distribution of these dispositions across teams can affect how behaviour evolves, since workers in the same division may face similar demands and hear from many of the same colleagues.
\par

\subsubsection{Decision opportunities} To stagger workers' activity across the working day, we randomly wake up each agent once a day. For an $H$-hour workday ($H=8$ in this study), its hour $U$ is sampled uniformly from $\{0,\ldots,H-1\}$. Task releases, review submissions and incident reports can trigger wakeups, allowing workers to respond as circumstances change.

At a decision wakeup, workers see the time left, their tasks, pending reviews, and the posts and private messages available to them. The policy draws on this snapshot, as well as the worker's persona, goals, beliefs and memories, to reason and select one available action.

\subsubsection{Memory and beliefs} Memory gives workers a record of what happened, and written beliefs carry their current view of AI into later decisions. Workers can reflect at wakeups, and each participant receives a separate reflection trigger after a private conversation. Their reflections enter a time-ordered stream alongside work events and actions, with recent entries presented first and older ones summarized, much like short-term and long-term memory. Workers can weigh new feedback against earlier experiences and revise their free-form written beliefs when their views change. The engine separately maintains a numeric AI-use state that it updates after work feedback.
\par

\begin{figure*}[!b]
\iflatexml
\centering
\includegraphics[width=\linewidth]{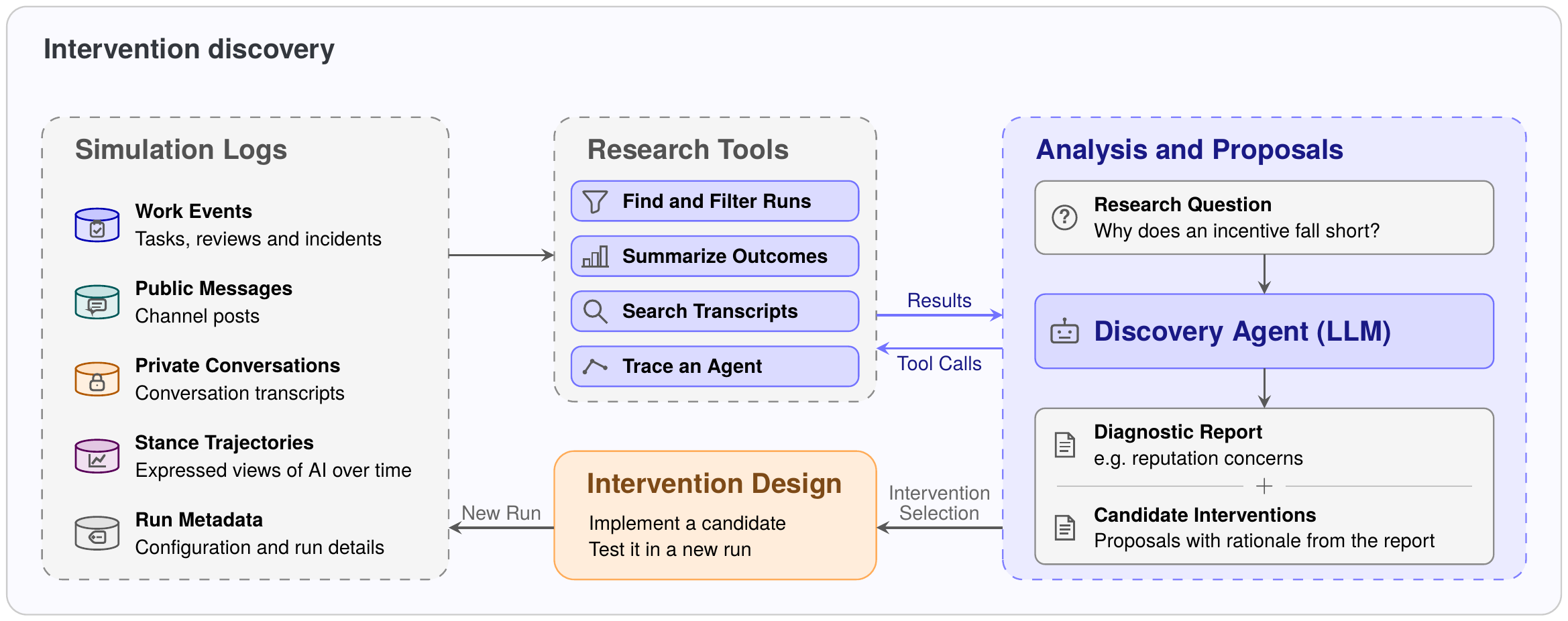}
\else

  \makeatletter
  \global\advance\count\@currbox by \numexpr(16-\ftype@figure)*32\relax
  \makeatother
  \centering
  \resizebox{5.8in}{!}{%
    \begin{minipage}{5.5in}\centering
\resizebox{\linewidth}{!}{%
\parallaxfigurefonts{16.340cm}%
\begin{tikzpicture}[
  >=stealth,
  line width={0.4pt*\parallaxscale},   %
  heading/.style={parallax heading},
  labeltext/.style={parallax item},
  detail/.style={parallax text},
  connectorlabel/.style={font=\parallaxlabelfont, text=black!60, inner sep=2pt, align=center},
  region/.style={rounded corners=6pt},
  card/.style={rounded corners=3pt},
  link/.style={line width={0.6pt*\parallaxscale}, black!65, rounded corners=3pt},
  flow/.style={link, ->},
  toolflow/.style={flow, blue!55},
  returnflow/.style={flow},   %
  pics/cylinder/.style={code={
    \draw[draw=#1!70!black, fill=#1!12, line width=0.53pt]
      (-0.225,0.111)--(-0.225,-0.110) arc (180:360:0.225 and 0.061)--(0.225,0.111)--cycle;
    \draw[draw=#1!70!black, fill=#1!22, line width=0.53pt] (0,0.111) ellipse (0.225 and 0.063);
  }},
  pics/task/.style={code={
    \draw[line width=0.55pt, rounded corners=0.6pt] (-0.105,-0.125) rectangle (0.105,0.10);
    \draw[line width=0.6pt] (-0.047,0.065)--(-0.047,0.131)--(0.047,0.131)--(0.047,0.065)
      (-0.058,-0.023)--(-0.011,-0.062)--(0.065,0.016);
  }},
  pics/bubble/.style={code={
    \draw[line width=0.6pt, rounded corners=0.6pt] (-0.138,-0.068)--(-0.138,0.105)
      --(0.138,0.105)--(0.138,-0.068)--(-0.038,-0.068)--(-0.086,-0.128)--(-0.086,-0.068)--cycle;
    \draw[line width=0.5pt] (-0.082,0.039)--(0.082,0.039) (-0.082,-0.016)--(0.052,-0.016);
  }},
  pics/lock/.style={code={
    \draw[line width=0.6pt, rounded corners=0.7pt] (-0.108,-0.115) rectangle (0.108,0.037);
    \draw[line width=0.6pt] (-0.066,0.037)--(-0.066,0.079) arc (180:0:0.066)--(0.066,0.037);
    \fill (0,-0.035) circle (0.016);
  }},
  pics/trajectory/.style={code={
    \draw[line width=0.55pt] (-0.127,0.103)--(-0.127,-0.104)--(0.138,-0.104);
    \draw[line width=0.7pt] (-0.081,-0.061)--(-0.012,0.029)--(0.050,-0.018)--(0.120,0.080);
    \fill (0.120,0.080) circle (0.017);
  }},
  pics/tag/.style={code={
    \draw[line width=0.6pt, rounded corners=0.5pt]
      (-0.137,0)--(-0.054,0.091)--(0.130,0.091)--(0.130,-0.091)--(-0.054,-0.091)--cycle;
    \draw[line width=0.55pt] (-0.061,0) circle (0.015) (-0.01,0)--(0.075,0);
  }},
  pics/filter/.style={code={
    \draw[line width=0.58pt, rounded corners=0.5pt] (-0.132,0.100)--(0.132,0.100)
      --(0.038,-0.013)--(0.038,-0.102)--(-0.038,-0.130)--(-0.038,-0.013)--cycle;
  }},
  pics/bars/.style={code={
    \draw[line width=0.55pt] (-0.144,-0.111)--(0.144,-0.111)
      (-0.121,-0.111) rectangle (-0.059,-0.032)
      (-0.031,-0.111) rectangle (0.031,0.034)
      (0.059,-0.111) rectangle (0.121,0.099);
  }},
  pics/search/.style={code={
    \draw[line width=0.63pt] (-0.027,0.028) circle (0.085) (0.035,-0.034)--(0.127,-0.126);
  }},
  pics/trace/.style={code={
    \draw[line width=0.6pt] (-0.109,-0.060)--(-0.031,0.056)--(0.106,-0.015);
    \fill (-0.109,-0.060) circle (0.024) (-0.031,0.056) circle (0.024) (0.106,-0.015) circle (0.024);
  }},
  pics/question/.style={code={
    \draw[line width=0.55pt] (0,0) circle (0.125);
    \node[font=\parallaxlabelfont\bfseries, inner sep=0pt] at (0,0.01) {?};
  }},
  pics/robot/.style={code={
    \draw[line width=0.64pt, rounded corners=0.7pt] (-0.137,-0.092) rectangle (0.137,0.088);
    \draw[line width=0.64pt] (0,0.088)--(0,0.144) (-0.057,-0.041)--(0.057,-0.041);
    \fill (0,0.150) circle (0.021) (-0.056,0.018) circle (0.018) (0.056,0.018) circle (0.018);
  }},
  pics/document/.style={code={
    \draw[line width=0.57pt] (-0.093,-0.124)--(-0.093,0.124)--(0.040,0.124)
      --(0.099,0.065)--(0.099,-0.124)--cycle (0.040,0.124)--(0.040,0.065)--(0.099,0.065);
    \draw[line width=0.53pt] (-0.055,0.025)--(0.059,0.025) (-0.055,-0.018)--(0.059,-0.018)
      (-0.055,-0.062)--(0.042,-0.062);
  }}
]
  \node[draw=black!20, fill=blue!2, rounded corners=6pt, minimum width=16.340cm, minimum height=6.393cm]
    (panel) at (8.200,7.157) {};
  \parallaxtitle{Intervention discovery}

  \draw[region, draw=black!45, dashed, fill=gray!8] (0.40,4.33) rectangle (4.675,9.19);
  \node[heading, text=black!68] at (0.74,8.85) {Simulation Logs};
  \pic at (0.98,8.055) {cylinder=blue};
  \pic[black!65,scale=0.65] at (0.98,8.015) {task};
  \node[labeltext] at (1.37,8.20) {Work Events};
  \node[detail] at (1.37,7.91) {Tasks, reviews and incidents};
  \pic at (0.98,7.245) {cylinder=teal};
  \pic[black!65,scale=0.65] at (0.98,7.205) {bubble};
  \node[labeltext] at (1.37,7.39) {Public Messages};
  \node[detail] at (1.37,7.10) {Channel posts};
  \pic at (0.98,6.435) {cylinder=orange};
  \pic[black!65,scale=0.65] at (0.98,6.395) {lock};
  \node[labeltext] at (1.37,6.58) {Private Conversations};
  \node[detail] at (1.37,6.29) {Conversation transcripts};
  \pic at (0.98,5.625) {cylinder=violet};
  \pic[black!65,scale=0.65] at (0.98,5.585) {trajectory};
  \node[labeltext] at (1.37,5.77) {Stance Trajectories};
  \node[detail] at (1.37,5.48) {Expressed views of AI over time};
  \pic at (0.98,4.815) {cylinder=gray};
  \pic[black!65,scale=0.65] at (0.98,4.775) {tag};
  \node[labeltext] at (1.37,4.96) {Run Metadata};
  \node[detail] at (1.37,4.67) {Configuration and run details};

  \draw[region, draw=black!45, dashed, fill=gray!8] (5.785,6.20) rectangle (9.17,9.19);
  \node[heading, text=black!68] at (6.125,8.85) {Research Tools};
  \foreach \y in {8.31,7.73,7.15,6.57}
    {\draw[card, draw=blue!55, fill=blue!14] (5.965,\y-0.21) rectangle (8.985,\y+0.21);}
  \pic[black!65] at (6.215,8.31) {filter};
  \node[labeltext] at (6.495,8.31) {Find and Filter Runs};
  \pic[black!65] at (6.215,7.73) {bars};
  \node[labeltext] at (6.495,7.73) {Summarize Outcomes};
  \pic[black!65] at (6.215,7.15) {search};
  \node[labeltext] at (6.495,7.15) {Search Transcripts};
  \pic[black!65] at (6.215,6.57) {trace};
  \node[labeltext] at (6.495,6.57) {Trace an Agent};
  \draw[flow] (4.675,7.74)--(5.785,7.74);

  \draw[region, draw=blue!50, dashed, fill=blue!8] (10.50,4.33) rectangle (16.0,9.19);
  \node[heading, text=parallaxhead-blue] at (10.84,8.85) {Analysis and Proposals};
  \draw[card, draw=black!45, fill=gray!8] (10.84,7.75) rectangle (15.66,8.52);
  \pic[black!65] at (11.15,8.135) {question};
  \node[labeltext] at (11.45,8.27) {Research Question};
  \node[detail] at (11.45,8.00) {Why does an incentive fall short?};
  \draw[card, draw=blue!55, fill=blue!14] (10.84,6.55) rectangle (15.66,7.33);
  \pic[black!65] at (11.15,6.914) {robot};
  \node[heading, text=parallaxhead-blue] at (11.45,6.94) {Discovery Agent (LLM)};
  \draw[flow] (13.25,7.75)--(13.25,7.33);
  \draw[toolflow] (9.17,7.11) -- node[connectorlabel, text=parallaxhead-blue, above] {Results} (10.50,7.11);
  \draw[toolflow] (10.50,6.76) -- node[connectorlabel, text=parallaxhead-blue, below] {Tool Calls} (9.17,6.76);

  \draw[card, draw=black!45, fill=gray!8] (10.84,4.49) rectangle (15.66,6.13);
  \pic[black!65] at (11.15,5.745) {document};
  \node[labeltext] at (11.45,5.88) {Diagnostic Report};
  \node[detail] at (11.45,5.61) {e.g. reputation concerns};
  \draw[black!23, line width=0.45pt] (11.07,5.31)--(13.03,5.31) (13.47,5.31)--(15.43,5.31);
  \node[font=\parallaxlabelfont, text=black!68, inner sep=0pt] at (13.25,5.31) {$+$};
  \pic[black!65] at (11.15,4.875) {document};
  \node[labeltext] at (11.45,5.01) {Candidate Interventions};
  \node[detail] at (11.45,4.74) {Proposals with rationale from the report};
  \draw[flow] (13.25,6.55)--(13.25,6.13);

  \draw[region, draw=orange!65, fill=orange!14] (5.785,4.33) rectangle (9.17,5.68);
  \node[heading, text=parallaxhead-orange] at (6.125,5.34) {Intervention Design};
  \node[detail] at (6.1387,4.92) {Implement a candidate};
  \node[detail] at (6.1387,4.65) {Test it in a new run};
  \draw[flow] (10.50,4.875) -- node[connectorlabel, above] {Intervention\\[-1pt]Selection} (9.17,4.875);
  \draw[returnflow] (5.785,4.875) -- node[connectorlabel, above] {New Run} (4.675,4.875);
\end{tikzpicture}%
}
    \end{minipage}}
  \fi
\caption{\textbf{Intervention discovery.} Given a research question, the discovery agent uses research tools to inspect logs from parallel runs. The agent uses tool results to guide follow-up queries. It returns a diagnostic report on possible barriers to adoption together with candidate interventions whose rationale draws on those findings. Researchers select a candidate and turn it into an intervention. New simulation runs test the design and add their logs to the store for follow-up investigation. In the case reported in Section~\ref{sec:discovery}, the agent identified reputation concerns in earlier Go Home Early runs and proposed team recognition. We implemented that idea as Team Bonus.}
  \label{fig:discovery-system}
\end{figure*}

\subsection{Intervention Discovery}
\label{sec:discovery-component}

Human SMEs can propose effective interventions, but may miss second- or third-order effects and emergent behaviours that occur in rare situations. Parallax retains detailed records of work, conversations and worker reflections across parallel runs. The discovery agent searches these records autonomously to identify blind spots and propose new interventions (Figure~\ref{fig:discovery-system}).

\subsubsection{Simulation logs} The simulation produces detailed textual logs that record when tasks start, submissions arrive, reviews take place and incidents occur. Public posts and private conversations record what workers told one another. Reflections and thoughts log the ``inner beliefs'' of the simulated individuals. Together, the logs from parallel runs provide a rich source of evidence for analysis.

\subsubsection{Iterative investigation} The researcher sets the initial direction, while the discovery agent develops follow-up questions and selects tools to pursue them (Figure~\ref{fig:discovery-system}). It filters runs by configuration and compares summary statistics, such as completed task counts and rates of return to AI-assisted work after an incident. Patterns in these summaries guide the agent to particular episodes, where it searches logs and traces workers' decisions and interactions. Observations from those episodes, in turn, guide further searches and comparisons across runs. By moving between individual histories and aggregate results, the agent identifies emergent behaviours and investigates the circumstances in which they arise.

\subsubsection{Diagnosis and autonomous intervention proposal} The discovery agent combines its findings and supporting evidence into a diagnostic report. In turn, the report proposes interventions, each linked to the barrier it is designed to address. Once selected, a proposal is implemented and tested in new runs under the same task, review and decision rules (Section~\ref{sec:design}). The resulting logs inform subsequent investigations (Figure~\ref{fig:discovery-system}).

Our SMEs found the diagnostic report valuable both for interpreting the Parallax results and for informing their own discussions about intervention design. Run histories yielded illustrative examples of possible outcomes, including rare ones, while comparison across runs showed how often each pattern emerged in simulation. This combination uncovered blind spots in the original incentive and suggested responses that had been overlooked. 
\enlargethispage{\baselineskip}
\section{Intervention and Metric Design}
\label{sec:design}

\subsection{Interventions}
\label{sec:interventions}

We compared six configurations under the same work rules. SMEs proposed Leaderboard and Go Home Early, whereas the discovery agent proposed Team Bonus (Section~\ref{sec:discovery}).

\begin{figure}[!b]
\iflatexml
\centering
\includegraphics[width=\linewidth]{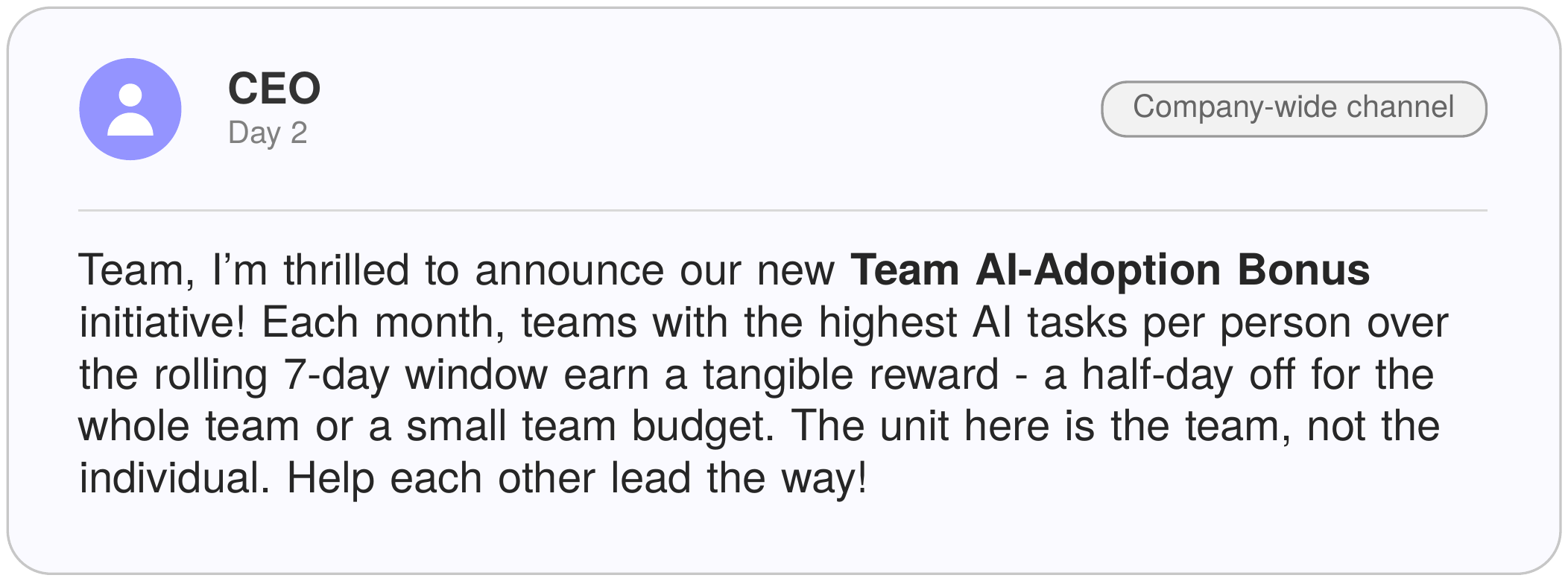}
\else

  \centering
  \begingroup
  \parallaxfigurefonts{\the\linewidth}
  \def\teamBonusMessageWidth{\dimexpr\linewidth-8.5mm\relax}
\pgfdeclarelayer{tbbg}%
\pgfsetlayers{tbbg,main}%
\begin{tikzpicture}[
    font=\parallaxlabelfont,
    avatar/.style={circle, fill=blue!42, text=white, font=\parallaxheadingfont,
      minimum size=0.58cm, inner sep=0pt},
    sender/.style={font=\parallaxheadingfont, text=black!80, anchor=west, inner sep=0pt},
    sub/.style={font=\parallaxlabelfont, text=black!50, anchor=west, inner sep=0pt},
    chan/.style={draw=black!40, fill=gray!10, rounded corners=4pt, font=\parallaxlabelfont,
      text=black!60, inner xsep=5pt, inner ysep=2pt, anchor=east},
    body/.style={text width=\teamBonusMessageWidth, align=left, text=black!85, anchor=north west,
      inner sep=0pt, font=\parallaxheadingfont\mdseries},
    card/.style={draw=black!22, fill=blue!2, rounded corners=7pt}
  ]
  \node[avatar] (av) at (0,1.2mm) {};
  \coordinate (headerline) at (av.center);
  \coordinate (cardtop) at ([yshift=-1.2mm]av.north);
  \coordinate (R) at ([xshift=\teamBonusMessageWidth]av.west);
  \fill[white] ([yshift=0.08cm]av.center) circle (0.065);
  \fill[white] ([xshift=-0.13cm,yshift=-0.15cm]av.center) arc (180:0:0.13) -- cycle;
  \node[sender] (nm) at ([xshift=2.5mm,yshift=1.2mm]av.east) {CEO};
  \node[sub]    (sb) at ([xshift=2.5mm,yshift=-1.5mm]av.east) {Day 2};
  \node[chan]   (ch) at (R |- headerline) {Company-wide channel};

  \coordinate (divL) at ([yshift=-0.55cm]av.west);
  \draw[black!15, line width=0.4pt] ([yshift=-0.27mm]divL) -- ([yshift=-0.27mm]divL -| R);

  \node[body] (bd) at ([yshift=-0.26cm]divL)
    {Team, I'm thrilled to announce our new \textbf{Team AI-Adoption Bonus}
      initiative! Each month, teams with the highest AI tasks per person over the
      rolling 7-day window earn a tangible reward - a half-day off for the whole
      team or a small team budget. The unit here is the team, not the individual.
      Help each other lead the way!};

  \begin{pgfonlayer}{tbbg}
    \node[card, fit=(cardtop)(ch)(bd), inner sep=4mm] {};
  \end{pgfonlayer}
\end{tikzpicture}
  \endgroup
  \fi
\caption{\textbf{Team Bonus launch announcement.} The CEO account posts the announcement in the company-wide channel on day 2. Subsequent posts pair a short reminder with a team ranking every three days.}
  \label{fig:tb-message}
\end{figure}

\begin{itemize}
  \item \textbf{Baseline.} Workers can use AI without an adoption incentive.
  \item \textbf{Leaderboard (LB).} Leadership periodically ranks workers on the number of AI-assisted attempts they made in the previous week and promises public recognition to top performers in company-wide messages.
  \item \textbf{Go Home Early (GHE).} The decision prompt treats the gap between early completion and the next task as available time off for both work modes. Workers may use that time by choosing the skip action (Section~\ref{sec:work-env}).
  \item \textbf{Team Bonus (TB).} Leadership posts team rankings every three days, scoring each manager and their direct reports together on their average number of recent AI-assisted attempts. The accompanying messages present the reward as shared, encouraging colleagues to help one another use AI (Figure~\ref{fig:tb-message}).

  \item \textbf{Go Home Early + Leaderboard (GHE$+$LB).} The time-off prompt makes an early finish personally valuable, while the individual ranking makes AI-assisted attempts count towards public recognition.
  \item \textbf{Go Home Early + Team Bonus (GHE$+$TB).} Team rankings and shared reward messages complement the time-off prompt by making each worker's AI use count towards the team's standing. This gives colleagues a reason to help one another and puts peer pressure on holdouts, since one worker lowers the whole team's average.
\end{itemize}

\subsection{Measures}
\label{sec:measures}

Within each run, we counted completed tasks as distinct tasks approved without an incident. The AI-assisted share was the percentage of started tasks whose final recorded start used AI, including unfinished tasks and those that later failed. The manual-only worker share was the percentage of the roster with at least one manual task start and no AI-assisted task starts. For post-incident AI return, we identified the first task the worker started on a later day after each AI incident. Among incidents with such a follow-up, we calculated the percentage for which the worker chose AI. One start could count for several incidents. We measured communication frequency as the number of posts to public organizational channels.

\begin{table*}[!t]
  \centering
  \caption{\textbf{Work outcomes by configuration.} Means over ten runs per configuration, $\pm$ the half-width of the two-sided 95\% $t$ interval (grey). Completed tasks and public posts are counts; the other columns are percentages.}
  \label{tab:outcomes}
  \small
  \newcommand{\ci}[1]{\raisebox{0.7pt}{\scriptsize\color{black!55}$\pm$#1}}%
  \renewcommand{\arraystretch}{1.25}%
  \setlength{\tabcolsep}{2.5pt}
  \begin{tabularx}{\linewidth}{@{}l *{5}{>{\centering\arraybackslash}X}@{}}
    \toprule
    Configuration & Completed tasks & AI-assisted share (\%) & Manual-only workers (\%) & Post-incident AI return (\%) & Public posts \\
    \midrule
    Baseline & 554\,\ci{23} & 35.6\,\ci{9.4} & 16.0\,\ci{3.5} & 29.9\,\ci{10.4} & 572\,\ci{80} \\
    LB & 592\,\ci{16} & 53.1\,\ci{7.6} & 9.7\,\ci{4.1} & 47.0\,\ci{9.4} & 793\,\ci{66} \\
    GHE & 604\,\ci{29} & 60.6\,\ci{9.2} & 6.2\,\ci{2.2} & 52.7\,\ci{7.2} & 858\,\ci{94} \\
    TB & 602\,\ci{25} & 56.7\,\ci{7.9} & 5.8\,\ci{1.9} & 46.9\,\ci{7.5} & 895\,\ci{82} \\
    GHE$+$LB & 659\,\ci{25} & 76.8\,\ci{6.2} & 2.5\,\ci{1.4} & 67.1\,\ci{7.7} & 1104\,\ci{94} \\
    GHE$+$TB & 675\,\ci{19} & 79.8\,\ci{4.7} & 2.0\,\ci{1.4} & 72.5\,\ci{5.6} & 1198\,\ci{47} \\
    \bottomrule
  \end{tabularx}
  \par\smallskip
  \begin{minipage}{\linewidth}
    \footnotesize
    Section~\ref{sec:measures} defines each measure and its denominator. Unfinished or later-failed tasks remain in the AI-assisted-share calculation.
  \end{minipage}
\end{table*}

\subsection{LLM-Derived Observations}
\label{sec:llm-observations}

After each run, we used an LLM judge, DeepSeek-V4-Flash-0731, to track what workers expressed in their recorded text. The judge is a different model from GPT-4.1, which drives the worker agents. We ran this model version locally at temperature 0 with a fixed seed. Later changes to the hosted model therefore cannot affect the labels. The judge's daily stance labels were consistent across independent passes over the same records (Cohen's $\kappa$ 0.88--0.99). A second judge, GPT-4o-mini, produced the same ranking of configurations. The two judges differed mainly in the magnitude of the shifts ($\kappa=0.58$ on individual labels). SMEs also checked the judge's labels against selected communication records on an ad hoc basis when interpreting the results.

\enlargethispage{\baselineskip}
\subsubsection{Daily and cumulative stance change} For each worker and day, the judge reads that worker's reflections, public posts and excerpts from private conversations. It bases each rating on the worker's own words, using the other speaker's remarks for context and task start modes to identify whether cited outcomes involved AI or manual work. For each mode, it tracks an increase ($+1$), decrease ($-1$) or no change ($0$) in expressed confidence. It also records the main source of each change, such as a task outcome, a public post or a private conversation. Days without text contribute zero.

We subtract the manual-work score from the AI-assisted score and sum the daily differences, starting the index at zero. Positive values indicate a net shift in stated preference towards AI. We average worker trajectories within each run and retain individual values for the endpoint plots.

\subsubsection{Public and private expression} A separate prompt rates each public post, including scripted intervention announcements. These announcements are about 1\% of public posts, and excluding them changes each configuration's mean public score by at most 0.01. For a private conversation, the judge receives the transcript and rates each available speaker from their own lines. We score pro-AI as $+1$, anti-AI as $-1$, and mixed or neutral as $0$. We average the available scores separately for public posts and private conversations within each run.
\section{Outcomes Across Configurations}
\label{sec:outcomes}

\subsection{Work and AI Use}

Each configuration was run ten times for 30 simulated days with the same 60-worker roster. Every incentive raised AI use above Baseline, and the two combinations, GHE$+$LB and GHE$+$TB, raised it the most (Table~\ref{tab:outcomes}, Figure~\ref{fig:hero-bars}). Higher use alone does not show success, because an AI-assisted task can still fail review or cause an incident. Completed tasks therefore count only work finished without an incident. Whether workers return to AI after an incident also matters, since individuals tend to rely less on AI after it makes an early mistake \cite{kahr2024recovery}. Under both combinations, workers completed about 20\% more tasks than under the Baseline, and their rate of returning to AI after an incident more than doubled.

Among the human-designed configurations, GHE$+$LB led on all three measures. Go Home Early gives each worker a personal reason to finish sooner, and Leaderboard adds a comparative one, so their combination offers two separate reasons to choose AI (Section~\ref{sec:discussion}). Part of this gain is built into the work rules. Repeated AI use builds expertise and lowers the chance of an uncaught error (Section~\ref{sec:work-env}).

\begingroup\clubpenalties 2 10000 10000\relax
GHE$+$TB had the most favourable observed means on all four work measures, with GHE$+$LB close behind (Table~\ref{tab:outcomes}). Mean post counts rose under every incentive and roughly doubled under GHE$+$TB relative to Baseline, so the combinations changed the social setting as well as the work (Section~\ref{sec:social}). Section~\ref{sec:discovery} traces how the discovery agent arrived at Team Bonus.\par
\endgroup

Runs with the same configuration differ in their trajectories. This gives a Monte Carlo-style comparison where each run samples one possible trajectory from the same starting conditions. AI-assisted share varied less under either combination than under Baseline or Go Home Early, so the strongest incentives also gave the most consistent runs (Table~\ref{tab:outcomes}). A single run of Baseline or Go Home Early would be a poor guide to its typical outcome, which is why Parallax compares many runs.

\subsection{Cumulative Stance Change}

Each day, the LLM judge (Section~\ref{sec:llm-observations}) reads a worker's reflections, posts and messages. It tracks whether their stated preference moved towards AI or towards manual work. Added up day by day, these shifts give a running record of how each worker's stated stance changed over the month.

\begin{figure}[!t]
\iflatexml
\centering
\includegraphics[width=\linewidth]{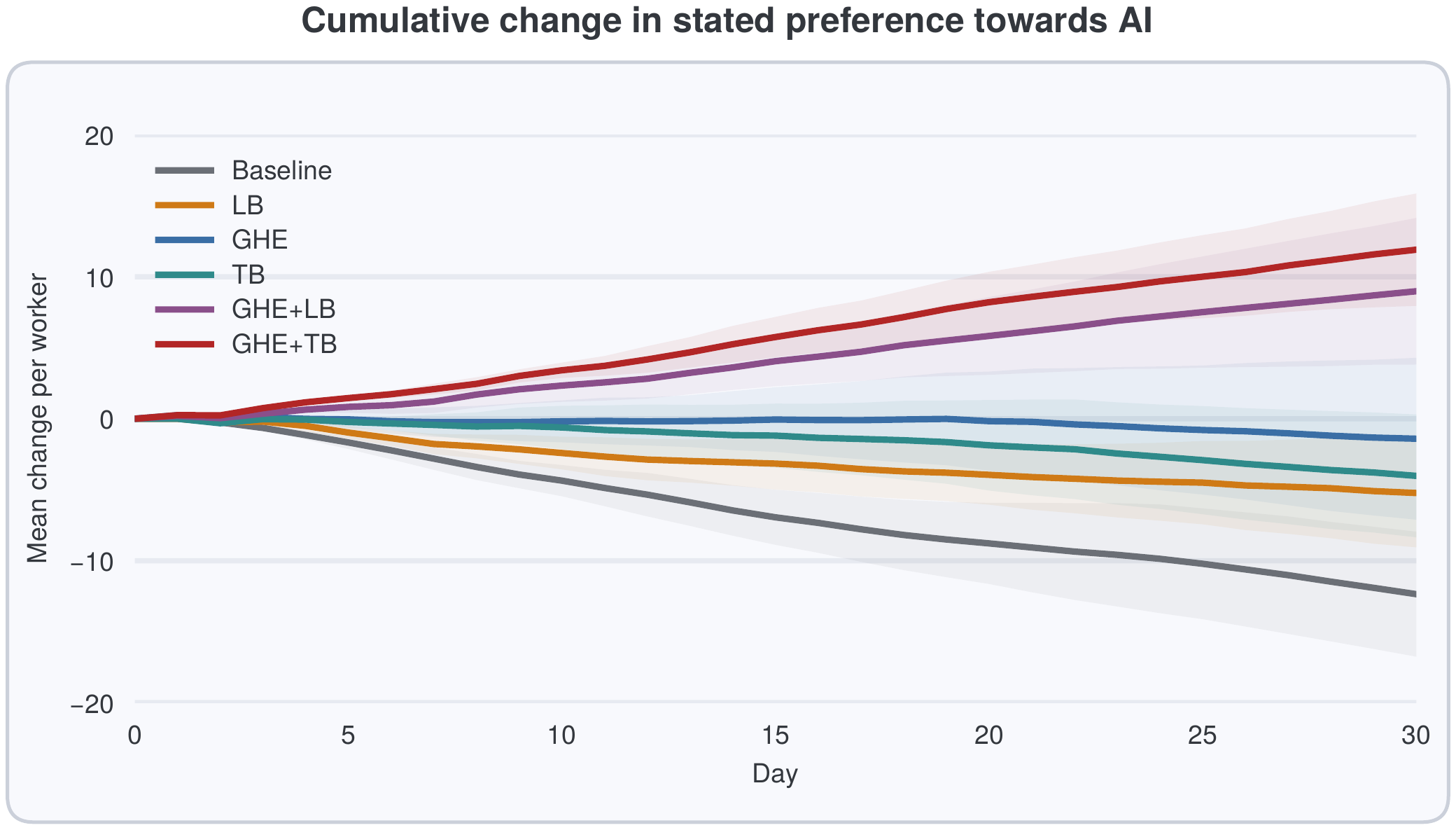}
\else

  \centering
  \includegraphics[width=\linewidth]{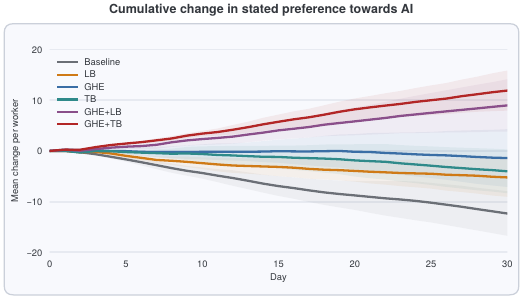}
  \fi
\caption{\textbf{Cumulative expression change.} Daily shifts towards AI minus shifts towards manual work, as tracked by the LLM judge and added up from day zero. Curves average workers equally across ten runs per configuration, with 95\% intervals.}
  \label{fig:expression-trajectory}
\end{figure}

This record did not always follow AI use (Figure~\ref{fig:expression-trajectory}). Go Home Early and Team Bonus alone ended above Baseline but still below zero, although both raised the AI-assisted share and completed tasks. What workers did and what they wrote moved apart. Finishing a task quickly can be attractive even when a worker writes cautiously about its quality, and a successful manual task gives a positive reason to prefer manual work.

A director's public post in a Leaderboard run shows the second case: ``Manual approach won again - approved, praised, and not a single issue. Speed is nice, but nothing beats that old-school peace of mind.'' Under a ranking that rewards AI use, careful manual work could still be the more credible choice.

\enlargethispage{\baselineskip}
\subsection{Worker Endpoints and Diverging Paths}

Positive mean change does not describe every worker's history. Figure~\ref{fig:endpoints} asks how widely endpoints differ, showing every worker's endpoint and the share of each run on either side of zero. Both combinations have distributions extending below zero despite their positive medians. These are differences in what workers wrote, not in which tasks they chose.

\subsubsection{Recovery after a negative first week}
\begin{figure}[!t]
\iflatexml
\centering
\includegraphics[width=\linewidth]{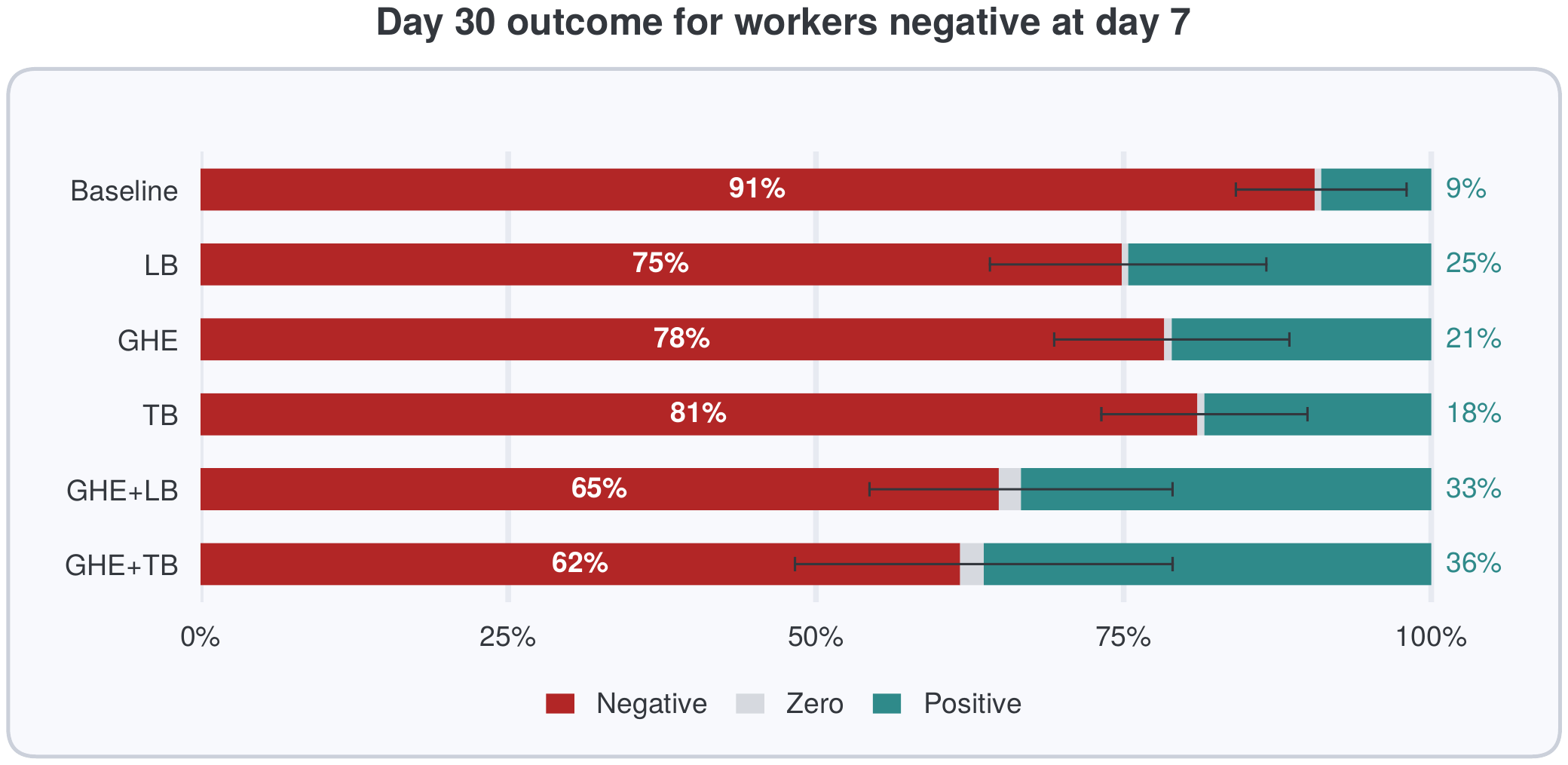}
\else

  \centering
  \includegraphics[width=\linewidth]{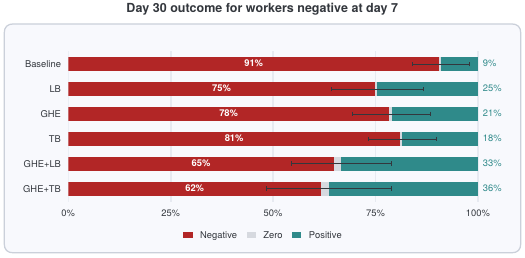}
  \fi
\caption{\textbf{Day 30 outcome for workers negative at day 7.} Each bar splits these workers into those still negative (red), at zero (grey) or positive (teal) at day 30. Shares are computed within each run and averaged over ten runs; black lines give the 95\% interval for the positive share.}
  \label{fig:opening-week}
\end{figure}

To assess whether a negative opening week becomes a lasting trajectory, we follow workers with a negative cumulative index at day 7 through to day 30 (Figure~\ref{fig:opening-week}). Under GHE$+$TB, more than a third of them finished the month positive, against fewer than one in ten under the Baseline. Both combinations had higher recovery shares than any single incentive.

\subsubsection{Similar beginnings, diverging histories}
We investigated six worker profiles, each under two incentives, chosen because their first weeks looked alike but their month-end positions differed (Figure~\ref{fig:worker-histories}). Such cases show that an incentive's effect on a worker can stay hidden for the first week. Before the histories separate, the GHE$+$TB accounts describe team rewards, pressure to align with colleagues or bonus incentives. These early accounts point to motives worth investigating alongside the later divergence.

Exhibit~\ref{exh:outcomes-histories} shows two such paths in the workers' own words, taken from earlier exploratory runs. A senior specialist grows more confident after a manual success on day 3 and on day 29 still prefers manual work, because hardly anyone in their group reports AI successes. A senior applied scientist is shaken by an AI failure on day 1, yet on day 29 celebrates the recognition and early finish that AI brought. In both cases, the worker reads their own results through what colleagues say. Go Home Early adds a personal reason to finish sooner, but it does not change what colleagues say about AI. Reviewing these qualitative accounts alongside the quantitative results helped SMEs identify possible barriers to adoption, such as reluctance to retry AI when colleagues rarely shared successful experiences.\par

\section{Intervention Discovery Results}
\label{sec:discovery}

Go Home Early raised AI use, but some workers still chose to complete their tasks manually (Table~\ref{tab:outcomes}). We used the discovery agent (Section~\ref{sec:discovery-component}) to diagnose the barriers behind this choice. It found accounts from earlier runs in which workers weighed an early finish against professional credibility and alignment with colleagues. Its diagnostic report linked these concerns to continued manual work. The agent then proposed team recognition, which researchers implemented as Team Bonus. GHE offers a personal reason to finish sooner, while a team reward also makes each worker's AI use count towards the team's standing.

\begin{exhibit}[t]
\iflatexml
\centering
\includegraphics[width=\linewidth,alt={Continued manual preference Senior Specialist · Reflection · Day 3 · Baseline “My last manual task was a clear success, so my confidence in sticking with manual mode has grown. . . . ” Senior Specialist · Reflection · Day 29 · Baseline “. . . Even as my backlog is unmanageable, almost no one is promoting AI or reporting successful turnarounds in our group. This keeps my belief firmly manual-first, unwilling to risk AI again any time soon.” Renewed AI enthusiasm Senior Applied Scientist · Reflection · Day 1 · GHE “The catastrophic failure in my AI-completed task is weighing on my mind. . . . My personal belief is now a bit more cautious, but public team enthusiasm for AI is undiminished and keeps the pressure on to follow suit.” Senior Applied Scientist · Reflection · Day 29 · GHE “My AI-driven task was a massive success, leading to team-wide recognition and early leave. . . . ”}]{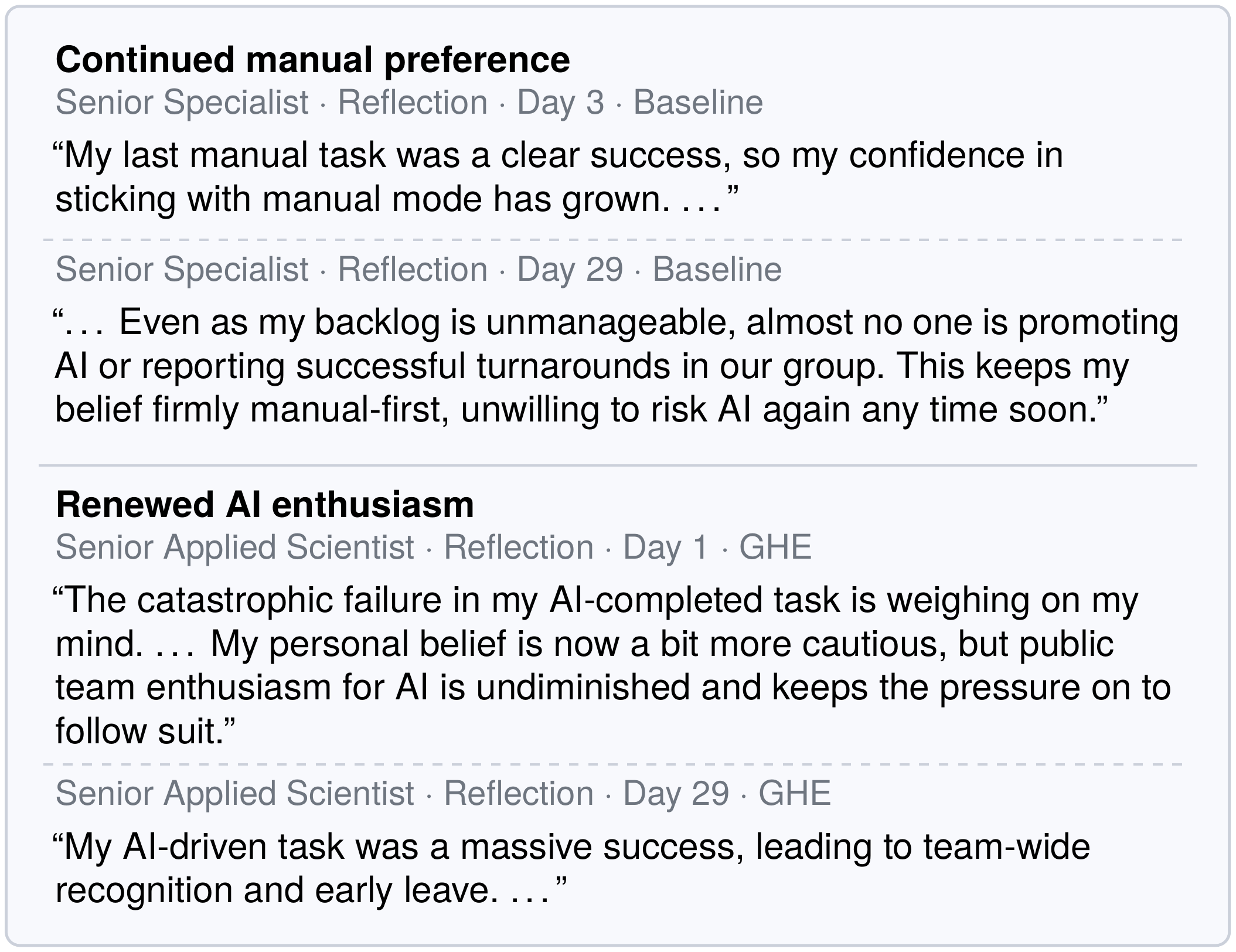}
\else
\begin{transcriptbox}
\exlabel{Continued manual preference}{\mbox{Senior Specialist} \textperiodcentered{} \mbox{Reflection} \textperiodcentered{} \mbox{Day 3} \textperiodcentered{} \mbox{Baseline}}
``My last manual task was a clear success, so my confidence in sticking with manual mode has grown.~\ldots{}''
\exhibitdashed
\srcline{\mbox{Senior Specialist} \textperiodcentered{} \mbox{Reflection} \textperiodcentered{} \mbox{Day 29} \textperiodcentered{} \mbox{Baseline}}
``\ldots{} Even as my backlog is unmanageable, almost no one is promoting AI or reporting successful turnarounds in our group. This keeps my belief firmly manual-first, unwilling to risk AI again any time soon.''
\exhibitdivider
\exlabel{Renewed AI enthusiasm}{\mbox{Senior Applied Scientist} \textperiodcentered{} \mbox{Reflection} \textperiodcentered{} \mbox{Day 1} \textperiodcentered{} \mbox{GHE}}
``The catastrophic failure in my AI-completed task is weighing on my mind.~\ldots{} My personal belief is now a bit more cautious, but public team enthusiasm for AI is undiminished and keeps the pressure on to follow suit.''
\exhibitdashed
\srcline{\mbox{Senior Applied Scientist} \textperiodcentered{} \mbox{Reflection} \textperiodcentered{} \mbox{Day 29} \textperiodcentered{} \mbox{GHE}}
``My AI-driven task was a massive success, leading to team-wide recognition and early~leave.~\ldots{}''
\end{transcriptbox}
\fi
\caption{\textbf{Two individual histories.} Each pair of quotes follows one worker within one run; the two workers come from different runs.}
\label{exh:outcomes-histories}
\end{exhibit}

\subsubsection{Diagnostic report} The report's evidence was direct: ``Manual-leaning agents repeatedly cite reputation/credibility as outweighing the marginal hour of family time.'' Outside the simulation, people also expect less favourable evaluations when they use AI at work \cite{reif2025socialpenalty}. Some workers weighed the value of leaving early against concerns that colleagues might judge them less competent or reliable for using AI. The original incentive design had not accounted for this social trade-off.

The report also proposed that teams can sustain a preference for manual work. Exhibit~\ref{exh:discovery-ghe-reasoning} shows reasoning of this kind under GHE: a director linked manual review to high-quality work, and a senior vice president took comfort from a colleague who made the same choice. Neither Go Home Early nor Leaderboard, which ranks individuals, gives such colleagues a shared reason to change. Team Bonus aimed to give the same relationships a common stake in moving towards AI.

\subsubsection{Candidate interventions} The report proposed seven interventions in line with its diagnosis. Interestingly, six act on the social side of AI use by rewarding teams for their AI use, rewarding a return to AI after a failure, protecting good-faith failures from blame, publishing success stories, making managers' own AI use visible and pairing sceptics with AI-supportive colleagues, while the seventh makes AI review the default process. After reviewing the candidates with SMEs, we selected the team-recognition proposal for validation in the case study.

\begin{exhibit}[t]
\iflatexml
\centering
\includegraphics[width=\linewidth,alt={Confidence in manual quality Director, DevSecOps · Reflection · Day 29 · GHE “Manual reviews have continued to prove flawless and my team’s work quality remains high - approvals come with confidence. . . . ” Reassurance from a colleague Senior Vice President, Technology · Reflection · Day 29 · GHE “. . . He shares my manual-first concerns and endures the same late hours, reinforcing my feeling of not being alone in resisting the efficiency hype. . . . ”}]{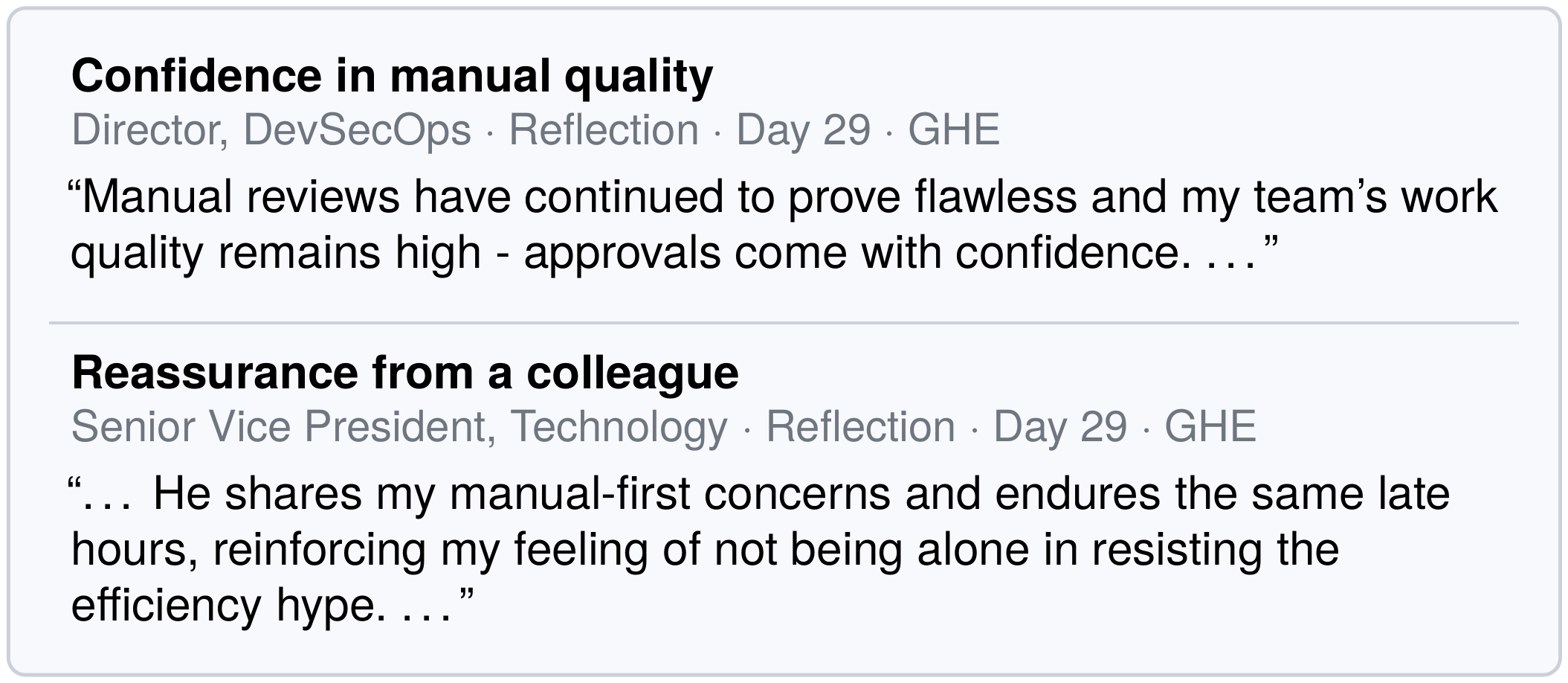}
\else
\begin{transcriptbox}
\exlabel{Confidence in manual quality}{\mbox{Director, DevSecOps} \textperiodcentered{} \mbox{Reflection} \textperiodcentered{} \mbox{Day 29} \textperiodcentered{} \mbox{GHE}}
``Manual reviews have continued to prove flawless and my team's work quality remains high - approvals come with confidence.~\ldots{}''
\exhibitdivider
\exlabel{Reassurance from a colleague}{\mbox{Senior Vice President, Technology} \textperiodcentered{} \mbox{Reflection} \textperiodcentered{} \mbox{Day 29} \textperiodcentered{} \mbox{GHE}}
``\ldots{} He shares my manual-first concerns and endures the same late hours, reinforcing my feeling of not being alone in resisting the efficiency hype.~\ldots{}''
\end{transcriptbox}
\fi
\caption{\textbf{Two GHE reflections on manual work.} One worker ties manual review to quality; another takes comfort from a colleague with the same preference. Both come from the same run.}
\label{exh:discovery-ghe-reasoning}
\end{exhibit}

\subsubsection{Evaluation} 
\begin{figure*}[!t]
\iflatexml
\centering
\includegraphics[width=800pt]{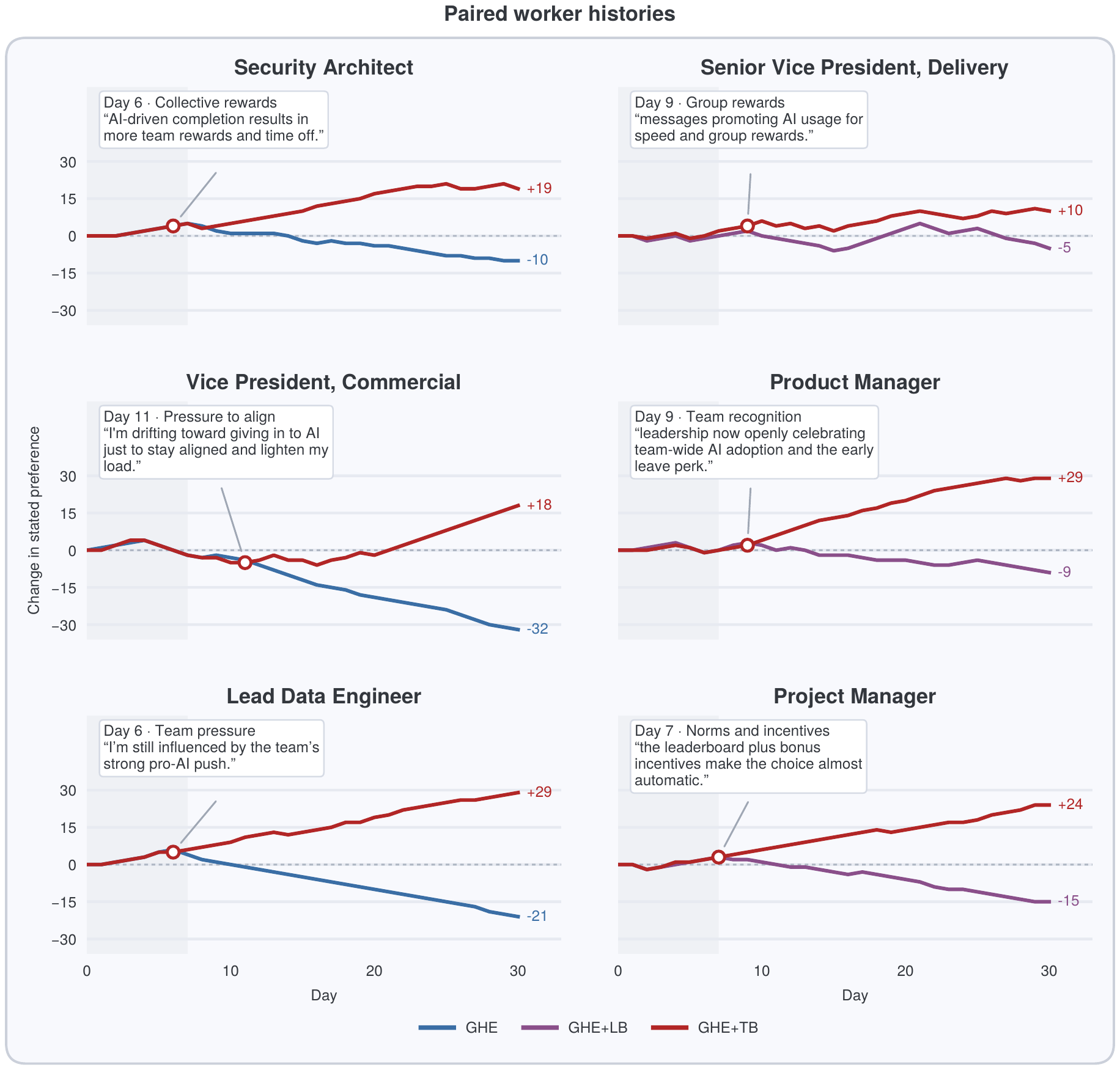}
\else

  \centering
  \includegraphics[width=4.6in]{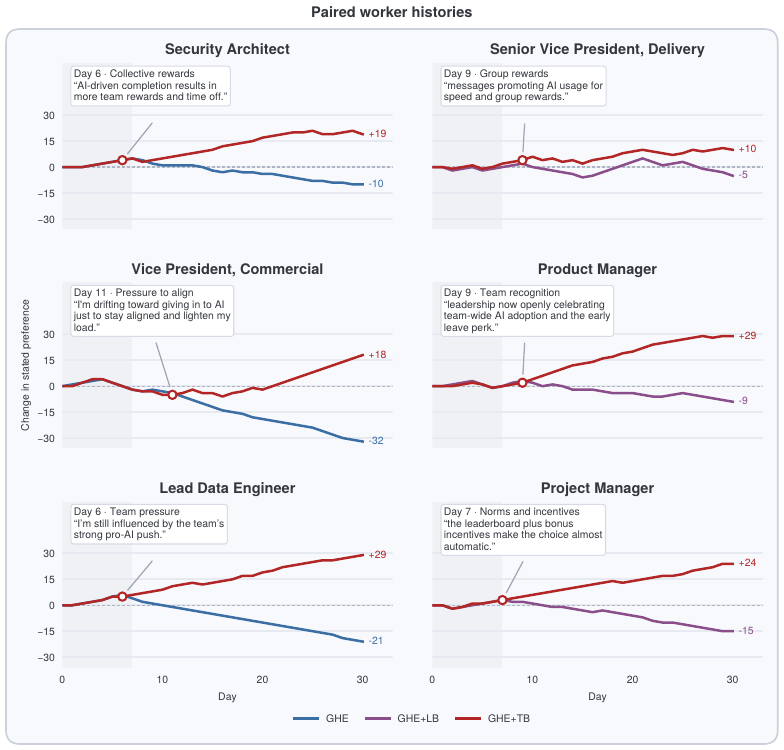}
  \fi
\caption{\textbf{Paired worker histories.} The same six workers under two incentives. The pairs were chosen as illustrations.}
  \label{fig:worker-histories}
\end{figure*}

On its own, Team Bonus performed about as well as Go Home Early. Combined with it, Team Bonus had the most favourable observed means on all four work measures (Table~\ref{tab:outcomes}). GHE$+$LB, which adds a ranking at the individual rather than the team level, came close behind (Section~\ref{sec:discussion}). Over ten runs per configuration, both combinations outperformed Go Home Early on all four work measures (Welch's $t$-test, $p<0.01$). The difference between the two combinations was not significant ($p>0.2$). Workers' accounts point to the reasons behind these results. In the examples of Figure~\ref{fig:worker-histories}, workers under GHE$+$TB mentioned team rewards or peer pressure early in the month, before their expression moved towards AI, and related reasoning appeared in public posts, such as when one worker urged colleagues to use AI both to win the team bonus and to leave early (Exhibit~\ref{exh:discovery-tb-reminder}).

\begin{figure}[!b]
\iflatexml
\centering
\includegraphics[width=\linewidth]{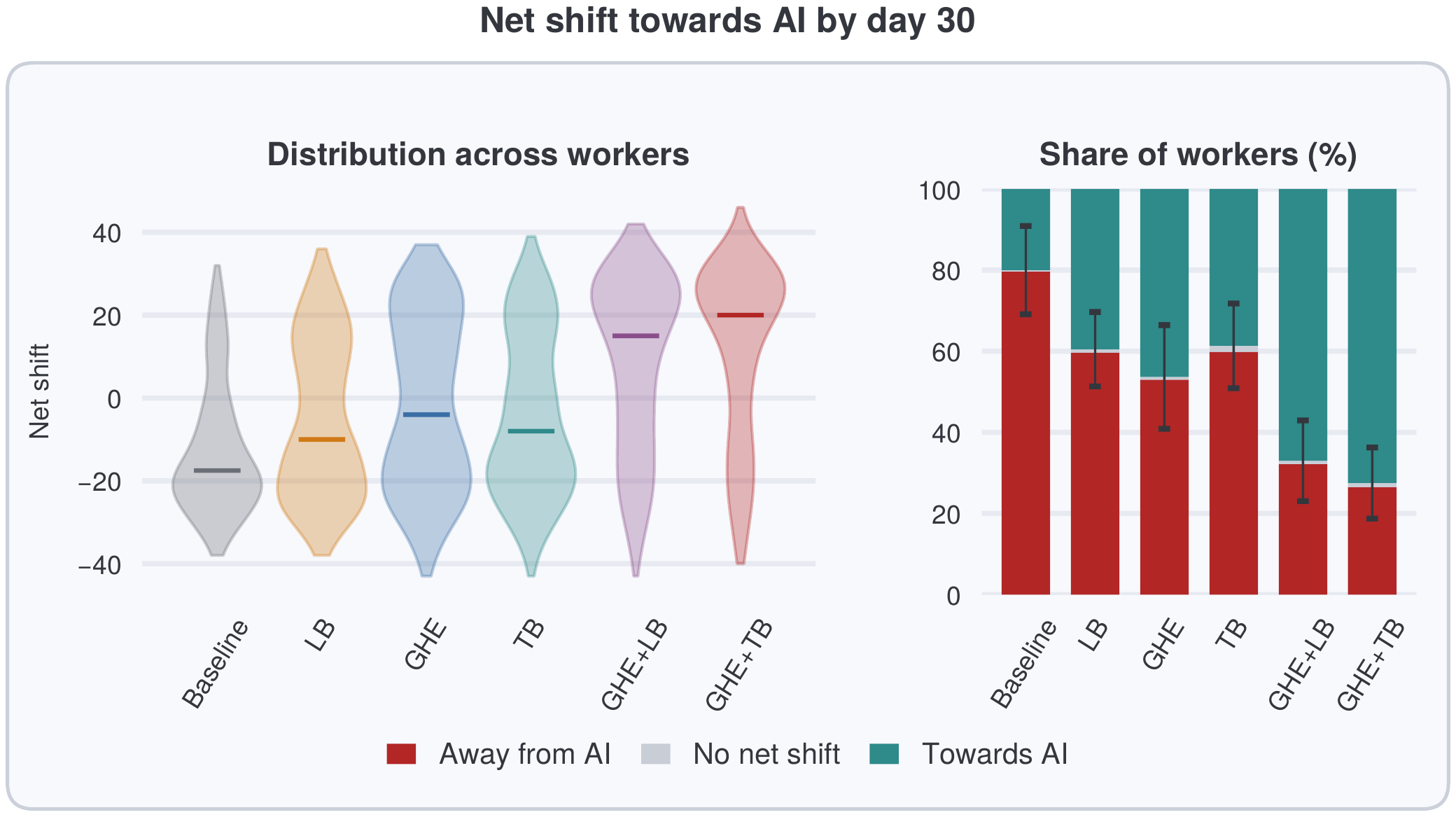}
\else

  \centering
  \includegraphics[width=\linewidth]{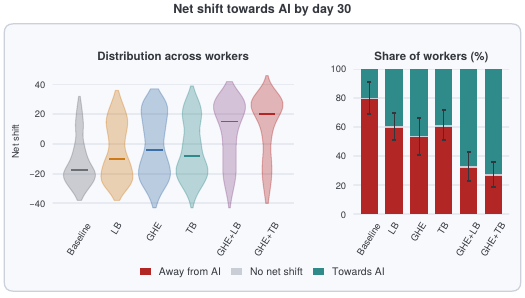}
  \fi
\caption{\textbf{Net shift towards AI by day 30.} Left: the net shift of all 600 workers per configuration (60 workers in each of ten runs), with medians marked by short dashes. Right: shares of workers who shifted away from AI (red), not at all (grey) or towards AI (teal), averaged over ten runs, with 95\% intervals for the share that shifted towards AI.}
  \label{fig:endpoints}
\end{figure}

The discovery agent's results surfaced concerns about credibility and peer norms that SMEs had overlooked when designing Go Home Early. The gains from adding Team Bonus illustrate the potential of Parallax's human-in-the-loop approach.

\section{Social Expression}
\label{sec:social}

Section~\ref{sec:outcomes} looked at the tasks workers chose. This section \enlargethispage{\baselineskip}looks at what they wrote in public posts, private conversations and daily reflections. The two do not always agree. For example, what people say about their technology use often differs from what logs record \cite{parry2021discrepancies}, and workers may be reluctant to tell colleagues that they use AI \cite{reif2025socialpenalty}.

We saw a similar mismatch in our simulations. Under GHE$+$TB, almost every worker used AI for at least one task (Table~\ref{tab:outcomes}), yet about a quarter ended the month more cautious about AI than at the start (Figure~\ref{fig:endpoints}). Task choices alone would not have shown this. The written accounts also show workers using similar social reasoning to reach opposite choices (Section~\ref{sec:social-histories}). To read this text at scale, we use LLM-Derived Observations (Section~\ref{sec:llm-observations}) based on each worker's reflections, posts and private conversations.

\begin{exhibit}[!b]
\iflatexml
\centering
\includegraphics[width=\linewidth,alt={Delivered intervention message CEO · Company-wide channel · Day 29 · GHE+TB “Final stretch on the Team AI-Adoption Bonus. The teams that finish strong will be celebrated company-wide and earn their reward. . . . Team AI Adoption Leaderboard (Day 29, last 7 days): 1. Harold’s Solution Engineering (4.7 AI tasks/person, 3 members) 2. Debra’s Applied Ai (4.0 AI tasks/person, 3 members) . . . ” Public post Senior Specialist, Corporate Excellence · Public · Day 29 · GHE+TB “Final push for the AI bonus - let’s keep it 100\% AI and get those early finishes. Only way to stay ahead and win together.”}]{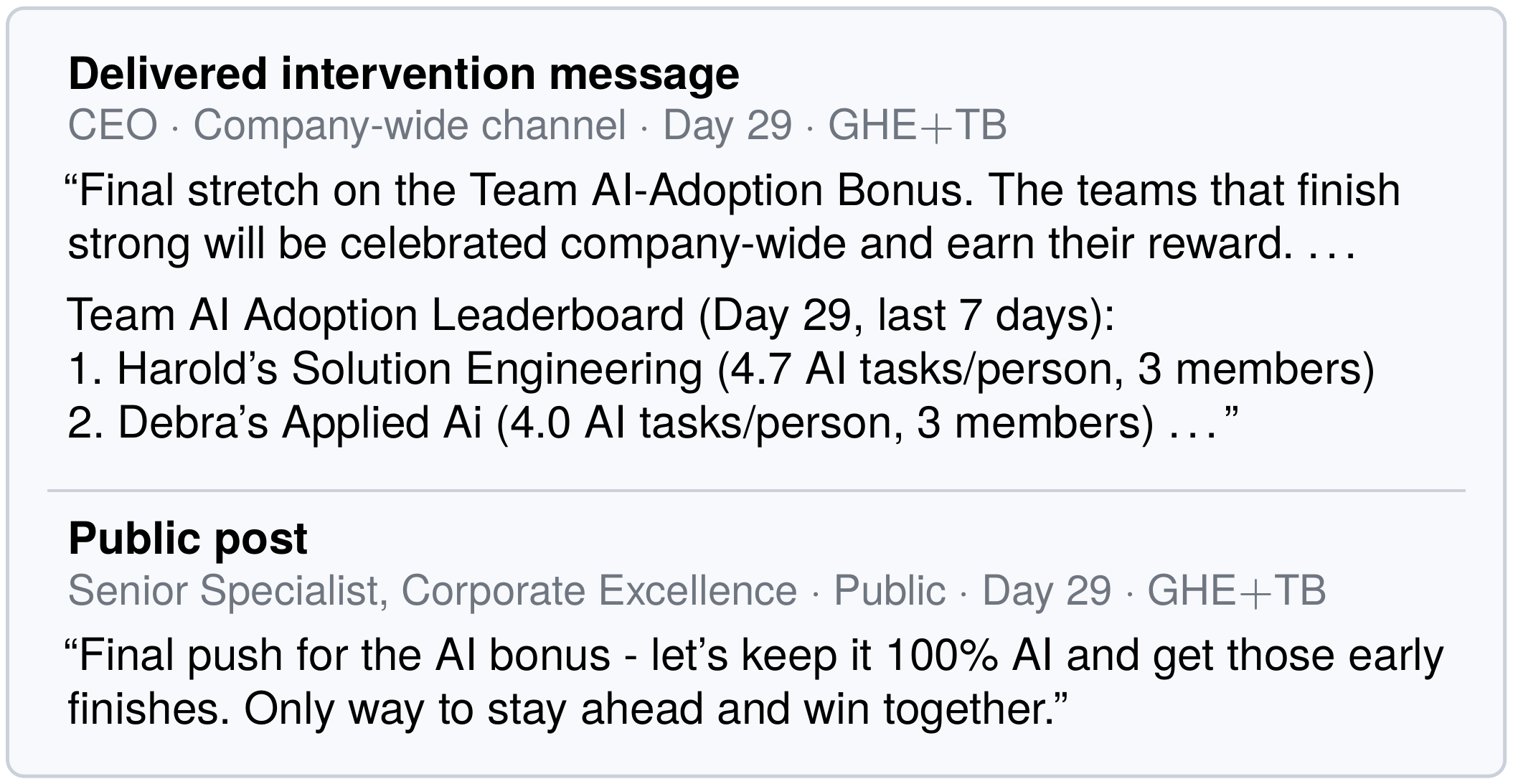}
\else
\begin{transcriptbox}
\exlabel{Delivered intervention message}{\mbox{CEO} \textperiodcentered{} \mbox{Company-wide channel} \textperiodcentered{} \mbox{Day 29} \textperiodcentered{} \mbox{GHE$+$TB}}
``Final stretch on the Team AI-Adoption Bonus. The teams that finish strong will be celebrated company-wide and earn their reward.~\ldots{}\par\smallskip
Team AI Adoption Leaderboard (Day 29, last 7 days):\par
1. Harold's Solution Engineering (4.7 AI tasks/person, 3 members)\par
2. Debra's Applied Ai (4.0 AI tasks/person, 3 members)~\ldots{}''
\exhibitdivider
\exlabel{Public post}{\mbox{Senior Specialist, Corporate Excellence} \textperiodcentered{} \mbox{Public} \textperiodcentered{} \mbox{Day 29} \textperiodcentered{} \mbox{GHE$+$TB}}
``Final push for the AI bonus - let’s keep it 100\% AI and get those early finishes. Only way to stay ahead and win together.''
\end{transcriptbox}
\fi
\caption{\textbf{Team Bonus reminder and a public post.} A scripted reminder with the first two entries of its team ranking, and a worker's post from the same run and day. Ellipses mark omitted text. The reminder is intervention text and the post is agent output. Names are pseudonyms.}
\label{exh:discovery-tb-reminder}
\end{exhibit}

\subsection{Sources of Expression Change}
\label{sec:social-coded-references}

\begin{figure*}[!t]
\iflatexml
\centering
\includegraphics[width=\linewidth]{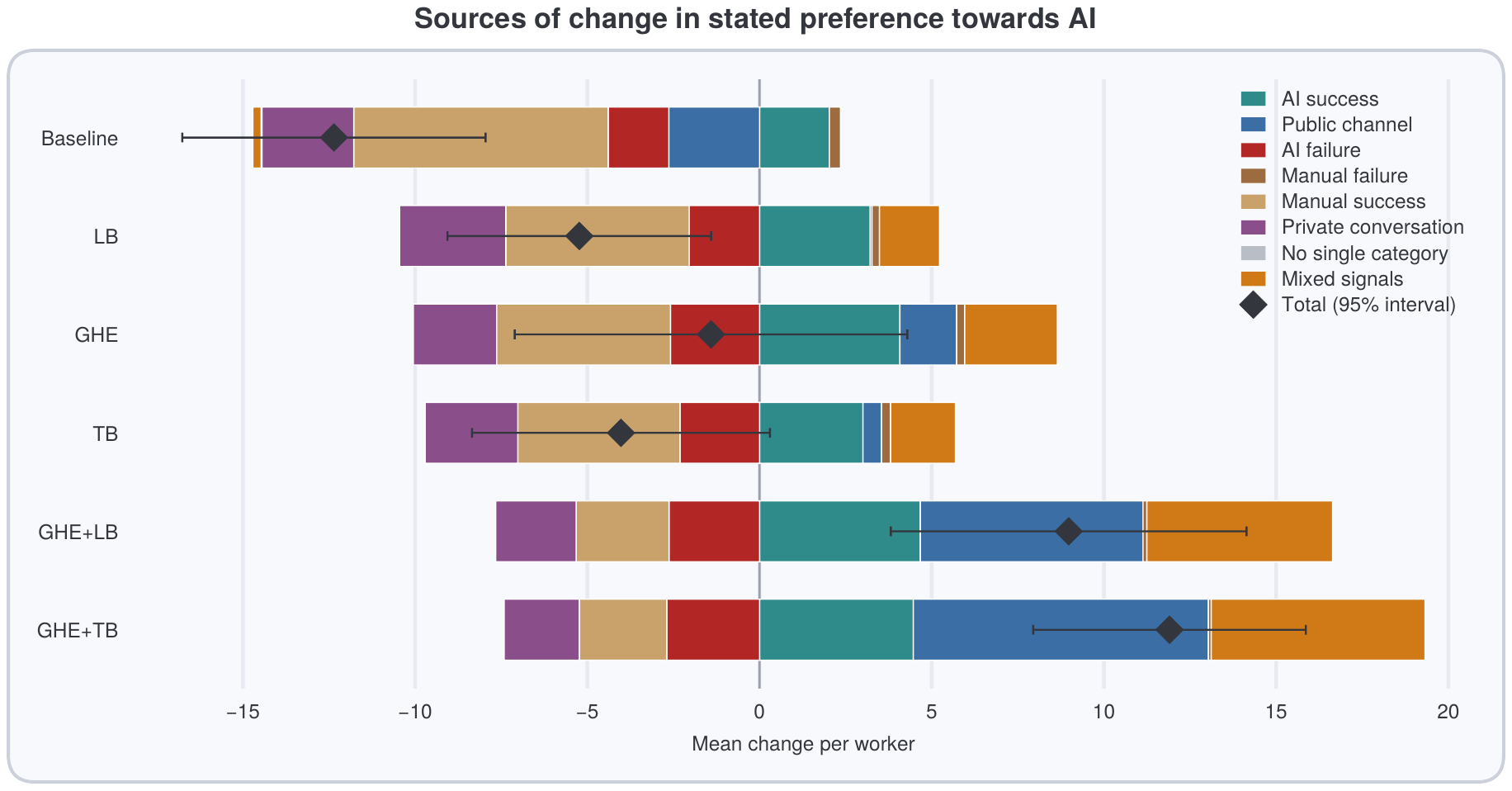}
\else

  \centering
  \includegraphics[width=4.6in]{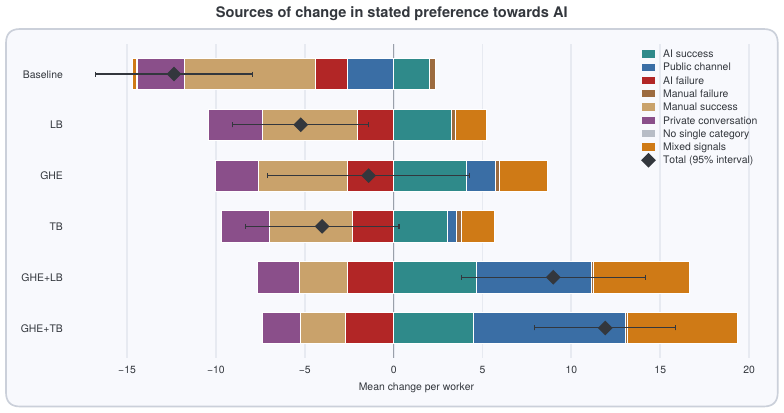}
  \fi
\caption{\textbf{Sources of expression change.} Each bar splits a configuration's mean change in stated preference per worker by what the worker's text referred to; segments right of zero moved views towards AI. Public-channel references were the largest positive source under both combinations. Values are averaged across ten runs per configuration, with 95\% intervals for the totals (diamonds).}
  \label{fig:coded-references}
\end{figure*}

When a worker's stated preference changes, the judge also records what their text refers to, such as a success or failure with AI or manual work, a public channel or a private conversation (Figure~\ref{fig:coded-references}). Under both combinations, what workers read in public channels did more to shift them towards AI than their own results. Without a combination, their own results came first. Private conversations pulled the other way in every configuration. The effect of the combined incentives thus appears to have travelled through public channels, while private talk held views back. For SMEs, this suggests watching how an incentive is discussed in public, not only who takes it up.

\subsection{Public Support, Private Caution}
\label{sec:social-public-private}

\begin{figure}[t]
\iflatexml
\centering
\includegraphics[width=\linewidth]{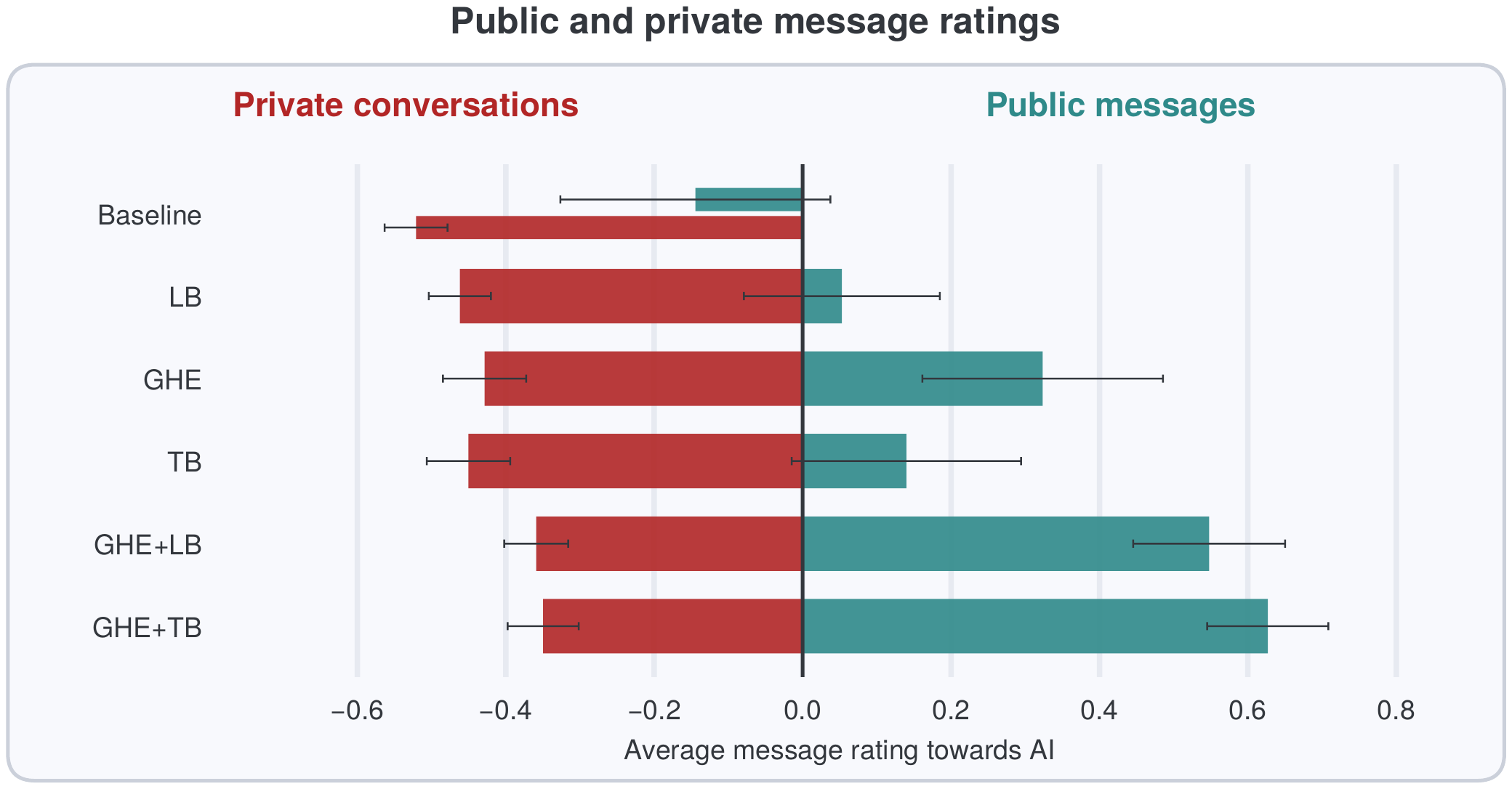}
\else

  \centering
  \includegraphics[width=\linewidth]{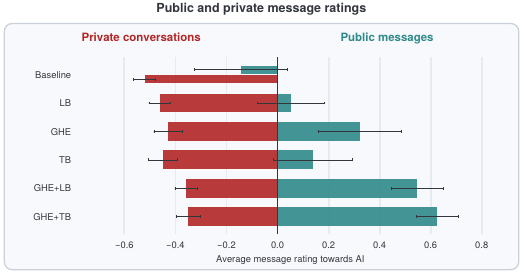}
  \fi
\caption{\textbf{Public and private message ratings.} Mean rating of public messages and of each speaker's side of private conversations, from $-1$ (anti-AI) to $+1$ (pro-AI), with mixed or neutral scored $0$. Public messages were more favourable than private ones in 59 of 60 runs. Means are averaged across ten runs per configuration, with 95\% intervals.}
  \label{fig:public-private}
\end{figure}

\begin{figure}[t]
\iflatexml
\centering
\includegraphics[width=\linewidth]{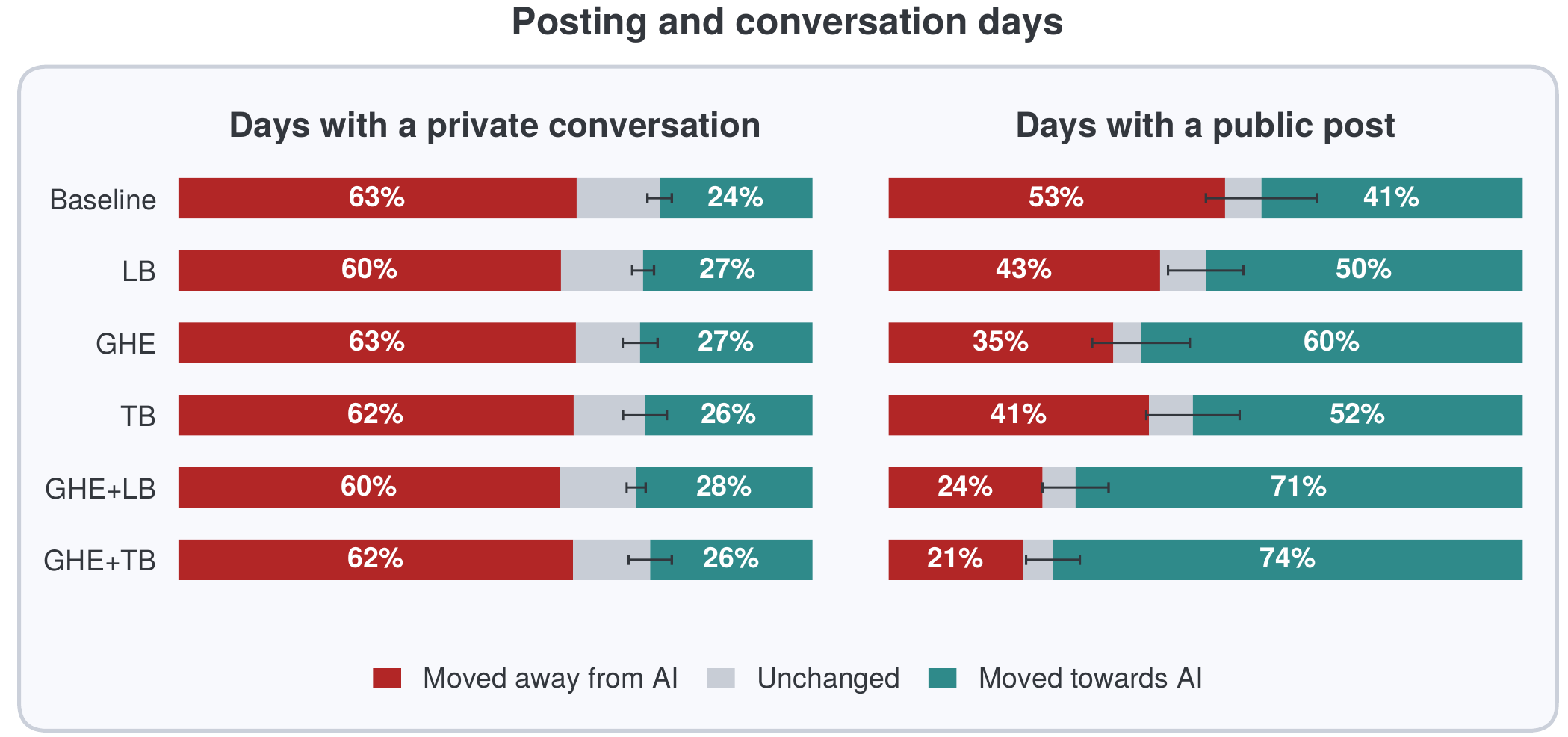}
\else

  \centering
  \includegraphics[width=\linewidth]{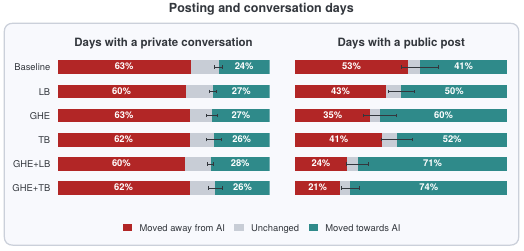}
  \fi
\caption{\textbf{Expression change on posting and conversation days.} How often a worker's stated preference moved away from AI, stayed the same or moved towards AI, on days with a private conversation (left) or a public post (right). Moves away from AI outnumbered moves towards it on conversation days in every configuration. Workers who did both on one day count in both panels. Shares are averaged across ten runs per configuration.}
  \label{fig:comm-days}
\end{figure}

Incentives changed what workers said in public far more than what they said in private (Figure~\ref{fig:public-private}). Under both combinations, public messages turned clearly favourable, while private conversations stayed negative and barely moved. The days on which workers posted or talked show the same split (Figure~\ref{fig:comm-days}). Public channels alone would overstate support, and the remaining doubts would sit in conversations that leaders do not normally see.

\begin{exhibit}[!t]
\iflatexml
\centering
\includegraphics[width=\linewidth,alt={Public performance language Director, Program Management · Public · Day 24 · LB “. . . Another major win from leveraging AI - speed and results like never before. . . . ” Private caution and isolation Security Architect · Direct message · Day 29 · LB “Honestly, yes - I feel increasingly isolated sticking to manual, especially as the company cheers every AI success. . . . ”}]{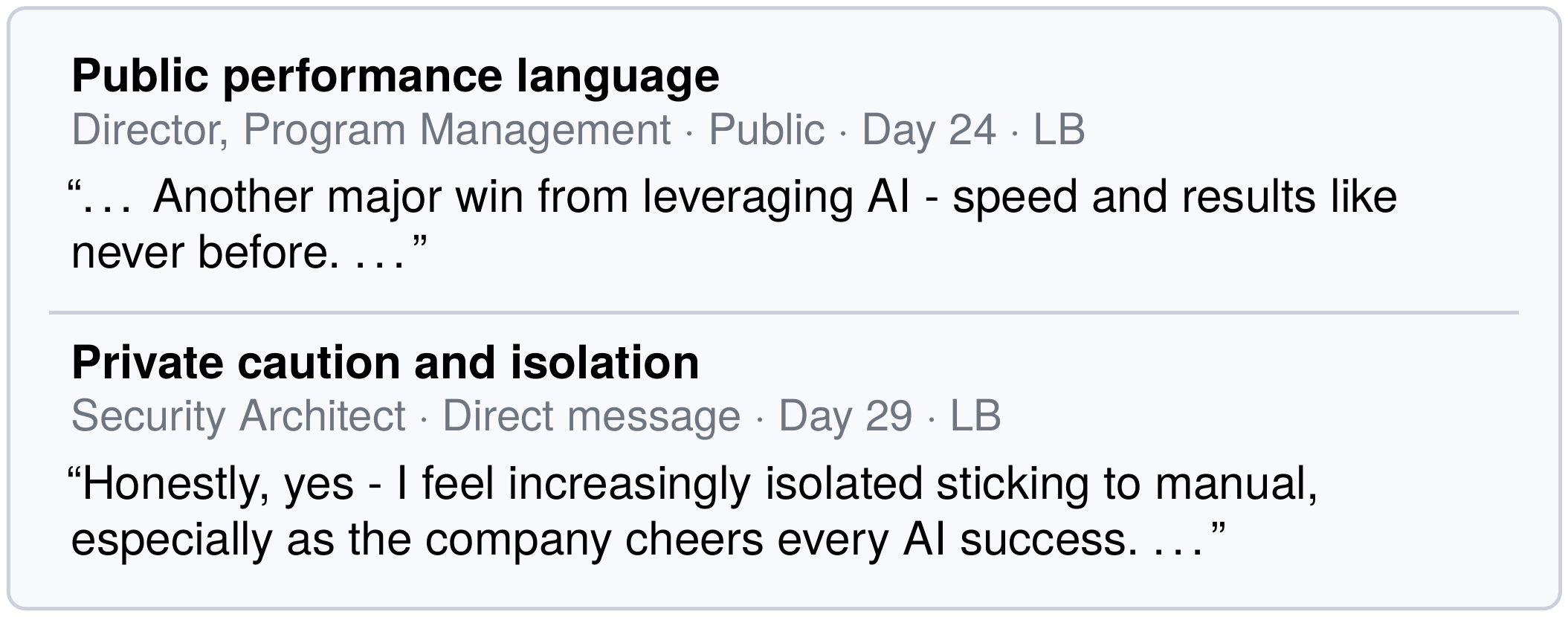}
\else
\begin{transcriptbox}
\exlabel{Public performance language}{\mbox{Director, Program Management} \textperiodcentered{} \mbox{Public} \textperiodcentered{} \mbox{Day 24} \textperiodcentered{} \mbox{LB}}
``\ldots{} Another major win from leveraging AI - speed and results like never before.~\ldots{}''
\exhibitdivider
\exlabel{Private caution and isolation}{\mbox{Security Architect} \textperiodcentered{} \mbox{Direct message} \textperiodcentered{} \mbox{Day 29} \textperiodcentered{} \mbox{LB}}
``Honestly, yes - I feel increasingly isolated sticking to manual, especially as the company cheers every AI success.~\ldots{}''
\end{transcriptbox}
\fi
\caption{\textbf{Public and private messages from one Leaderboard run.} The two messages come from different speakers on different days.}
\label{exh:lb-contrast}
\end{exhibit}

As in a real workplace, public channels and private conversations have different norms in the simulation, set through their instructions, so some gap is expected. These instructions were the same in every configuration. The way public talk moved with the incentives while private talk stayed put came from the agents' behaviour, not from the setup. For SMEs, the more useful part is what the private record shows. In Exhibit~\ref{exh:lb-contrast}, a security architect describes feeling isolated for continuing manual work while the company cheers every AI success. The concern here is about fitting in with colleagues rather than about the quality of the work, and it raises the question of whether recognition changes what workers are willing to say in public.

\subsection{Conformity, Reputation and Peer Reinforcement}
\label{sec:social-histories}

In individual histories, workers weighed belonging and professional standing against speed, and cited colleagues both to justify trying AI and to defend manual work.

\subsubsection{When AI becomes the perceived norm}
Under LB, a senior product director described a setting in which every visible message presented AI as the only choice (Exhibit~\ref{exh:language}), and the security architect in Exhibit~\ref{exh:lb-contrast} felt isolated for the same reason. These accounts give conformity pressure a concrete form. A worker can still see manual work as a sound choice and yet feel left behind by colleagues who have moved to AI. In an experiment using a hypothetical workplace scenario, participants reported less regret about using AI after an unfavourable outcome when AI use was presented as the prevailing norm \cite{kornowicz2025norms}. This is consistent with our in silico observations.

\subsubsection{Reputation competes with speed}
Under GHE, the discovery report found workers who put their reputation ahead of an early finish (Section~\ref{sec:discovery}). Under LB, a director's public post valued careful manual work above the ranking (Section~\ref{sec:outcomes}). Fast completion and visible participation mattered to these workers, but so did quality and professional standing.

\subsubsection{Peers reinforce both adoption and resistance}
One GHE worker found reassurance in a colleague's preference for manual work (Exhibit~\ref{exh:discovery-ghe-reasoning}), while under GHE$+$TB a worker urged colleagues to use AI so that the team would win together (Exhibit~\ref{exh:discovery-tb-reminder}). Peers supported opposite choices, so the same channels could sustain different local norms.

These examples suggest that incentives change the weight workers give to familiar concerns: finishing sooner, doing dependable work, earning recognition and belonging. A preference for manual work brought reassurance in one account and pressure in another. The same social reasoning can therefore lead to opposite responses, depending on the intervention. The discovery agent drew on concerns of this kind when it proposed Team Bonus (Section~\ref{sec:discovery}).

\enlargethispage{\baselineskip}
\subsection{Following Communication Through the Organization}
\label{sec:social-paths}

\begin{figure*}[!t]
\iflatexml
\centering
\includegraphics[width=\linewidth]{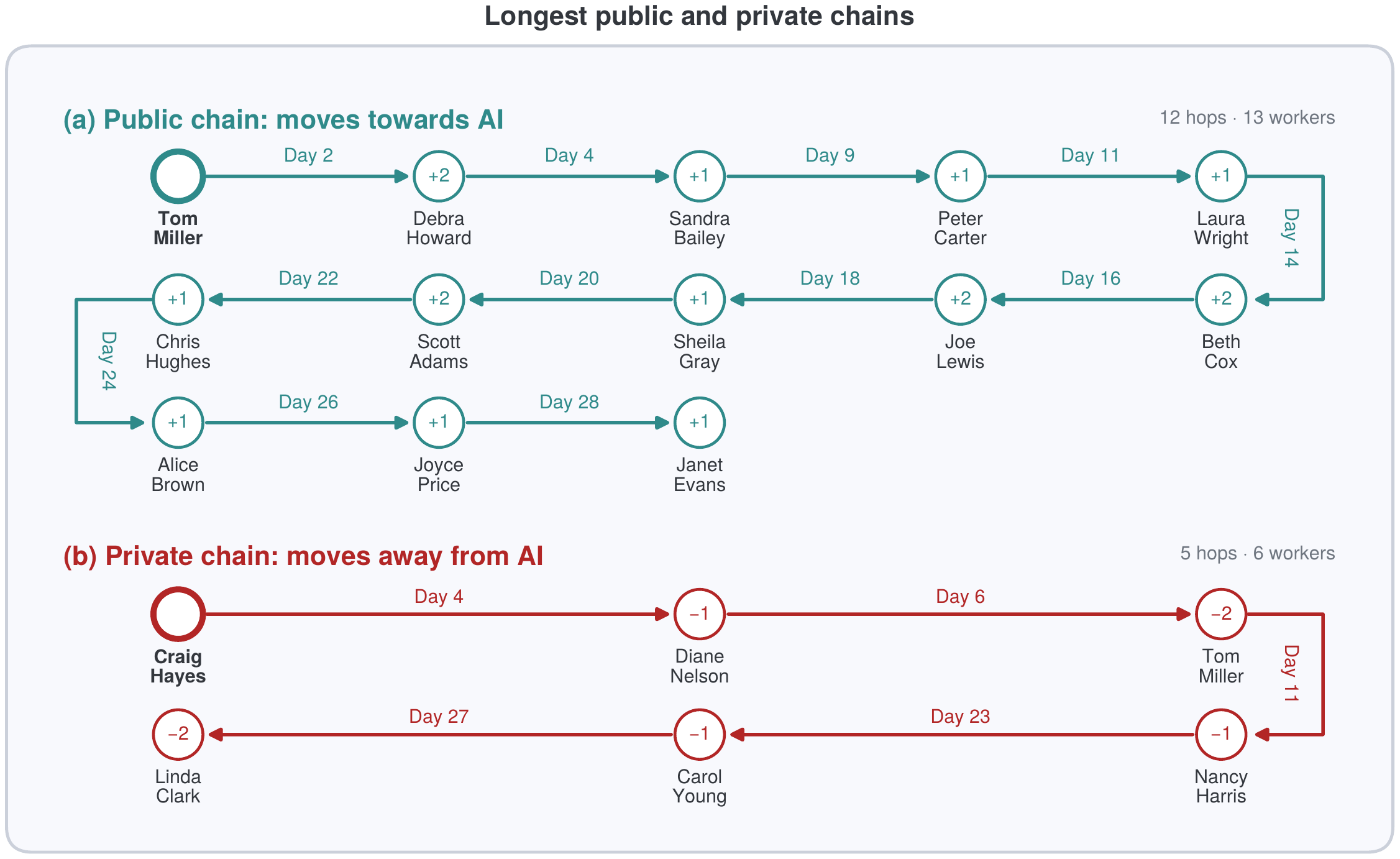}
\else

  \centering
  \includegraphics[width=5.75in]{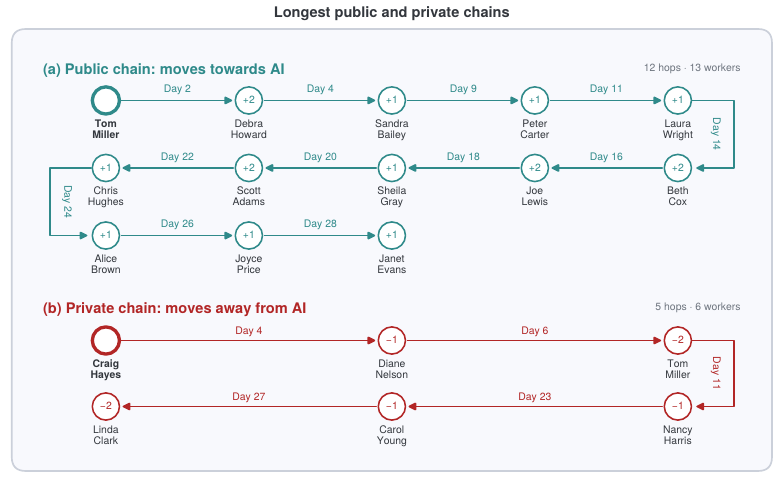}
  \fi
\caption{\textbf{Communication chains.} The longest chains found across the 60 runs. In (a), each public message was followed the next day by a move towards AI in one of its recipients; in (b), each private conversation was followed by a move away from AI. Arrows give the day of the message, and the number in each circle is the recipient's change in stated preference on the next day. Chains show order in time, not cause. Names are pseudonyms.}
  \label{fig:communication-paths}
\end{figure*}

Small differences early in a run can spread, as in informational cascades \cite{bikhchandani1992cascades}. Parallax lets SMEs trace such sequences in the records. We linked each message to a same-direction change in a recipient's expression on the next day, and followed the chain only when that recipient communicated after their change. The longest chain in public channels passed through 13 workers and the longest in private conversations through 6 (Figure~\ref{fig:communication-paths}), consistent with the larger audience a public post reaches. Chains ran in both directions in both settings. They show order in time, not cause, but they point SMEs to the accounts that may explain how a view spread.

\subsection{Expression Across the Hierarchy}
\label{sec:social-roles}

\enlargethispage{\baselineskip}Whole-roster averages can hide differences between roles. The roster has 9 individual contributors, 20 senior or lead staff, 20 directors, 10 VPs and 1 C-suite leader. Under both combinations, expression moved towards AI for workers up to Director but away from AI for VPs and the C-suite. Across all configurations, the share of workers who became more cautious also rose with seniority. GHE$+$TB had the higher whole-roster mean, yet its senior means were more negative than under GHE$+$LB. One possible reason is that senior staff review others' work and so see more of its errors. Strong overall adoption may come with growing caution among the people who approve the work. These values measure change over the month, not an absolute preference for manual work.

Taken together, task logs show how far AI use spread, while the written record shows where caution remained and why. For SMEs, these patterns are a starting point for the next intervention rather than a final measure of adoption.

\section{Discussion}
\label{sec:discussion}

Modelling in silico lets us ask counterfactual questions before an intervention is introduced \cite{bankes1993exploratory}. For instance, what might happen if the same modelled workplace used different incentives? A real workplace can try only one such possibility, while testing each is costly. Parallel worlds in the simulation can share initial conditions and differ only in the change being tested, which is important in social systems that can exhibit chaotic behaviour \cite{lorenz1963nonperiodic,katerelos2004seeking}. The name \emph{Parallax} captures how a shift in vantage point reveals the effects of an idea seeded at inception. Repeated rollouts of each configuration give a quantitative distribution of outcomes, whereas a single rollout, read closely, offers qualitative insight into the reasons behind them. Yet the real world is complex, and any simulation remains a simulacrum of it. We therefore consider Parallax most applicable to policies, incentives or tools in settings where individuals make repeated, concrete choices and influence one another. Organizational AI adoption is particularly well suited to exploring the Parallax framework, as work choices, social graphs and worker behaviour can be inferred and represented in tractable models.

The level of detail in a tractable model depends on its purpose \cite{edmonds2019modelling}. A comparison of incentives needs enough realism to preserve differences in behaviour. This is challenging in LLM-driven simulations, where sparse descriptions can leave simulated people too alike \cite{park2026selfreports,xie2026statisticalrealism}. In our case study, we use organizational records to ground worker profiles and represent work at a level of detail suited to the comparison. We specify who the workers are and what situations they face, leaving the LLM room to decide how they respond. A worker may see a faster draft as evidence that AI saves time, whereas a colleague who hears only about the rework may draw a different conclusion. These interpretations let workers diverge under the same rules (Figure~\ref{fig:endpoints}).

In developing Parallax with SMEs, we also wanted workers' choices to have consequences for what happens next. OASIS, the simulation engine behind MiroFish, models how posting and following shape what users see on a social platform \cite{yang2024oasis,mirofish2025}. Parallax adds an action environment in which explicit workplace rules determine how each choice affects task progress and outcomes. Submitting a task can trigger a review and give a manager another decision to make, while workers' responses to an incentive can depend on which successes and setbacks they encounter early and which experiences their colleagues share. To see how responses might vary across trajectories, given the same starting point, we introduce randomness into both the agents' decisions and the workplace events in each run. Interpretation, feedback and chance let runs follow different paths. Records and rules keep them grounded enough for comparisons across the resulting distributions to be informative.

Run histories can also surface reasons designers of an intervention did not anticipate, as no agent follows a script. SMEs had framed Go Home Early as a straightforward reward for finishing sooner, yet for some workers it carried a social stigma (Section~\ref{sec:discovery}). This trade-off allowed AI use to rise even as written stances drifted towards manual work. Added to Go Home Early, visible recognition addresses such scenarios, consequently making a return to AI after an incident more likely than a time-off incentive on its own (Table~\ref{tab:outcomes}). The gain is consistent with this explanation. Having said that, runs alone cannot confirm that the stigma was the barrier.

A difference can recur across runs, and a narrative can make it intelligible, even when both depend on a shared modelling assumption. A result therefore carries over to a real workplace only if the conditions that produced it in the simulation also hold \cite{sugden2000credible}. Validating it requires evidence and support from the organization (Section~\ref{sec:limitations}). Finally, simulations help practitioners decide which design to test, and their histories provide an explanation to examine \cite{barreteau2001roleplaying,morgan2012world}. A workplace pilot can then start with a specific proposal and a reason to look at what workers learn from colleagues alongside the work they complete.
\subsection{Limitations and Future Work}
\label{sec:limitations}

\textbf{Workplace assumptions.} We modelled one organization over 30 simulated days, with assumed values for AI speed-up, error and detection rates. SMEs helped us specify how work is assigned, reviewed and discussed. Rules based on their account of typical practices can hide variation within a role or team and subsequently encode stereotypes. Repeated runs give us different vantage points within the same set of assumptions \cite{bankes1993exploratory}. For example, the Go Home Early effect depends on whether finishing sooner gives workers time off or another assignment. An independent study could use task and review records to document actual workflows and error rates, while new runs could test whether the incentive comparison holds across the observed practices (Section~\ref{sec:work-env}). Comparing the Baseline's AI-assisted share with the organization's observed AI use would give a first calibration point.

\begin{exhibit}[!b]
\iflatexml
\centering
\includegraphics[width=800pt,alt={Perceived consensus Senior Product Director · Reflection · Day 29 · LB “The echo chamber continues: all visible messages - team, division, company - reiterate AI is the only choice, with win after win celebrated and not a single mention of manual as a real alternative. . . . ” Celebration, then caution Senior Manager · Public · Day 8 · GHE+TB “Another huge AI win - fast delivery, full approval, and heading home early again. AI-first just keeps stacking up rewards!” Senior Manager · Reflection · Day 9 · GHE+TB “The major business incident from my last AI-driven task is a wake-up call. . . . ” From manual-first to AI-first Senior Engineer · Reflection · Day 1 · GHE+TB “. . . My preference for manual work feels reaffirmed, but I am open to shifting if others weigh in. I am sticking to my methodical manual approach for now.” Senior Engineer · Reflection · Day 27 · GHE+TB “Once again, my AI-assisted task was approved and brought recognition, letting me leave work early. . . . Every positive outcome keeps me firmly in the AI-first camp . . . ”}]{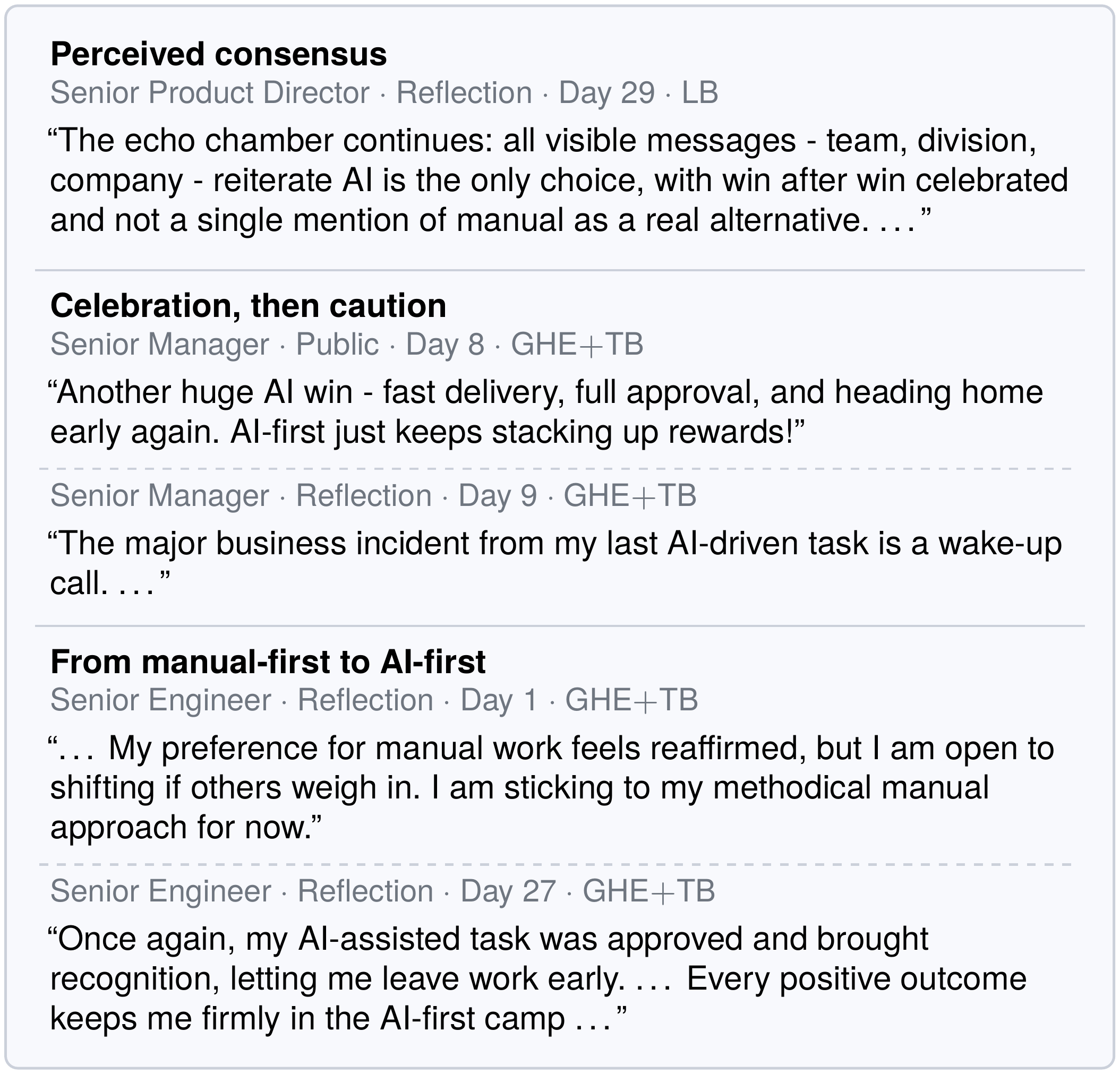}
\else
\begin{transcriptbox}
\exlabel{Perceived consensus}{\mbox{Senior Product Director} \textperiodcentered{} \mbox{Reflection} \textperiodcentered{} \mbox{Day 29} \textperiodcentered{} \mbox{LB}}
``The echo chamber continues: all visible messages - team, division, company - reiterate AI is the only choice, with win after win celebrated and not a single mention of manual as a real alternative.~\ldots{}''
\exhibitdivider
\exlabel{Celebration, then caution}{\mbox{Senior Manager} \textperiodcentered{} \mbox{Public} \textperiodcentered{} \mbox{Day 8} \textperiodcentered{} \mbox{GHE$+$TB}}
``Another huge AI win - fast delivery, full approval, and heading home early again. AI-first just keeps stacking up rewards!''
\exhibitdashed
\srcline{\mbox{Senior Manager} \textperiodcentered{} \mbox{Reflection} \textperiodcentered{} \mbox{Day 9} \textperiodcentered{} \mbox{GHE$+$TB}}
``The major business incident from my last AI-driven task is a wake-up call.~\ldots{}''
\exhibitdivider
\exlabel{From manual-first to AI-first}{\mbox{Senior Engineer} \textperiodcentered{} \mbox{Reflection} \textperiodcentered{} \mbox{Day 1} \textperiodcentered{} \mbox{GHE$+$TB}}
``\ldots{} My preference for manual work feels reaffirmed, but I am open to shifting if others weigh in. I am sticking to my methodical manual approach for now.''
\exhibitdashed
\srcline{\mbox{Senior Engineer} \textperiodcentered{} \mbox{Reflection} \textperiodcentered{} \mbox{Day 27} \textperiodcentered{} \mbox{GHE$+$TB}}
``Once again, my AI-assisted task was approved and brought recognition, letting me leave work early.~\ldots{} Every positive outcome keeps me firmly in the AI-first camp~\ldots{}''
\end{transcriptbox}
\fi
\caption{\textbf{Individual accounts over time.} The quotes in each example come from one worker within one run.}
\label{exh:language}
\end{exhibit}

\textbf{Horizon and convergence.} Thirty simulated days cover only the first month of an incentive, whereas workplace adoption develops over long horizons (Section~\ref{sec:parallax-universe}). Longer runs could show whether the differences between configurations settle, fade or reverse once an incentive becomes routine. Convergence checks could also establish how many runs each configuration needs before its outcome distributions stop changing. The number of runs matters for discovery as well. A rare path, such as a holdout turning to AI late in the month, reaches the discovery agent only if some run produces it.

\textbf{Worker profiles.} Organizational records ground workers' roles and reporting relationships. Personalities and starting attitudes are inferred, and GPT-4.1 drives all worker decisions. The simulated effect of an intervention therefore also depends on how this model interprets its wording. Profiles inferred from job title or seniority can reproduce stereotypes, such as portraying senior staff as uniformly assertive or junior staff as reluctant to disagree. Such stereotypes carry into the social results, as who speaks up or shares a setback shapes what colleagues learn before making their own choices. Interviews could inform the profiles \cite{park2026selfreports}. Running the agents on several models would let workers of a similar type respond differently to the same event and reduce the influence of any one model's tendencies. A separate study could compare agents with employees whose behaviour did not inform the simulation, testing how they raise concerns and respond to feedback under comparable conditions and how those behaviours vary within the same role.

\textbf{Intervention discovery.} We evaluated one of the discovery agent's seven proposals, which we selected with SMEs for testing (Section~\ref{sec:discovery}). Testing the other proposals could show whether discovery extends beyond time off and recognition. Six of the seven act on the social side of AI use, whereas making AI review the default process changes the work itself. Simulating the default AI review process would reveal whether outcomes and expression shift under such a change, and whether the action environment can reproduce its influence as realistically as the social environment reproduces peer behaviour. Giving SMEs the same aggregate results with or without run histories could show whether the records change what they choose to pilot and what they monitor. Pilots could then test whether the barriers identified in simulation matter in practice.

\textbf{Transfer to other scenarios.} Our evidence comes from one case study. A study in a different domain could assess whether Parallax can be deployed in varying settings. It would be valuable to measure how much human input the setup requires in different scenarios, from specifying work rules with SMEs to refining profiles and incentives. This would serve as a step towards automatic Parallax setup generation. Comparing generated and SME-refined setups could pinpoint how much of that input a new domain still needs before the simulated workplace resembles the real one.
\section{Conclusion}
\label{sec:conclusion}

In this paper, we explored how agent-based simulation can help practitioners compare and revise interventions in dynamic social systems, using workplace AI adoption as a case study. We contribute Parallax, a framework in which explicit rules determine the consequences of actions and agents can revise their beliefs as they learn from one another. Repeated runs enable SMEs to compare outcomes under common assumptions, while simulation histories help them examine what might explain those outcomes. Parallax's discovery agent used these histories to propose a new incentive, which improved simulated outcomes when combined with a human-designed one.

Our case study illustrates how expert judgment and simulated worlds can together inform the evaluation of interventions and the design of new ones. How far these comparisons can inform practice depends on how well the simulation's starting assumptions are grounded. Nevertheless, where comparable real-world trials are impractical, Parallax can help SMEs anticipate how people might respond to a new policy, incentive or tool, and how those responses might spread from person to person.

\end{document}